%% file: arXiv_V2.tex
\documentclass[peerreview]{IEEEtran}

\usepackage{hyperref} % 
\hypersetup{
    colorlinks,
    linkcolor={blue!80!black},% 
    citecolor={green!30!black},
    urlcolor={blue!80!black}
}

\usepackage[bottom]{footmisc}

\usepackage{fontawesome5}
\usepackage{tikzpeople}

\usepackage{enumerate}
\usepackage{amsmath,amssymb,amsfonts}
\usepackage{bbm}
\usepackage{nicefrac}
\usepackage{amsthm}
\usepackage{algorithmic}
\usepackage{cleveref}
\usepackage{textcomp}
\def\BibTeX{{\rm B\kern-.05em{\sc i\kern-.025em b}\kern-.08em
T\kern-.1667em\lower.7ex\hbox{E}\kern-.125emX}}
\usepackage{physics}
\usepackage{multirow}
\usepackage{siunitx}
\AtBeginDocument{\RenewCommandCopy\qty\SI}
\ExplSyntaxOn
\msg_redirect_name:nnn { siunitx } { physics-pkg } { none }
\ExplSyntaxOff
\usepackage{float}
\usepackage{graphicx}
\usepackage{xcolor}
\usepackage{comment}

\usepackage{pgfplots}
\usepgfplotslibrary{groupplots}
\pgfplotsset{compat=1.18}
\renewcommand{\trace}{\mathrm{Tr}}
\AtBeginDocument{\RenewCommandCopy\qty\SI}
\theoremstyle{remark}	\newtheorem{theorem}{Theorem}
\theoremstyle{remark}	\newtheorem{lemma}[theorem]{Lemma}
\theoremstyle{remark}	
\theoremstyle{remark}	\newtheorem{proposition}[theorem]{Proposition}
\theoremstyle{remark} \newtheorem{definition}{Definition}
\theoremstyle{remark} \newtheorem{remark}{Remark}
\theoremstyle{remark} 

\newcommand{\identity}{\mathbbm{1}}

\usepackage{mathtools}
\renewcommand{\trace}{\mathrm{Tr}}

\usepackage{tikz}
\usetikzlibrary{shapes,arrows,arrows.meta}
\tikzstyle{line}=[draw] % 
\usepackage{tikzpagenodes}
\usepackage{qcircuit}
\usetikzlibrary{math}
\usepackage[square,numbers,sort&compress]{natbib}

\usetikzlibrary{positioning,decorations.pathmorphing}

\input{tikz_pack.tex}

\allowdisplaybreaks % 

\title{Quantum Channel Simulation\\ With Unreliable Resources}

\author{Husein Natur and Uzi Pereg}
\begin{document}
\maketitle

\begin{abstract}
We study the quantum reverse Shannon problem with unreliable resources. In the conventional setting, quantum channel simulation relies on noiseless quantum communication and pre-shared entanglement. However, these resources may not always be available, particularly since entanglement is fragile and difficult to generate and maintain. We consider a model in which the transmitter does not know whether the unreliable resources are available, whereas the receiver knows their status. This asymmetry is motivated by heralded entanglement generation. When the unreliable resources are unavailable, the receiver is required to reconstruct a guaranteed output of the target channel. When the resources are available, the receiver reconstructs an extended output. The challenge is to satisfy both reconstruction requirements using a common encoding scheme that is independent of resource availability. We derive one-shot achievability bounds for a fixed input state and establish regularized inner and outer bounds on the asymptotic quantum communication rate region. Our coding scheme employs sequential decoding. In the first stage, blind quantum source compression enables the receiver to reconstruct the guaranteed output along with auxiliary quantum information. In the second stage,  quantum state redistribution enables the reconstruction of the extended output when the unreliable resources are available, using the systems reconstructed in the first stage and the receiver's share of the entanglement resource as side information. 
As a result of independent interest, we determine the optimal rate for the
universal transfer of a quantum system to a receiver whose quantum side information is generated
from the input by a given isometry. % 
\end{abstract}


\section{Introduction}
Quantum channel simulation is a fundamental task in quantum information theory, closely related to the reverse Shannon theorem~\cite{BennettShorSmolin:99p,fang2020quantum,ChitambarGeorgeDoolittleJunge:23p,lami2023computable,berta2025quantum,ahmed2026distributed}. Given a target quantum channel $\mathcal{E}_{A\to B}$, the objective is to reproduce its action using noiseless communication and shared resources, while preserving the correlations between the channel output and any reference system entangled with the input. In contrast to channel coding, which uses a noisy channel to transmit information reliably, channel simulation seeks to reproduce a noisy channel using noiseless resources. The quantum reverse Shannon theorem establishes the communication resources required for this task in the presence of pre-shared entanglement \cite{berta2013entanglement}. More generally, the communication cost of channel simulation depends on the available auxiliary resources, leading to fundamental tradeoffs between quantum communication and entanglement consumption \cite{bennett2014quantum}.

\subsection{The Shannon Theorem}

Shannon's celebrated channel coding theorem \cite{shannon1948mathematical} characterizes the capacity of a classical channel by a single-letter formula, given by the maximum mutual information between the channel input and output. Remarkably, this characterization remains valid even when the transmitter and receiver share unlimited quantum entanglement. The entanglement-assisted capacity theorem \cite{bennett2002entanglement} extends this result to quantum channels, establishing an analogous single-letter characterization in terms of the quantum mutual information.

Specifically, the entanglement-assisted classical capacity of a quantum channel $\mathcal{E}_{A\to B}$ is given by
\begin{align}
  I_{\mathrm{EA}}(\mathcal{E})
=\max_{\rho_A} I(R;B)_{\omega^\rho}
\,,  
\label{Equation:EA_Capacity}
\end{align}
where the maximization is over the input state $\rho_A$, with $\phi^\rho_{RA}$ as its purification,
and $\omega^\rho_{RB}$ the corresponding output,
$
\omega^\rho_{RB}
=(\mathrm{id}_R\otimes\mathcal{E}_{A\to B})
(\phi^\rho_{RA})
$. 
The corresponding entanglement-assisted quantum capacity is
\begin{align}
   Q_{\mathrm{EA}}(\mathcal{E})
=\frac12\max_{\rho_A} I(R;B)_{\omega^\rho}
\,.
\label{Equation:Q_EA_Capacity}
\end{align}
The relation $I_{\mathrm{EA}}(\mathcal{E})=2Q_{\mathrm{EA}}(\mathcal{E})$ follows from the superdense coding and quantum teleportation protocols \cite{DevetakHarrowWinter:08p}, which establish the equivalence between classical and quantum communication in the presence of unlimited entanglement. Since \eqref{Equation:EA_Capacity} reduces to Shannon's classical capacity formula when the channel is classical, it is regarded as a natural quantum generalization of Shannon's theorem \cite[p. 2640]{bennett2002entanglement}, \cite[Remark~5]{PeregDeppeBoche:21p}, \cite{Bennett2019}. We therefore refer to this result as the quantum Shannon theorem.

\subsection{The Reverse Shannon Theorem}

The reverse Shannon theorem addresses the task of simulating a noisy channel using noiseless communication and shared resources  \cite{berta2011quantum}. In the classical setting, the reverse Shannon theorem establishes that a noisy channel can be simulated using noiseless classical communication at a rate equal to its Shannon capacity, provided that unlimited shared randomness is available \cite{bennett2014quantum} \cite{Distributed_Channel_Synthesis_2013}. The quantum reverse Shannon theorem \cite{bennett2014quantum} extends this result to quantum channels. Given unlimited pre-shared entanglement, a quantum channel $\mathcal{E}_{A\to B}$ can be simulated using noiseless quantum communication at rate $Q_{\mathrm{EA}}(\mathcal{E})$, as  in \eqref{Equation:Q_EA_Capacity}.

The quantum setting introduces additional challenges that have no classical counterpart. In particular, the simulation of a quantum channel on arbitrary input states must account for entanglement spread. When the input is a coherent superposition of components requiring different amounts of entanglement, consuming different numbers of maximally entangled pairs can leave distinguishable residual resource states, thereby disrupting the coherence of the input. 
Embezzling states \cite{van2003universal} allow the parties to approximately extract varying amounts of entanglement while  leaving the shared resource nearly unchanged, and can be used in universal reverse Shannon protocols.

Quantum channel simulation plays an important role in several information-processing tasks. In quantum rate-distortion theory, the objective is to minimize the communication cost of simulating a channel subject to a prescribed distortion constraint \cite{wilde2013quantum,datta2013quantum}. More generally, channel simulation provides a framework for studying resource tradeoffs and channel conversion, including the use of one noisy channel to simulate another. A closely related task is measurement compression, which concerns the simulation of quantum-to-classical channels \cite{wilde2012measurement} and has applications to local-purity distillation \cite{devetak2005localpurity} and classically assisted state redistribution \cite{wilde2012measurement}.

The standard quantum reverse Shannon framework assumes that the resources required for simulation are reliably available. In practice, however, establishing and maintaining entanglement, particularly over long distances, remains challenging. This motivates the study of 
simulation with unreliable resources.

\subsection{Channel Coding With Unreliable Entanglement Assistance}
While the preceding subsection focused on channel simulation, unreliable entanglement assistance has previously been studied in the context of channel coding, where the objective is to transmit classical information over a noisy quantum channel. Entanglement assistance can substantially enhance communication rates, but establishing and maintaining entanglement is challenging, particularly over long distances. In optical implementations, photon loss and decoherence can prevent successful entanglement distribution, while repeated generation attempts and feedback can introduce significant delays \cite{sangouard2011quantum}.

\begin{figure}[tb]
    \centering

\begin{tikzpicture}[
    >=Latex,
    memory/.style={
      circle, draw,
      minimum size=9mm, inner sep=0pt
    },
    photon/.style={
      circle, draw, thick,dashed,
      minimum size=9mm, inner sep=0pt
    },
    lab/.style={
       rounded corners=3pt
    }
]

\draw[lab,draw=red!10,fill=red!2] (-1.75,-1.4) rectangle (2.1,1.95);
\draw[lab,draw=blue!10,fill=blue!2] (5.6,-1.4) rectangle (14.4,1.95);

\node at (0.05,1.25) {Alice};
\node at (7.2,1.25) {Bob};

\node[memory,red,fill=white] (TA) at (-1,0) {\color{black}$T_A$};
\node[photon,red,fill=white] (SA) at (1.5,0) {\color{black}$S_A$};

\node[photon,blue,fill=white] (SB) at (11,0) {\color{black}$S_B$};
\node[memory,blue,fill=white] (TB) at (13.5,0) {\color{black}$T_B$};

\draw[thick,decorate,
 decoration={snake,amplitude=1.5mm,
 segment length=6mm}]
 (TA) -- (SA);

\draw[thick,decorate,
 decoration={snake,amplitude=1.5mm,
 segment length=6mm}]
 (SB) -- (TB);

\draw[->,line width=0.1cm,green!30!black]
 (SA.east) -- (6.5,0)
 node[midway,above,xshift=-0.2cm] {Lossy optical link};

\node[draw,thick,fill=white,rounded corners=2pt,
      align=center,minimum width=3cm,
      minimum height=9mm]
 (Bell) at (8.0,0)
 {Bell measurement};

\draw[->] (SB.west) |- (Bell.east);

\node[align=center,gray!80!black] at (8.6,-2.1)
 {Outcome known to Bob\\
  No feedback to Alice};

\draw[gray,->] (Bell.south) -- (8,-1.75);

\end{tikzpicture}

    \caption{Heralded entanglement generation through entanglement swapping. Alice and Bob prepare entangled pairs $T_A S_A$ and $T_B S_B$, respectively. Alice transmits  through a lossy optical link, and Bob performs a Bell measurement on $S_A S_B$. A successful heralding event establishes entanglement between $T_A$  and $T_B$. Bob knows the outcome, whereas Alice remains unaware since there is no feedback.}
    \label{Figure:Swapping}
\end{figure}
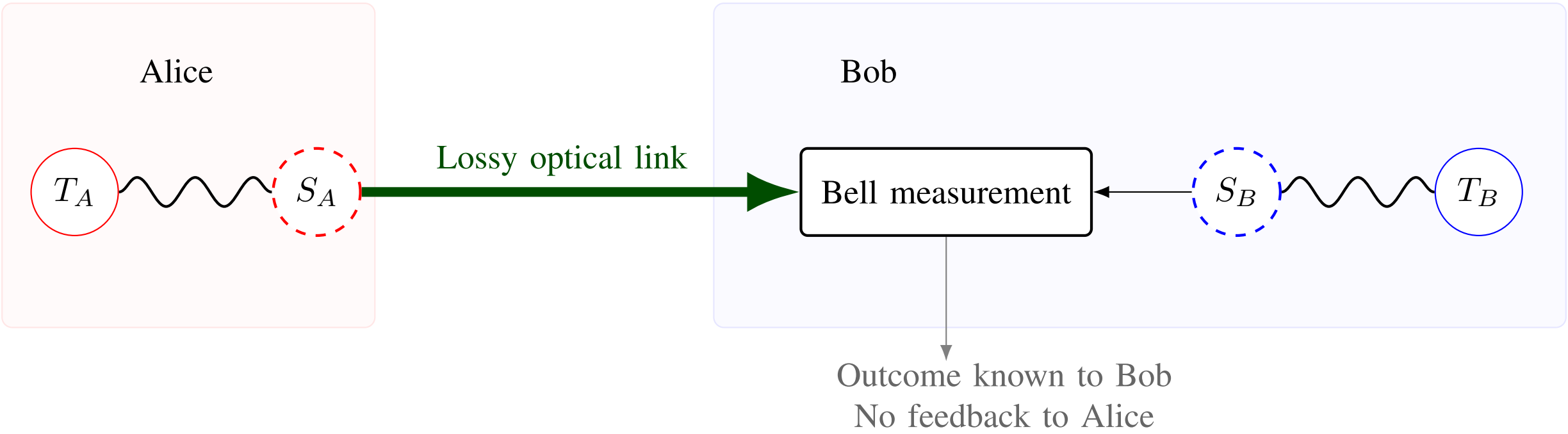

A common approach to entanglement distribution is heralded entanglement generation, illustrated in Figure~\ref{Figure:Swapping}. Alice and Bob each prepare an entangled pair, $T_AS_A$ and $T_BS_B$, respectively. Alice transmits $S_A$ to Bob through a lossy optical link, and Bob performs a Bell measurement on $S_AS_B$. Upon success, entanglement is swapped and established between the remote systems $T_A$ and $T_B$, up to a locally correctable transformation. Since Bob performs the measurement locally, he knows whether entanglement generation succeeded. Without feedback, however, Alice remains unaware of the outcome. This motivates models in which the receiver knows whether entanglement assistance is available, whereas the sender does not.

The absence of entanglement can render an entanglement-assisted communication scheme  ineffective. Consider, for example, the superdense coding protocol, in which Alice and Bob initially share a maximally entangled qubit pair $\ket{\Phi}_{T_AT_B}$. To transmit a two-bit message $(m_1,m_2)$, Alice applies the Pauli operators $X^{m_1}Z^{m_2}$ to her qubit $T_A$ and sends the resulting system $A$ to Bob through a noiseless quantum channel $\mathrm{id}_{A\to B}$. Given $B$ and $T_B$, Bob recovers both bits perfectly through a Bell measurement, achieving a rate of two classical bits per transmitted qubit. However, without $T_B$, Bob receives the maximally mixed state $\rho_B=\frac{\identity_B}{2}$, regardless of the message. Thus, the same encoding conveys no information when entanglement assistance is absent.

Inspired by classical network models with unreliable cooperation links \cite{HuleihelSteinberg:17p,PeregSteinberg:21c4,ItzhakSteinberg:21p}, the model of channel coding with unreliable entanglement assistance was introduced in \cite{pereg2023communication}. 
The underlying design principle is to guarantee a baseline level of performance when resources are unavailable, while enabling enhanced performance when they are present.
In this model, Alice does not know whether Bob possesses his share $T_B$ of the entangled resource. Consequently, she must employ the same encoding scheme regardless of resource availability. Bob, on the other hand, knows whether $T_B$ is available and can adapt his decoding operation accordingly.

The objective is to communicate two classical messages: a guaranteed message $m$, at rate $R$, and an excess message $m'$, at rate $R'$. When entanglement assistance is unavailable, Bob must recover the guaranteed message $m$. When the resource is available, Bob recovers both messages. The following achievable rate region was established in \cite{pereg2023communication}:
\begin{align}
\mathcal I_{\text{EA}*}(\mathcal E)
=
\bigcup_{p_X,\varphi_{T_AT_B},\mathcal F}
\left\{
(R,R'):
\begin{array}{rl}
R&\leq I(X;B)_\rho\\
R'&\leq I(T_B;B|X)_\rho
\end{array}
\right\}\,,
\end{align}
where $X\sim p_X$ is an auxiliary classical random variable, $\varphi_{T_AT_B}$ is a pre-shared entangled state, and $\mathcal F_{T_AX\to A}$ is an encoding map. The information quantities are evaluated with respect to the induced classical-quantum output $\rho_{XT_BB}$. The general capacity region is characterized by the regularization of this expression \cite{pereg2023communication}.

A simple approach to achieving both communication objectives is time division (a.k.a., time sharing), in which Alice divides the transmission block into two sub-blocks. An unassisted code is used in one sub-block to transmit information that Bob can always recover, while an entanglement-assisted code is used in the other to transmit additional information when the resource is available. However, this strategy need not be optimal.

\begin{figure}[t]
\centering
\begin{tikzpicture}[
    x=1cm,
    y=1cm,
    font=\fontsize{10}{12}\selectfont,
    cloud/.style={
        draw=black,
        line width=0.65pt
    },
    center dot/.style={
        draw=red!75!blue,
        fill=red!75!blue,
        line width=0.4pt
    },
    satellite/.style={
        draw=red!75!blue,
        fill=white,
        line width=0.4pt
    },
    callout/.style={
        text=red!75!blue,
        inner sep=1pt
    },
    leader/.style={
        ->,
        >=stealth,
        draw=red!75!blue!55,
        line width=0.4pt
    },
    decoder/.style={
        draw=blue!10,
        fill=blue!2,
        rounded corners=2pt,
        align=center,
        inner xsep=5pt,
        inner ysep=2pt
    },
    decode arrow/.style={
        ->,
        >=stealth,
        blue,
        dashed,
        line width=0.7pt
    }
]

\draw[draw=black!50, rounded corners=5pt]
    (-2.72,-1.18) rectangle (2.72,0.84);

\node[above, inner sep=2pt] at (0,0.84)
    {Superposition codebook};

\foreach \x/\m in {-1.85/1, 0/2, 1.85/3} {
    \begin{scope}[shift={(\x,0)}]

        \draw[cloud] (0,0) circle[radius=0.64cm];

        \coordinate (center-\m) at (0,0);
        \draw[center dot] (center-\m) circle[radius=1.7pt];

        \foreach \sx/\sy in {
            -0.28/0.34,
             0.22/0.43,
             0.03/-0.49
        } {
            \draw[satellite] (\sx,\sy) circle[radius=1.25pt];
        }

        \ifnum\m=1\relax
            \draw[satellite] (-0.38,-0.08) circle[radius=1.25pt];
        \else
            \draw[satellite] (-0.33,-0.28) circle[radius=1.25pt];
        \fi

        \coordinate (lower-right-\m) at (0.32,-0.26);
        \draw[satellite] (lower-right-\m) circle[radius=1.25pt];

        \node[below, inner sep=2pt] at (0,-0.66) {$m=\m$};

    \end{scope}
}

\node[callout, anchor=east] (cloud-label) at (-2.95,-1.18)
    {Cloud center $x^n(m)$};

\node[callout, anchor=west] (satellite-label) at (2.95,-1.18)
    {Satellite index $m'$};

\draw[leader, shorten >=2pt]
    (cloud-label.east) -- (center-1);

\draw[leader, shorten >=1.6pt]
    (satellite-label.west) -- (lower-right-3);

\node[decoder] (baseline) at (-1.40,-2.45)
    {Without $T_B$\\Decode $m$};

\node[decoder] (assisted) at (1.40,-2.45)
    {With $T_B$\\Decode $(m,m')$};

\draw[decode arrow] (-0.82,-1.18) -- (baseline.north);
\draw[decode arrow] ( 0.82,-1.18) -- (assisted.north);

\end{tikzpicture}
\caption{Illustration of the layered coding scheme for communication
with unreliable entanglement assistance. The guaranteed message $m$
determines a cloud center, and the excess message $m'$ selects a
satellite within the cloud. Without entanglement assistance, Bob
recovers only $m$. When the entanglement resource $T_B$ is available,
Bob recovers both messages.}
\label{fig:superposition-codebook}
\end{figure}
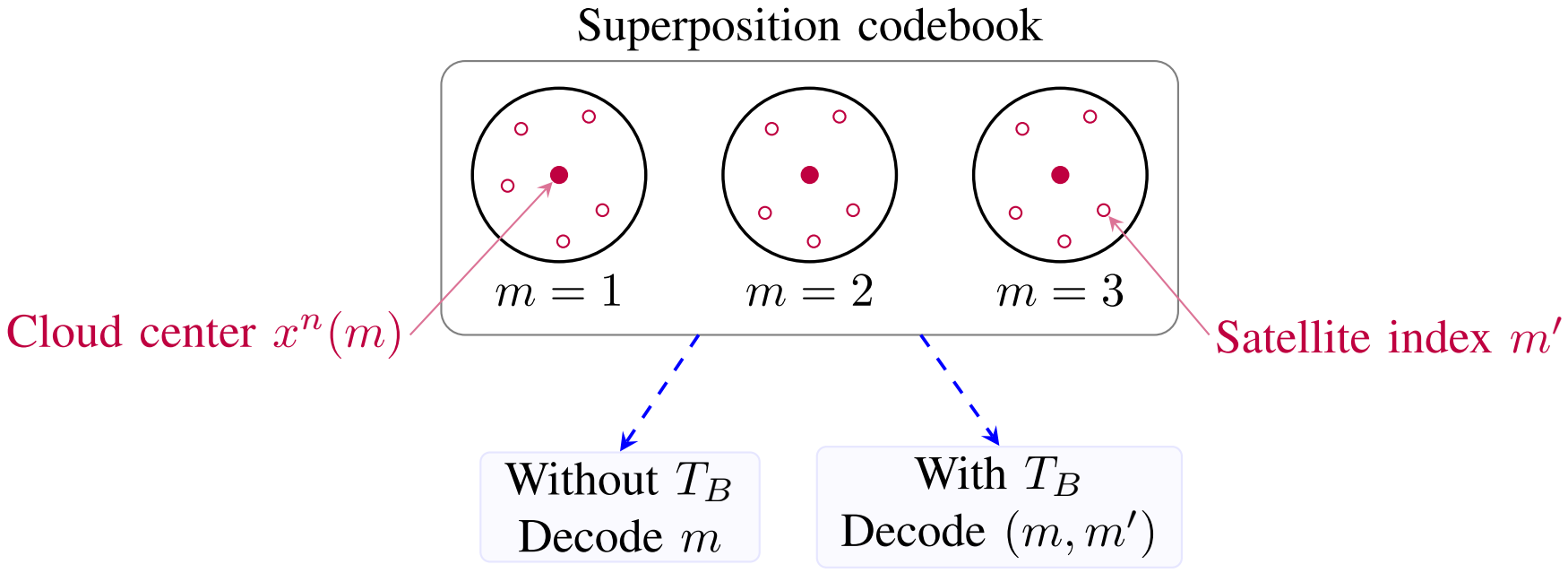

Instead, the coding scheme in \cite{pereg2023communication} employs a layered construction based on superposition coding, illustrated in Figure~\ref{fig:superposition-codebook}. % 
The guaranteed message $m$ selects a cloud center $x^n(m)$, while the excess message $m'$ selects a satellite state within the corresponding cloud. The satellite determines the encoding operation applied to Alice's share of the entangled resource, producing the quantum state transmitted through the channel. Without entanglement assistance, Bob decodes the cloud center and recovers the guaranteed message. When entanglement is available, he additionally exploits $T_B$ to recover the excess message. Unlike time division, the layered scheme jointly encodes both messages and can achieve rate pairs beyond those obtained by dividing the transmission block between independent codes.

Unreliable entanglement assistance has attracted growing interest in quantum information theory, with recent studies exploring its implications for different communication tasks and resource models.
For entanglement-breaking channels, a single-letter capacity characterization was established, together with examples demonstrating a strict advantage over time division \cite{Pereg:23p}. Secure communication with unreliable entanglement assistance was studied for quantum wiretap channels \cite{10619085}, including scenarios of entanglement loss and interception \cite{10806955}. Hawellek et al. \cite{11431941} analyzed the average rates for a stochastic model of entanglement availability. More recently, Liu and Xi \cite{11471867} extended the framework to quantum multiple-access channels and their wiretap counterparts. 
Together, these developments reflect a growing interest in robust quantum communication systems that maintain guaranteed performance despite resource failures, while exploiting additional resources to achieve enhanced performance whenever they are available.

\subsection{Main Contributions}

The unreliable-resource paradigm extends naturally from channel coding to quantum channel simulation. An entanglement-assisted simulation protocol may reproduce a target channel perfectly when the required resources are available, yet fail to preserve the desired input-output correlations when these resources are absent. To illustrate this, consider the qubit depolarizing channel,
\begin{align}
\mathcal E(\rho)=(1-p)\rho+p\frac{\identity}{2}\,,
\end{align}
where $0\leq p<1$. Since the depolarizing channel is teleportation covariant \cite{Pirandola2017Fundamental}, it can be simulated by teleportation using its Choi state,
$
\gamma_{T_AT_B}
=(\mathrm{id}_{T_A}\otimes\mathcal E)
(\Phi_{T_AT_B})
$,
as a pre-shared correlation resource. Alice performs a Bell measurement on the channel input $A$ and her share $T_A$ of the Choi state, obtaining an outcome $(m_1,m_2)\in\{0,1\}^2$. She encodes this outcome in a four-dimensional quantum register $M$ and transmits it to Bob through a noiseless quantum link, at a rate of $Q=2$ qubits per channel use. When Bob possesses $T_B$, he applies the corresponding Pauli correction and reconstructs the desired channel output.

However, if $T_B$ is unavailable, the Bell-measurement outcome is uniformly distributed and independent of the channel input. In particular, consider a maximally entangled input $\Phi_{RA}$. The desired reference-output state is
\begin{align}
\omega_{RB}
=(1-p)\Phi_{RB}
+p\frac{\identity_{RB}}4
\,.
\end{align}
Without $T_B$, Bob receives only $M$, which is decoupled from the reference system $R$. Consequently, any decoding operation on $M$ produces a product state $\sigma_{RB}=\frac{\identity_R}{2}\otimes\sigma_B$, whereas the desired state $\omega_{RB}$ is correlated for $p<1$. Thus, the simulation fails even for this particular input, despite working perfectly when entanglement assistance is available.

Motivated by this limitation, we introduce a model of quantum channel simulation with unreliable resources. The underlying design principle is to guarantee a baseline level of performance when the unreliable resources are absent, while enabling enhanced performance when they are available. Alice and Bob are connected by a reliable noiseless quantum link and an unreliable noiseless quantum link, and may share an unreliable entangled resource $T_AT_B$. Alice does not know whether the unreliable resources are available, whereas Bob knows their status. We consider two operational scenarios, depending on the joint availability of the unreliable link and the entanglement resource.

In the pessimistic scenario, the unreliable resources are absent, and Alice and Bob must simulate the guaranteed channel
\begin{align}
\mathcal E^{(1)}_{A\to B_1}
=\trace_{B_2}\circ
\mathcal E_{A\to B_1B_2}
\,.
\end{align}
Thus, Bob reconstructs the guaranteed output $B_1$. In the optimistic scenario, the unreliable resources are available, and Bob reconstructs the complete output $B_1B_2$ of the target channel $\mathcal E_{A\to B_1B_2}$. We characterize the required communication resources in terms of rate pairs $(Q,Q')$, where $Q$ is the quantum communication rate over the reliable link and $Q'$ is the additional rate over the unreliable link. Since Alice is unaware of the resource status, the same encoding operation must support both scenarios.

Our main result establishes regularized inner and outer bounds on the quantum communication rate region for channel simulation with unreliable resources. Both bounds are expressed in terms of a single-letter region that characterizes the tradeoff between the reliable and unreliable communication rates. This region is given by
\begin{align}
Q &\geq
\max\limits_{\rho_A}H(B_1G_1)_{\omega^\rho} \\
Q' &\geq
\frac12\max_{\rho_A}
I(G_2;R\mid B_1G_1T_B)_{\omega^\rho}\,, 
\end{align}
where the maximization is over all input states $\rho_A$.
The system $R$ is a reference system purifying $\rho_A$
and $G_1$ and $G_2$ are auxiliary quantum systems.
The first rate constraint reflects the communication required to reconstruct $B_1G_1$, thereby guaranteeing the reconstruction of $B_1$ in the pessimistic scenario. The second reflects the additional communication required to reconstruct $G_2$, using the systems reconstructed in the first stage and Bob's share $T_B$ of the correlation resource as side information. Together, these systems enable the reconstruction of the extended output $B_1B_2$ in the optimistic scenario.  The precise bounds are presented in Section~\ref{Section:Main Results}.

The main technical challenge is that the two simulations cannot be designed independently. Alice must use a common encoder, and the guaranteed and extended reconstructions must approximate the corresponding channels, including their correlations with an arbitrary reference system. To establish achievability, we develop a sequential reconstruction scheme. In the first stage, blind quantum source compression enables Bob to reconstruct the guaranteed output along with auxiliary quantum information using only the reliable link. In the second stage, when the unreliable resources are available, quantum state redistribution transfers the additional quantum information needed to reconstruct the extended output, using the systems reconstructed in the first stage and Bob's share of the entanglement resource as side information. Unlike the layered superposition-coding construction used for classical communication with unreliable entanglement assistance, our approach relies on the compatibility of successive quantum reconstruction operations.
Universality is established by combining permutation-covariant source compression with symmetrization of the redistribution
stage alone.
The converse establishes necessary communication rate constraints for arbitrary simulation protocols. Together, these results yield regularized inner and outer bounds on the quantum communication rate region.

A central technical ingredient of the achievability proof is a
universal procedure for the transfer of quantum information with quantum side information at the
receiver, which may be of independent interest. 
The optimal communication rates for quantum state redistribution
are well understood for tensor-power sources~\cite{Yard_Devetak_2009,devetak2008exact,% 
george2026r}.
Universal channel simulation, however, must accommodate
arbitrary input states, including states that are entangled
across channel uses.
A direct application of the
available one-shot bounds \cite{berta2016smooth}  leads to separate worst-case optimizations of two conditional entropies.
To overcome this difficulty, we coherently estimate a conditional entropy on a sublinear sample and
combine the resulting branch-dependent protocols with embezzling states, in the spirit of \cite{bennett2014quantum}, \cite{berta2011quantum}, and \cite{berta2016smooth}. For side information that is generated from the input by a prescribed isometry, we show
that the optimal quantum communication rate is half the maximal conditional mutual information
(Theorem~\ref{thm:transfer}). The estimation is performed locally by the sender and is reversed by the receiver,
without feedback, so that the scheme remains compatible with a common encoder. 
The remainder of the paper is organized as follows. Section~\ref{Section: Preliminaries} introduces the notation and reviews the necessary preliminaries. Section~\ref{Section: Channel Simulation with Unreliable Resources}  presents the  simulation model with unreliable resources and the coding definitions. % 
Section~\ref{Section:Main Results} introduces the main results
on channel simulation with unreliable resources and universal transfer with quantum side information.
Section~\ref{Section: Examples} demonstrates our results for the  qubit depolarizing channel and  erasure channel. Section~\ref{Section: One-Shot Analysis} provides the one-shot analysis. 
Sections~\ref{Section: Asymptotic Analysis} and \ref{Section: Converse proof} provide the asymptotic achievability and converse analyses. Section~\ref{Section: State transfer analysis} provides the analysis for universal state transfer with quantum side 
information.  Section~\ref{Section: Summary and Discussion} concludes the paper.
The proofs of the technical lemmas are deferred to the appendix.

\section{Preliminaries}
\label{Section: Preliminaries}

\subsection{Notation}
We introduce the notation and conventions used throughout the paper. A quantum system $A$ is associated with a finite-dimensional Hilbert space $\mathcal H_A$, where $|A|:=\dim\mathcal H_A$. The space of linear operators on $\mathcal H_A$ is denoted by $\mathfrak L(\mathcal H_A)$, and the set of density operators % 
by $\mathfrak D(\mathcal H_A):=\{\rho_A\geq0 \,:\;
\trace \rho_A=1\}$. We also denote the set of subnormalized states by
$
\mathfrak D_{\leq}(\mathcal H_A)
:=\{\rho_A\geq0 \,:\;
\trace \rho_A\leq1\}% 
$. 
The identity operator on $\mathcal H_A$ is denoted by $\identity_A$.
The trace norm of an operator $\mathsf{X}\in \mathfrak L(\mathcal H)$ is 
$\norm{\mathsf{X}}_1=\trace\sqrt{\mathsf{X}^\dagger \mathsf{X}}$.
The (normalized) trace distance between $\mathsf{X}_1$ and $\mathsf{X}_2$  is $\frac12 \norm{\mathsf{X}_1-\mathsf{X}_2}_1$.
For subnormalized states $\rho,\sigma\in\mathfrak D_{\leq}(\mathcal H)$, the generalized fidelity and purified distance are defined, respectively, as
\begin{align}
F(\rho,\sigma)
&:=
\left(
\norm{\sqrt{\rho}\sqrt{\sigma}}_1
+\sqrt{(1-\operatorname{Tr}\rho)
(1-\operatorname{Tr}\sigma)}
\right)^2
\,,
\label{Equation:Generalized fidelity}
\\
P(\rho,\sigma)&:=\sqrt{1-F(\rho,\sigma)}
\,.
\end{align}

For normalized states $\rho,\sigma\in\mathfrak D(\mathcal H)$, the generalized fidelity reduces to $F(\rho,\sigma)=\norm{\sqrt{\rho}\sqrt{\sigma}}_1^2$.
By the Fuchs-van de Graaf inequalities,
\begin{align}
    1-\sqrt{F(\rho,\sigma)}\leq
    \frac12 \norm{\rho-\sigma}_1\leq 
    P(\rho,\sigma) \,.
\end{align}
The purified-distance ball of radius $\varepsilon$ around $\rho$ is
\begin{align}
\mathfrak B^\varepsilon(\rho)
:=
\left\{
\widetilde\rho\in\mathfrak D_{\leq}(\mathcal H):
P(\widetilde\rho,\rho)\leq\varepsilon
\right\}
\,.
\end{align}

A quantum channel $\mathcal E_{A\to B}:\mathfrak L(\mathcal H_A)\to\mathfrak L(\mathcal H_B)$ is a completely positive and trace-preserving (CPTP) linear map. A Stinespring isometry of $\mathcal E_{A\to B}$ is an isometric map $\mathcal{U}_{A\to BE}^\mathcal{E}(\mathsf X)=\mathsf U\mathsf X\mathsf U^\dagger$ such that 
$\mathcal E_{A\to B}=\trace_E\circ \mathcal{U}_{A\to BE}$, where $\mathsf U$ is an isometry.
For a linear map $\mathcal F_{A\to B}$, the diamond norm is defined as
\begin{align}
\norm{\mathcal F_{A\to B}}_\diamond
:=
\sup_{\substack{\mathsf{X}_{AR}\in\mathfrak L(\mathcal H_A\otimes\mathcal H_R)
\\
\norm{\mathsf{X}_{AR}}_1=1}}
\norm{
(\mathcal F_{A\to B}\otimes\mathrm{id}_R)
(\mathsf{X}_{AR})
}_1
\,,
\end{align}
where $R$ is an auxiliary system with $|R|=|A|$, and $\mathrm{id}_R$ denotes the identity channel on $R$.

\subsection{Information Measures}
All logarithms are taken to base two. For nonzero positive semidefinite operators $\rho$ and $\sigma$, the Umegaki relative entropy is % 
\begin{align}
D(\rho||\sigma):=\trace\left[\rho(\log\rho-\log\sigma)\right]
\,,
\end{align}
if $\mathrm{supp}(\rho)\subseteq\mathrm{supp}(\sigma)$, and is $+\infty$ otherwise. The max-relative entropy and the fidelity-based min-relative entropy are defined, respectively, as
\begin{align}
D_{\max}(\rho||\sigma)
&
:=\inf\{\lambda\in\mathbb R:\rho\leq 2^\lambda\sigma\}
\,,
\\
D_{\min}(\rho|\sigma)
&
:=-\log\norm{\sqrt{\rho}\sqrt{\sigma}}_1^2
\,.
\end{align}
Here, the infimum of the empty set is $+\infty$, and $-\log 0:=+\infty$.

For a normalized state $\rho$ and a positive semidefinite operator $\sigma$, the lower and upper information-spectrum relative entropies are defined as \cite[Defs.~4.1 and~4.4]{DattaLeditzky2015}
\begin{align}
\underline D_s^\varepsilon(\rho||\sigma)
&
:=
\sup\left\{\gamma\in\mathbb R:
\trace(\rho-2^\gamma\sigma)_+
\geq 1-\varepsilon\right\}\,,
\\
\overline D_s^\varepsilon(\rho||\sigma)
&
:=
\inf\left\{\gamma\in\mathbb R:
\trace(\rho-2^\gamma\sigma)_+
\leq\varepsilon\right\}
\,,
\end{align}
where $\varepsilon\in(0,1)$, and $\mathsf{S}_+$ denotes the positive part of a Hermitian operator $\mathsf{S}$.

For a normalized bipartite state $\rho_{AB}$, the von Neumann entropy, conditional entropy, and quantum mutual information can be defined in terms of $D(\cdot||\cdot)$ as follows:

\begin{align}
&
H(A)_\rho
:=-D(\rho_A|\identity_A)
\,,
\\
&
H(A|B)_\rho
:=-\inf_{\sigma_B}
D(\rho_{AB}|\identity_A\otimes\sigma_B)
\,,
\\
&
I(A;B)_\rho
:=\inf_{\sigma_B}
D(\rho_{AB}|\rho_A\otimes\sigma_B)
\,,
\label{Equation:MI}
\end{align}
where the optimizations are over $\sigma_B\in\mathfrak D(\mathcal H_B)$. Equivalently,
$
H(A|B)_\rho
=H(AB)_\rho-H(B)_\rho
$ and
$
I(A;B)_\rho
=H(A)_\rho+H(B)_\rho-H(AB)_\rho$.
For a tripartite state $\rho_{ABC}$, the conditional mutual information admits the relative-entropy representation
\begin{align}
 I(A;B|C)_\rho=
D\!\left( \rho_{ABC}\middle\| \exp\left[ \log\rho_{AC} +\log\rho_{BC} -\log\rho_C \right] \right)
\,, 
\end{align}
where the operators in the exponent are implicitly extended to the full system $ABC$, and the expression is understood on the appropriate supports. Equivalently, $I(A;B|C)_\rho=H(A|C)_\rho+H(B|C)_\rho-H(AB|C)_\rho$.

The conditional min-entropy $H_{\min}(A|B)_\rho$ and max-information $I_{\max}(A;B)_\rho$ are obtained by replacing $D$ with $D_{\max}$ in the corresponding expressions in \eqref{Equation:MI}. Similarly, the conditional max-entropy $H_{\max}(A|B)_\rho$ is obtained by replacing $D$ with $D_{\min}$ in the expression for $H(A|B)_\rho$. These definitions extend to nonzero subnormalized states, with the optimizations over $\sigma_B$ restricted to normalized density operators. The unconditional min- and max-entropies are obtained by taking the conditioning system to be trivial. 
The smooth conditional min- and max-entropies are defined as
\begin{align}
H_{\min}^\varepsilon(A|B)_\rho
&
:=
\sup_{\widetilde\rho_{AB}\in\mathfrak B^\varepsilon(\rho_{AB})}
H_{\min}(A|B)_{\widetilde\rho},
\,,
\\
H_{\max}^\varepsilon(A|B)_\rho
&
:=
\inf_{\widetilde\rho_{AB}\in\mathfrak B^\varepsilon(\rho_{AB})}
H_{\max}(A|B)_{\widetilde\rho}
\,.
\end{align}

The information-spectrum entropies are defined with the upper and lower divergences interchanged:
\begin{align}
\underline H_s^\varepsilon(A)_\rho
&:=-\overline D_s^\varepsilon
(\rho_A||\identity_A)
\,,
\\
\overline H_s^\varepsilon(A)_\rho
&:=-\underline D_s^\varepsilon
(\rho_A|\identity_A)
\,.
\end{align}

\subsection{Post-Selection}
\label{Subsection: Post-selection}
The post-selection technique provides a useful tool for analyzing quantum protocols that are covariant under permutations of their input systems. It reduces the verification of a protocol on arbitrary input states to its evaluation on a purification of a de Finetti state \cite{christandl2009postselection}. This technique has been used to establish universal quantum channel simulation \cite{berta2011quantum} and to extend security proofs in quantum key distribution to coherent attacks \cite{nahar2024postselection}. 

In this paper, we employ post-selection to establish a diamond-norm simulation guarantee for arbitrary inputs, both when the unreliable resources are available and when they are absent.

\begin{definition}
[De Finetti State] 
\label{Definition: de Finetti State}
Let $R\cong A$, and let $d\psi_{AR}$ denote the unitarily invariant probability measure on pure states of $AR$, induced by the Haar measure. The de Finetti state on $A^nR^n$ is defined as
\begin{align}
\zeta_{A^nR^n}
:=
\int \psi_{AR}^{\otimes n}\,d\psi_{AR}
\,.
\end{align}
\end{definition}
We denote a purification of this state by $\ket{\zeta}_{A^nR^nR'}$. The purifying system $R'$ can be chosen such that
$% 
\abs{R'}
\leq(n+1)^{|A|^2-1}
$. % 
We now recall the post-selection theorem of Christandl, K\"onig, and Renner~\cite% 
{christandl2009postselection}, in the form stated by Berta, Christandl, and Renner~\cite[Prop.~D.4]{berta2011quantum}.

\begin{proposition}[Post-Selection, see {\cite[Prop.~D.4]{berta2011quantum}}]
\label{Proposition:Post_Selection}
Let $\mathcal E_{A^n\to B^n}$ and $\mathcal F_{A^n\to B^n}$ be CPTP maps.   % 
Suppose that for every permutation $\pi\in S_n$, there exists a CPTP map $\mathcal K_\pi$ on $B^n$ such that
\begin{align}
    (\mathcal{E}-\mathcal{F})\circ \mathcal U_\pi^A= {\mathcal K}_{\pi}\circ (\mathcal{E}-\mathcal{F})\,,
\end{align}
where $ \mathcal U_\pi^A$ denotes the unitary channel implementing the permutation $\pi$ on $A^n$. Then,
\begin{align}
\norm{\mathcal E-\mathcal F}_\diamond
\leq
(n+1)^{|A|^2-1}
\norm{
\big[(\mathcal E-\mathcal F)
\otimes\mathrm{id}_{R^nR'}\big]
(\zeta_{A^nR^nR'})
}_1\,.
\end{align}
\end{proposition}

The tools above will be employed in the formulation and analysis of quantum channel simulation with unreliable resources in the following sections.

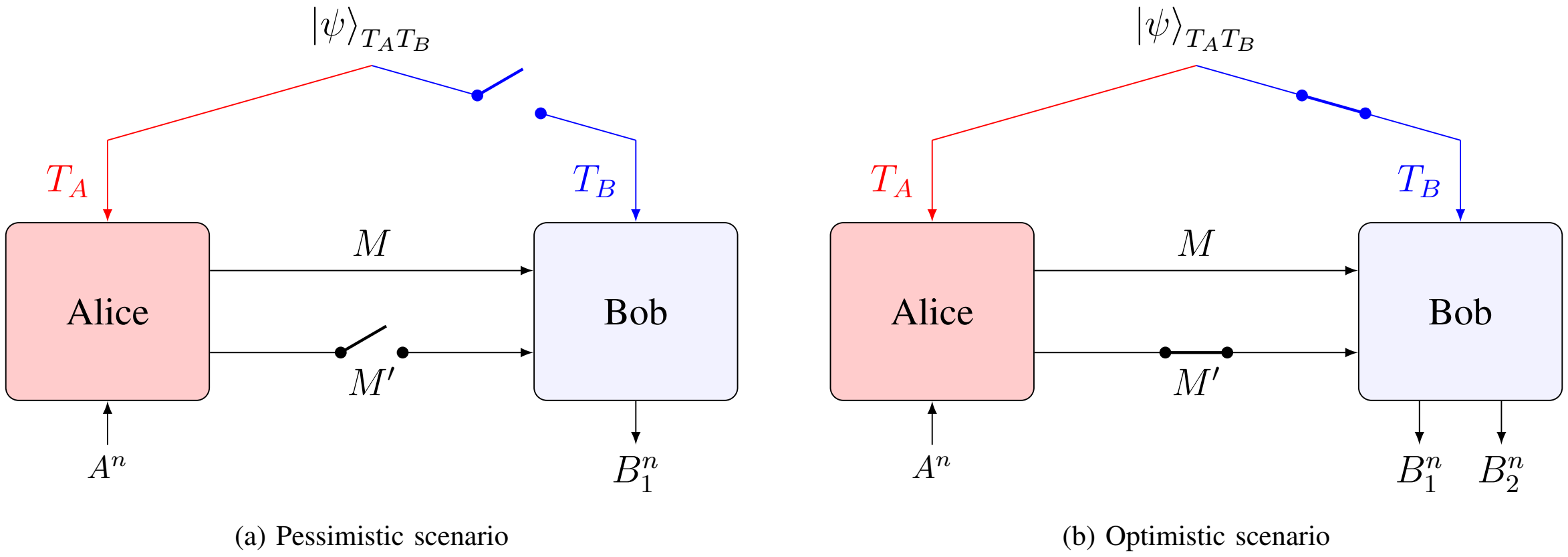
\begin{figure}[tb]
\centering

\newcommand{\simulationpanel}[1]{% 
    \resizebox{\linewidth}{!}{% 
        \begin{tikzpicture}[
            block/.style={
                draw,
                rounded corners,
                text width=2cm,
                align=center,
                minimum height=1.95cm
            },
            contact/.style={
                circle,
                fill,
                inner sep=0pt,
                minimum size=0.13cm
            },
            >=latex
        ]

        \node[block, fill=red!20] (Alice) at (-2.9,0) {\large Alice};
        \node[block, fill=blue!5] (Bob)   at ( 2.9,0) {\large Bob};

        \draw[->]
            ([yshift=0.45cm]Alice.east)
            -- node[midway, above=1pt] {\large $M$}
            ([yshift=0.45cm]Bob.west);

        \coordinate (ml) at (-0.34,-0.45);
        \coordinate (mr) at ( 0.34,-0.45);

        \draw ([yshift=-0.45cm]Alice.east) -- (ml);
        \draw[->] (mr) -- ([yshift=-0.45cm]Bob.west);

        \node[contact] at (ml) {};
        \node[contact] at (mr) {};
        \node[below=1pt] at (0,-0.45) {\large $M'$};

        \coordinate (source)    at (0,2.70);
        \coordinate (leftbend)  at (-2.9,1.88);
        \coordinate (rightbend) at ( 2.9,1.88);

        \node[above=1pt] at (source)
            {\large $\ket{\psi}_{T_A T_B}$};

        \draw[red] (source) -- (leftbend);
        \draw[red,->]
            (leftbend)
            -- node[midway, left=2pt] {\large $T_A$}
            (Alice.north);

        \path (source)
            -- coordinate[pos=0.40] (tl)
               coordinate[pos=0.64] (tr)
            (rightbend);

        \draw[blue] (source) -- (tl);
        \draw[blue] (tr) -- (rightbend);
        \draw[blue,->]
            (rightbend)
            -- node[midway, left=2pt] {\large $T_B$}
            (Bob.north);

        \node[contact, blue] at (tl) {};
        \node[contact, blue] at (tr) {};

        \draw[<-]
            (Alice.south) -- ++(0,-0.48)
            node[below] {$A^n$};

        \ifnum#1=0\relax
            \draw[line width=0.9pt]
                (ml) -- ++(0.50,0.29);
            \draw[blue, line width=0.9pt]
                (tl) -- ++(0.50,0.29);

            \draw[->]
                (Bob.south) -- ++(0,-0.48)
                node[below] {\large $B_1^n$};
        \else
            \draw[line width=0.9pt] (ml) -- (mr);
            \draw[blue, line width=0.9pt] (tl) -- (tr);

            \draw[->]
                ([xshift=-0.45cm]Bob.south) -- ++(0,-0.48)
                node[below] {\large $B_1^n$};

            \draw[->]
                ([xshift=0.45cm]Bob.south) -- ++(0,-0.48)
                node[below] {\large $B_2^n$};
        \fi

        \end{tikzpicture}% 
    }% 
}

\begin{minipage}[b]{0.40\linewidth}
    \centering
    \simulationpanel{0}\par\smallskip
    {\footnotesize (a) Pessimistic scenario\par}
\end{minipage}% 
\hspace{0.05\linewidth}% 
\begin{minipage}[b]{0.40\linewidth}
    \centering
    \simulationpanel{1}\par\smallskip
    {\footnotesize (b) Optimistic scenario\par}
\end{minipage}

\caption{% 
Quantum channel simulation with unreliable resources. 
(a) In the pessimistic scenario,
Bob receives only $M$.
(b) In the optimistic scenario, he receives both % 
$M$, $M'$, and has access to $T_B$. Alice uses the same encoder  % 
in both scenarios.
}
\label{Figure: Channel simulation with unreliable resources}
\end{figure}

\section{Channel Simulation with Unreliable Resources}
\label{Section: Channel Simulation with Unreliable Resources}
In this section, we introduce the quantum channel simulation setting with unreliable resources. Consider the network illustrated in Figure~\ref{Figure: Channel simulation with unreliable resources},
where imaginary switches represent the availability of  unreliable resources. Alice and Bob wish to simulate a quantum channel
$
\mathcal E_{A\to B_1B_2} % 
$ using two noiseless quantum communication links, 
one reliable and one unreliable, together with a bipartite correlation state $\psi_{T_A T_B}$. 
Alice always has access to her share $T_A$, whereas Bob's share $T_B$ may be unavailable.
Alice prepares two quantum messages, $M$ and $M'$, transmitted through the reliable and unreliable links, respectively. The availability of $M'$ and $T_B$ is assumed to be jointly determined by the resource status, which is known to Bob but not to Alice.
There is no restriction on the dimension of the correlation resource. % 

\begin{table}[bt]
\caption{% 
Operational Scenarios}
\label{tab:pessimistic-optimistic-scenarios}
{
\centering
\normalsize

\renewcommand{\arraystretch}{1.15}
\begin{tabular}{l|c|c}
    & Pessimistic scenario & Optimistic scenario \\
    \hline
    Available quantum messages      & $M $                 & $M M'$ \\
    
    Available correlation resource        & None & $T_B$          \\
    Reconstructed output             & $B_1 $               & $B_1 B_2$ \\
    Simulated channel  & $\mathcal{E}^{(1)}$ & $\mathcal{E}$
\end{tabular}

}
\end{table}

We distinguish between two operational scenarios, summarized in Table~\ref{tab:pessimistic-optimistic-scenarios}. In the \emph{pessimistic scenario}, the unreliable resources are absent, and Bob uses only the reliable message $M$ to reconstruct the system $B_1$. In the \emph{optimistic scenario}, the unreliable resources are available, and Bob uses both messages, together with $T_B$, to reconstruct the complete output $B_1B_2$. Alice employs the same encoding operation in both scenarios, independently of resource availability.

We refer to $B_1$ as the guaranteed output, since it must be reconstructed in both scenarios, and to $B_2$ as the additional output, since it is required only in the optimistic scenario. The complete output $B_1B_2$ is also called the extended output. Accordingly, we refer to $\mathcal E_{A\to B_1B_2}$ as the extended channel, and define the guaranteed channel as its marginal on $B_1$, namely,
\begin{align}
    \mathcal E^{(1)}_{A\to B_1} := \trace_{B_2}\circ \mathcal E_{A\to B_1B_2}
    \,. 
\end{align}

The model is motivated by the fragility of quantum communication resources, particularly entanglement, which can be lost or degraded during distribution and storage \cite{sangouard2011quantum}. Our approach follows the principle of \emph{reliability by design}: the system guarantees a baseline level of performance when the unreliable resources are absent, while enabling enhanced performance when they are available. Since Alice does not need to know the resource status, the protocol can operate without feedback or repeated resource-generation requests before encoding, avoiding the associated delays and potential further degradation of quantum resources. Bob's knowledge of the resource status is physically motivated by heralded entanglement generation, as illustrated in Figure~\ref{Figure:Swapping}, where Bob locally determines whether entanglement distribution succeeded \cite[Remark 2]{pereg2023communication}. Thus, the model provides a robust communication architecture that adapts to resource availability without requiring the transmitter to know the operating scenario.

\subsection{One-Shot Simulation}
\label{Subsection: One-shot simulation}
We first define the one-shot simulation code and its induced channels, followed by the asymptotic communication rate region.
The code must support both operating scenarios using the same encoding operation, while allowing Bob to choose his decoding operation according to the availability of the unreliable resources.
\begin{table}[bh]
\centering
\normalsize
\caption{Simulation Notation% 
}
\label{tab:terminology}

\renewcommand{\arraystretch}{1.15}
\begin{tabular}{l|l}
    Symbol & Description \\
    \hline
    $M$ & Reliable quantum message, transmitted through the reliable link \\
    $M^\prime$ & Unreliable quantum message, transmitted through the unreliable link \\
    $Q$ & Reliable quantum communication rate \\
    $Q^\prime$ & Unreliable quantum communication rate \\
    $\psi_{T_A T_B}$ & Pre-shared correlation state \\
    $T_A$ & Alice's share of the correlation resource, always available \\
    $T_B$ & Bob's share of the  correlation resource, which may be unavailable \\
    $B_1$ & Guaranteed output \\
    $B_2$ & Additional output \\
    $B_1B_2$ & Extended output \\
    $\mathcal{E}^{(1)}_{A\to B_1}$ & Guaranteed channel \\
    $\mathcal{E}_{A\to B_1B_2}$ & Extended channel \\
    Pessimistic scenario & The unreliable resources are absent \\
    Optimistic scenario & The unreliable resources are available
\end{tabular}
\end{table}

\begin{definition}[One-shot channel simulation code]
\label{Definition: One-shot channel simulation code}

A $(2^q,2^{q'})$ one-shot channel simulation code for the channel
$\mathcal{E}_{A\to B_1B_2}$ with unreliable resources consists of:

\begin{itemize}

    \item 
    A bipartite pure correlation state 
    $\psi_{T_AT_B}=\ketbra{\psi}_{T_AT_B}$, where Alice possesses $T_A$, and Bob has access to $T_B$ only in the optimistic scenario (see Table~\ref{tab:pessimistic-optimistic-scenarios}).

    \item Two quantum message systems $M$ and $M'$, with communication costs
    \begin{align}
        q=\log |M|  
        \,,\quad
        q'=\log |M'| 
        \,.
    \end{align}

    \item An encoding CPTP map used by Alice, 
    \begin{align}
        \mathcal{P}_{AT_A\to MM'}
        :
        \mathfrak{L}
        \left(
            \mathcal{H}_{A}
            \otimes
            \mathcal{H}_{T_A}
        \right)
        \to
        \mathfrak{L}
        \left(
            \mathcal{H}_{M}
            \otimes
            \mathcal{H}_{M'}
        \right)
        \,.
    \end{align}

    \item Two decoding CPTP maps used by Bob,
    \begin{align}
        &\mathcal{D}^{*}_{M\to B_1}
        :
        \mathfrak{L}
        \left(
            \mathcal{H}_{M}
        \right)
        \to
        \mathfrak{L}
        \left(
            \mathcal{H}_{B_1}
        \right)
        \intertext{and}
        &\mathcal{D}_{MM'T_B\to B_1B_2}
        :
        \mathfrak{L}
        \left(
            \mathcal{H}_{M}
            \otimes
            \mathcal{H}_{M'}
            \otimes
            \mathcal{H}_{T_B}
        \right)
        \to
        \mathfrak{L}
        \left(
            \mathcal{H}_{B_1}
            \otimes
            \mathcal{H}_{B_2}
        \right)  
        \,.
    \end{align}

\end{itemize}
Alice encodes the quantum message pair $M M'$ regardless of resource availability. She applies the encoding map $\mathcal{P}_{A T_A\to M M'}$ to the channel input $A$ and her share $T_A$ of the correlation resource.
In the pessimistic scenario, Bob receives only $M$ and applies  the decoding map $\mathcal{D}^*_{M \to B_1}$ to reconstruct the guaranteed output, $B_1$.
In the optimistic scenario, Bob receives $MM'$ and has access to the entanglement share $T_B$.
He then applies $\mathcal{D}_{M M' T_B\to B_1B_2}$ to reconstruct the extended output, $B_1 B_2$.

The code induces two quantum channels, corresponding to the pessimistic and optimistic scenarios, respectively. For every input state $\rho_A$, they are given by
\begin{align}
        &\mathcal{F}^{*}_{A\to B_1}(\rho_A)
    =
    \mathcal{D}^{*}_{M\to B_1}
    \left[
        \operatorname{Tr}_{M'}
        \left[
            \left(
                \mathcal{P}_{AT_A\to MM'}
                \otimes
                \operatorname{id}_{T_B}
            \right)
            \left(
                \rho_A
                \otimes
                \psi_{T_A}
            \right)
        \right]
    \right]
    \label{Equation:Effective channel pessimistic}
    \intertext{and}
    &\mathcal{F}_{A\to B_1B_2}(\rho_A)
    =
    \mathcal{D}_{MM'T_B\to B_1B_2}
    \left[
        \left(
            \mathcal{P}_{AT_A\to MM'}
            \otimes
            \operatorname{id}_{T_B}
        \right)
        \left(
            \rho_A
            \otimes
            \psi_{T_AT_B}
        \right)
    \right]\,,
    \label{Equation:Effective channel optimistic}
\end{align}
where $\psi_{T_A}=\trace_{T_B}(\psi_{T_AT_B})$. Both induced channels are determined by the same encoding map, while Bob's decoding operation depends on resource availability.

For a fixed input state $\rho_A$, with purification $\phi^\rho_{RA}$, we define the corresponding trace-distance simulation errors as
\begin{align}
\delta_e^*(\rho_A)
&:=\frac12
\norm{
(\mathrm{id}_R\otimes\mathcal F^*)
(\phi^\rho_{RA})\
-
(\mathrm{id}_R\otimes\mathcal E^{(1)})
(\phi^\rho_{RA})
}_1
\intertext{and}
\delta_e(\rho_A)
&:=\frac12
\norm{
(\mathrm{id}_R\otimes\mathcal F)
(\phi^\rho_{RA})
-
(\mathrm{id}_R\otimes\mathcal E)
(\phi^\rho_{RA})
}_1
\,.
\end{align}
The universal simulation errors are measured by the diamond norm:
\begin{align}
\label{Equation: universal simulation errors}
d_e^*
&:=\frac12\norm{\mathcal F^* - \mathcal E^{(1)}}_\diamond \,,\quad
d_e
:=\frac12\norm{\mathcal F -\mathcal E}_\diamond \,.
\end{align}

Thus, $\delta_e^*(\rho_A)$ and $\delta_e(\rho_A)$ quantify the simulation errors for a fixed input state, while $d_e^*$ and $d_e$ quantify the worst-case errors over arbitrary inputs. % 
Ultimately, the code must approximate the guaranteed channel in the pessimistic scenario and the extended channel in the optimistic scenario, uniformly over all input states.
\end{definition}

\subsection{Block Simulation}
The preceding definition concerns a single use of the channel and therefore specifies communication
costs $q$ and $q'$, rather than asymptotic rates. 
We now extend the one-shot formulation to the asymptotic setting.  For each blocklength $n$, consider a simulation code for $n$ uses of the extended channel $\mathcal E_{A\to B_1B_2}^{\otimes n}$. Let $q(n)$ and $q'(n)$ denote its reliable and unreliable communication costs, and let $d_e^*(n)$ and $d_e(n)$ denote the corresponding simulation errors.

\begin{definition}[Achievable rates]
\label{Definition: Achievable rates}

A rate pair $(Q,Q')$ is achievable for channel simulation with unreliable
resources if there exists a sequence of one-shot channel
simulation codes for
$\mathcal{E}_{A\to B_1B_2}^{\otimes n}$ % 
such that
\begin{align}
    \limsup_{n\to\infty}
    \frac{q{(n)}}{n}
    &\leq Q
    \,,\quad
    \limsup_{n\to\infty}
    \frac{q'{(n)}}{n}
    \leq Q'
\end{align}
and
\begin{align}
    \lim_{n\to \infty } d^*_e(n) =% 
    \lim_{n\to \infty} d_e(n) =0 % 
    \,.
\end{align}
\end{definition}
The terminology and notation used thus far are summarized in Table~\ref{tab:terminology}. We now define the simulation rate region.
\begin{definition}[Rate region]
\label{Definition: Rate region}

The quantum communication rate region
$\mathcal{C}_Q(\mathcal{E})$ is the closure of the set of all achievable
rate pairs $(Q,Q')$ for the simulation of
$\mathcal{E}_{A\to B_1B_2}$ with unreliable resources.
\end{definition}

The rate region $\mathcal C_Q(\mathcal E)$ characterizes the tradeoff between the reliable and unreliable quantum communication rates required to satisfy both simulation objectives. In particular, the reliable rate $Q$ guarantees the reconstruction of $B_1$ when the unreliable resources are absent, while the unreliable rate $Q'$ enables the reconstruction of the extended output $B_1B_2$ when these resources are available. Both requirements must be satisfied by a common encoder, independently of resource availability.

\begin{remark}[Elementary outer bound]
\label{Remark: Elementary outer bound}
Allowing entanglement assistance in both the pessimistic and optimistic scenarios can only enlarge the achievable rate region. Hence, by the quantum reverse Shannon theorem,
\begin{align}
    \mathcal{C}_Q(\mathcal{E})\subseteq
        \left\{
            (Q,Q')
            :
            \begin{array}{l}
                \displaystyle
                Q
                \geq             
                Q_{\text{EA}}(\mathcal{E}^{(1)})
                \\
                \displaystyle
                Q+Q'
                \geq             
                Q_{\text{EA}}(\mathcal{E})
            \end{array}
        \right\}\,,
\end{align}
where $Q_{\text{EA}}$ is defined in \eqref{Equation:Q_EA_Capacity}. The first inequality follows from the communication requirement for simulating the guaranteed channel, whereas the second follows from that for simulating the extended channel.
\end{remark}

\begin{remark}[Time sharing]
\label{Remark:TimeSharing}
The rate region $\mathcal{C}_Q(\mathcal{E})$ is convex. Indeed, consider two achievable
rate pairs, and let $\lambda\in[0,1]$. Alice and Bob can apply a code for the first pair
to the first $\lambda n$ channel uses, and a code for the second pair to the remaining
$(1-\lambda)n$ uses. The encoder of the combined code is the tensor product of the two
encoders, and thus remains independent of the resource status. In each scenario, the
induced channel is the tensor product of the two induced channels. Hence, the diamond-norm
error of the combined code is at most the sum of the two errors, and the communication
rates are the corresponding convex combination of the two rate pairs.
\end{remark}

\section{Main Results}
\label{Section:Main Results}
We now present our main results for quantum channel simulation with unreliable resources. We first introduce a layered extension of the target channel, which provides a common representation of the guaranteed and extended outputs. We then establish a one-shot achievability result based on sequential reconstruction and present regularized inner and outer bounds of the quantum communication rate region.
Our analysis has also led to a single-letter characterization of
universal quantum information transfer with isometrically generated side information (Theorem~\ref{thm:transfer}),
which extends the entanglement-assisted rate of the quantum reverse Shannon theorem to a receiver
with quantum side information.

\subsection{Layered Extensions}
\label{Subsection:Extension}
The two simulation requirements impose a common structure on the encoding operation. In the pessimistic scenario, Bob must reconstruct the guaranteed output $B_1$ without access to the unreliable resources. In the optimistic scenario, the same encoding must enable Bob to reconstruct the extended output $B_1B_2$, using the additional quantum message and his share of the correlation resource.

We formalize this structure through the following definition.

\begin{definition}[Layered Extension] 
\label{Definition: Layered extension}
Let $\mathcal F^*_{A\to B_1}$ and $\mathcal F_{A\to B_1 B_2}$ be two quantum channels with a common input space. 
A layered extension of the channel pair $(\mathcal F^*,\mathcal F)$ consists of:
\begin{enumerate}
    \item 
A bipartite pure state $\psi_{T_AT_B}$, representing the correlation resource,
\item
an isometric map
$
\mathcal{V}_{AT_A\to B_1G_1G_2E}
$, and
\item
a recovery channel
$
\mathcal{K}_{B_1G_1G_2T_B\to B_1B_2}
$,
\end{enumerate}
satisfying the following conditions:
\begin{enumerate}[(i)]
\item
 Guaranteed-output consistency:
 \begin{subequations}
    \label{Equation:Region-conditions}
    \begin{align}
        \trace_{G_1 G_2 ET_B}\circ \mathcal V_{AT_A\to B_1G_1G_2E}(\cdot_A\otimes {\psi}_{T_AT_B})=\mathcal{F}^*_{A\to B_1} \,.
         \label{Equation:Unavailable-condition}
    \end{align}
\item  
Extended-output recovery:
\begin{align}
        \mathcal{K}_{B_1 G_1 G_2 T_B\to B_1 B_2}\circ
        \mathrm{Tr}_E\circ \mathcal{V}_{AT_A\to B_1G_1G_2E} (\cdot_A\otimes {\psi}_{T_AT_B})=\mathcal{F}_{A\to B_1 B_2}
        \,.
        \label{Equation:Available-condition}
    \end{align}
     \end{subequations}
\end{enumerate}
\end{definition}

For an input state $\rho_A$ with purification $\phi^\rho_{RA}$, define
\begin{align}
\label{Equation: Layered extension state}
\omega^\rho_{RB_1G_1G_2ET_B}
:=
(\mathrm{id}_R\otimes \mathcal{V}_{AT_A\to B_1G_1G_2E}\otimes\mathrm{id}_{T_B})
(\phi^\rho_{RA}\otimes\psi_{T_AT_B})
\,.
\end{align}
The first condition ensures that
$% 
{\omega^\rho_{RB_1}}=(\mathrm{id}_R\otimes\mathcal{F}^*_{A\to B_1})(\phi^{\rho}_{RA})
$, % 
while the second guarantees that
$(\mathrm{id}_R\otimes \mathcal{K}_{B_1 G_1 G_2 T_B\to B_1 B_2})(\omega^\rho_{RB_1 G_1 G_2 E T_B})=
(\mathrm{id}_R\otimes\mathcal{F}_{A\to B_1 B_2})(\phi_{RA})$.
We denote a layered extension by $(\psi,\mathcal V,\mathcal{K})$, and let
\begin{align}
\mathscr L(\mathcal F^*,\mathcal F)
\end{align}
denote the set of all layered extensions satisfying \eqref{Equation:Unavailable-condition} and \eqref{Equation:Available-condition}.

In our channel simulation scheme, we will take $\mathcal{F}^*=\mathcal{E}^{(1)}$ and $\mathcal{F}=\mathcal{E}$.

\begin{remark}
The definition does not require \(\mathcal F^*\) to coincide with the marginal channel \(\operatorname{Tr}_{B_2}\circ\mathcal F\). This generality will be useful in the converse proof.
\end{remark}

\subsection{One-Shot Achievability}
We first consider channel simulation for a fixed input state. The coding scheme is based on sequential reconstruction, combining blind quantum source compression for the guaranteed output with quantum state redistribution for the extended output.

\begin{theorem} [One-Shot Fixed-Source Achievability] 
\label{Theorem: One-shot fixed-source achievability result}
Let $\rho_A$ be a fixed input state with purification $\phi^\rho_{RA}$,  let $(\psi,\mathcal V,\mathcal{K})\in\mathscr L(\mathcal E^{(1)},\mathcal{E})$ be a layered extension of the target channel, $\mathcal E_{A\to B_1B_2}$, where 
$\mathcal{E}^{(1)}_{A\to B_1}\equiv \trace_{B_2}\circ\mathcal E_{A\to B_1B_2}$, and let 
$\omega^\rho$
be the state in \eqref{Equation: Layered extension state}.
Let $\varepsilon_0,\ldots,\varepsilon_4\in(0,1)$
be such that 
\begin{align}\label{eq:erd}
\varepsilon_{\mathrm{rd}}:=8\varepsilon_1+8\varepsilon_2+4\sqrt{3\varepsilon_3}+\sqrt{3\varepsilon_4}<1 
\,.
\end{align}
Then, there exists a % 
one-shot channel simulation code with unreliable resources such that
\begin{align}
q
&\leq
\overline H_s^{\varepsilon_0/2}
(B_1G_1)_{\omega^\rho}
\,,
\label{eq:t2q}
\\
q'
&\leq
\frac12 H_{\max}^{\varepsilon_1}
(G_2|B_1G_1T_B)_{\omega^\rho}
-
\frac12 H_{\min}^{\varepsilon_2}
(G_2|RB_1G_1T_B)_{\omega^\rho}
+
\log\frac1{\varepsilon_3}
+\log\frac1{\varepsilon_4}+2
\,,
\label{eq:t2qp}
\end{align}
and 
\begin{align}
\delta_e^*(\rho_A)
&\leq \sqrt{\varepsilon_0}
\,,\quad
\delta_e(\rho_A)
\leq
\sqrt{\varepsilon_0}
+\varepsilon_{\mathrm{rd}}
\,.
\end{align}
\end{theorem}
The proof of Theorem~\ref{Theorem: One-shot fixed-source achievability result}
is given in Section~\ref{Section: One-Shot Analysis}.
Here, \(q=\log|M|\) and \(q'=\log|M'|\) are the reliable and unreliable quantum communication costs, respectively, while \(\delta_e^*(\rho_A)\) and \(\delta_e(\rho_A)\) are the fixed-source simulation errors defined in Subsection~\ref{Subsection: One-shot simulation}.

The coding scheme proceeds in two stages. Initially, Alice holds the systems 
$B_1G_1G_2$ generated by the layered extension. In the first stage, she applies blind quantum source compression \cite{DattaLeditzky2015,datta2017correction} to 
$B_1G_1$ and transmits the compressed system through the reliable link. Bob decompresses the message to reconstruct $B_1G_1$. 
In the pessimistic scenario, he discards $G_1$, leaving the guaranteed output $B_1$.
In the optimistic scenario, Bob also receives the unreliable message and has access to $T_B$. The protocol then proceeds to the second stage, in which Alice transfers $G_2$ to Bob through quantum state redistribution \cite{berta2016smooth}, using $B_1G_1T_B$ as side information at the receiver. Bob subsequently applies the recovery channel $\mathcal{K}$ to reconstruct the extended output $B_1B_2$.

Theorem~\ref{Theorem: One-shot fixed-source achievability result} establishes a fixed-source simulation guarantee. The extension to universal channel simulation, with vanishing diamond-norm errors for arbitrary input states, is addressed in the next section. % 

\subsection{Asymptotic Rate Region}
\label{Subsection: Capacity Theorem}
We now consider the asymptotic simulation of the extended channel $\mathcal E_{A\to B_1B_2}$. For a layered extension $(\psi,\mathcal V,\mathcal{K})\in\mathscr L(\mathcal F^*,\mathcal F)$, let $\omega^\rho$ denote the state induced by an input state $\rho_A$, as defined in \eqref{Equation: Layered extension state}.
Define the following single-letter region:
\begin{align}
    \mathcal{R}_Q(\mathcal F^*,\mathcal F)
    &:=
        \bigcup_{(\psi,\mathcal V,\mathcal{K})\in\mathscr{L}(\mathcal F^*,\mathcal F)}
        \left\{
            (Q,Q')
            :
            \begin{array}{l}
                \displaystyle
                Q
                \geq             
                \max_{\rho_{A}}
                H(B_1 G_1)_{\omega^{\rho}}
                \\
                \displaystyle
                Q'
                \geq
                \frac{1}{2}
                \max_{\rho_{A}}
                I
                \left(
                    G_2;R
                    \middle|
                    B_1 G_1 T_B
                \right)_{\omega^{\rho}}
            \end{array}
        \right\}\,.
        \label{Equation: Rate region}
\end{align}
Here, $R$ is a reference system purifying the channel input $\rho_A$. The maximizations are over all input states, while the union is over layered extensions satisfying the consistency and recovery conditions in Definition~\ref{Definition: Layered extension}. 
Our main result is regularized inner and outer bounds on
the quantum communication rate region. % 
\begin{theorem}[Asymptotic Rate Region Bounds]
\label{Theorem: Asymptotic channel simulation}
Consider the simulation of a quantum channel $\mathcal{E}_{A\to B_1B_2}$ with
unreliable resources. The quantum communication rate region satisfies the following.
\begin{enumerate}[1)]
    \item \emph{Inner Bound:} 
    The region $\mathcal{R}_Q(\mathcal E^{(1)},\mathcal E)$ is achievable.
Furthermore, % 
\begin{align}
    \mathcal{C}_Q(\mathcal{E})
    \supseteq \mathrm{cl}\left [\bigcup_{n=1}^\infty \frac{1}{n}\mathcal{R}_Q(\mathcal{E}^{(1)\otimes n},\mathcal{E}^{\otimes n})\right]
    \,.
        \label{Equation: Regularized region}
\end{align}

\item \emph{Outer Bound:}
\begin{align}
    \mathcal{C}_Q(\mathcal{E})
    \subseteq 
    \bigcap_{\varepsilon>0} \mathrm{cl}\left [ \bigcup_{n=1}^\infty \frac{1}{n} \bigcup_{
\substack{ (\mathcal{F}^*,\mathcal{F}):\\ 
\norm{\mathcal{F}^*-\mathcal{E}^{(1)\otimes n}}_\diamond\leq \varepsilon \,,
\\
\norm{\mathcal{F}-\mathcal{E}^{\otimes n}}_\diamond\leq \varepsilon}
    }
    \mathcal{R}_Q(\mathcal F^*,\mathcal F) \right]
    \,.
\end{align}

\end{enumerate}
\end{theorem}
The proof of Theorem~\ref{Theorem: Asymptotic channel simulation}
is given in Sections~\ref{Section: Asymptotic Analysis} and \ref{Section: Converse proof}, where achievability is shown in Section~\ref{Section: Asymptotic Analysis} and the converse part in 
Section~\ref{Section: Converse proof}.
The theorem establishes regularized inner and outer bounds. 
The two bounds in \eqref{Equation: Rate region} reflect the structure of the sequential decoding scheme. 
The inner bound uses
exact layered extensions of $\mathcal{E}^{\otimes n}$, whereas the outer bound includes
arbitrarily small errors in the two channel identities through smoothing of the channel pair.
The entropy $H(B_1G_1)_{\omega^\rho}$ determines the reliable communication cost of the blind source-compression stage. 
The conditional mutual information $I(G_2;R|B_1G_1T_B)_{\omega^\rho}$ determines the additional communication cost of the state-redistribution stage, where the systems reconstructed in the first stage serve as side information, together with Bob's share of the correlation resource. The optimization over layered extensions captures the tradeoff between these two communication requirements.

The achievability proof builds on the one-shot construction in Theorem~\ref{Theorem: One-shot fixed-source achievability result}, together with a universalization argument that ensures vanishing diamond-norm simulation errors. The converse establishes the corresponding regularized rate constraints for arbitrary simulation codes, without restricting their encoding and decoding operations to the sequential architecture.

We next discuss special cases of the model.

\begingroup
\providecommand{\ket}[1]{\left|#1\right\rangle}

\def\limitingcasepanel#1#2{% 
    \begin{minipage}[b]{0.40\linewidth}
        \centering
        \resizebox{\linewidth}{!}{% 
            \begin{tikzpicture}[
                block/.style={
                    rectangle,
                    draw,
                    rounded corners,
                    text width=2cm,
                    minimum height=1.05cm,
                    align=center
                },
                contact/.style={
                    circle,
                    fill,
                    inner sep=0pt,
                    minimum size=0.13cm
                },
                >=latex
            ]

            \node[block, fill=red!20] (Alice) at (-2.90,0) {\large Alice};
            \node[block, fill=blue!5] (Bob)   at ( 2.90,0) {\large Bob};

            \coordinate (source)    at (0,2.255);
            \coordinate (leftbend)  at ([yshift=0.90cm]Alice.north);
            \coordinate (rightbend) at ([yshift=0.90cm]Bob.north);

            \node[above=1pt] at (source)
                {$\ket{\psi}_{T_A T_B}$};

            \draw[red] (source) -- (leftbend);
            \draw[red,->]
                (leftbend)
                -- node[midway, left=2pt] {\large $T_A$}
                (Alice.north);

            \path (source)
                -- coordinate[pos=0.40] (entLeft)
                   coordinate[pos=0.64] (entRight)
                (rightbend);

            \draw[blue] (source) -- (entLeft);
            \draw[blue] (entRight) -- (rightbend);
            \draw[blue,->]
                (rightbend)
                -- node[midway, left=2pt] {\large $T_B$}
                (Bob.north);

            \ifnum#2=0\relax
                \draw[blue, line width=0.9pt]
                    (entLeft) -- ++(0.50,0.29);
            \else
                \draw[blue, line width=0.9pt]
                    (entLeft) -- (entRight);
            \fi

            \node[contact, blue] at (entLeft) {};
            \node[contact, blue] at (entRight) {};

            \ifnum#1=1\relax
                \draw[->]
                    (Alice.east)
                    -- node[midway, above=1pt] {\large $M$}
                    (Bob.west);
            \else
                \ifnum#2=1\relax
                    \coordinate (msgLeft)  at (-0.34,0);
                    \coordinate (msgRight) at ( 0.34,0);

                    \draw (Alice.east) -- (msgLeft);
                    \draw[line width=0.9pt] (msgLeft) -- (msgRight);
                    \draw[->] (msgRight) -- (Bob.west);

                    \node[contact] at (msgLeft) {};
                    \node[contact] at (msgRight) {};
                    \node[above=1pt] at (0,0) {\large $M^\prime$};
                \fi
            \fi

            \draw[<-]
                (Alice.south) -- ++(0,-0.48)
                node[below] {$A^n$};

            \ifnum#1=1\relax
                \ifnum#2=0\relax
                    \draw[->]
                        (Bob.south) -- ++(0,-0.48)
                        node[below] {\large $B_1^n$};
                \else
                    \draw[->]
                        ([xshift=-0.45cm]Bob.south) -- ++(0,-0.48)
                        node[below] {\large $B_1^n$};
                    \draw[->]
                        ([xshift=0.45cm]Bob.south) -- ++(0,-0.48)
                        node[below] {\large $B_2^n$};
                \fi
            \else
                \ifnum#2=0\relax
                    \draw[->]
                        (Bob.south) -- ++(0,-0.48)
                        node[below] {\large $\vphantom{B_2^n}\varnothing$};
                \else
                    \draw[->]
                        (Bob.south) -- ++(0,-0.48)
                        node[below] {\large $B_2^n$};
                \fi
            \fi

            \end{tikzpicture}% 
        }\par\smallskip

        \ifnum#2=0\relax
            {\footnotesize (a) Pessimistic scenario\par}
        \else
            {\footnotesize (b) Optimistic scenario\par}
        \fi
    \end{minipage}% 
}

\begin{figure}[tb]
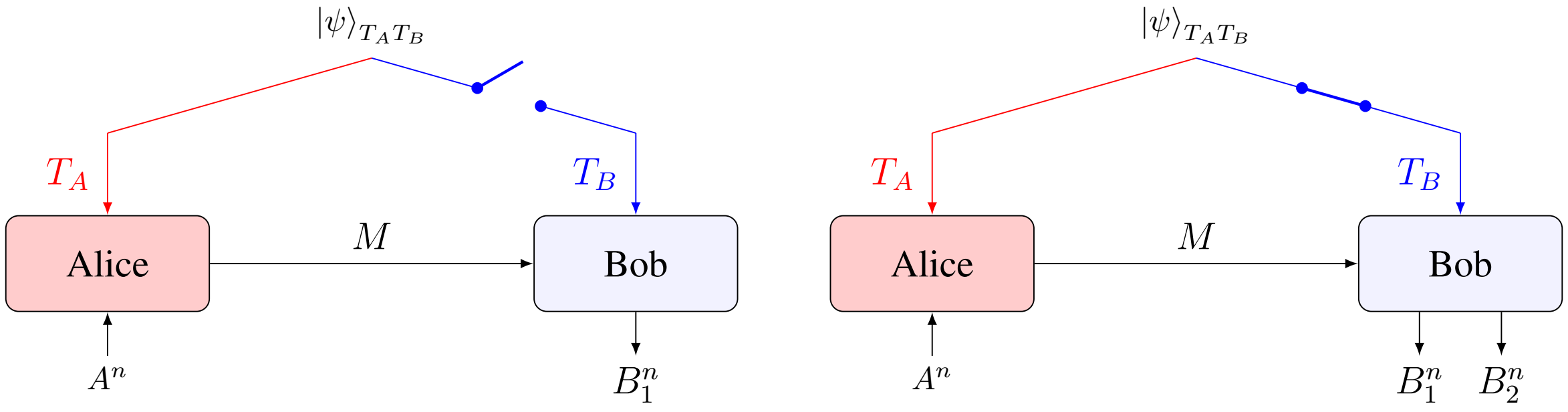

    \centering
    \limitingcasepanel{1}{0}% 
    \hspace{0.05\linewidth}% 
    \limitingcasepanel{1}{1}

    \caption{% 
    Limiting case $Q^\prime=0$: Alice transmits only the
    reliable quantum message $M$.
    (a) In the pessimistic scenario, Bob uses $M$ to
    reconstruct the guaranteed output $B_1^n$.
    (b) In the optimistic scenario, Bob additionally
    uses his resource share $T_B$ to reconstruct
    $B_1^nB_2^n$.
    Alice employs the same encoder in both scenarios.}
    \label{Figure: Simulation limiting cases - only Q}
\end{figure}

\begin{figure}[tb]
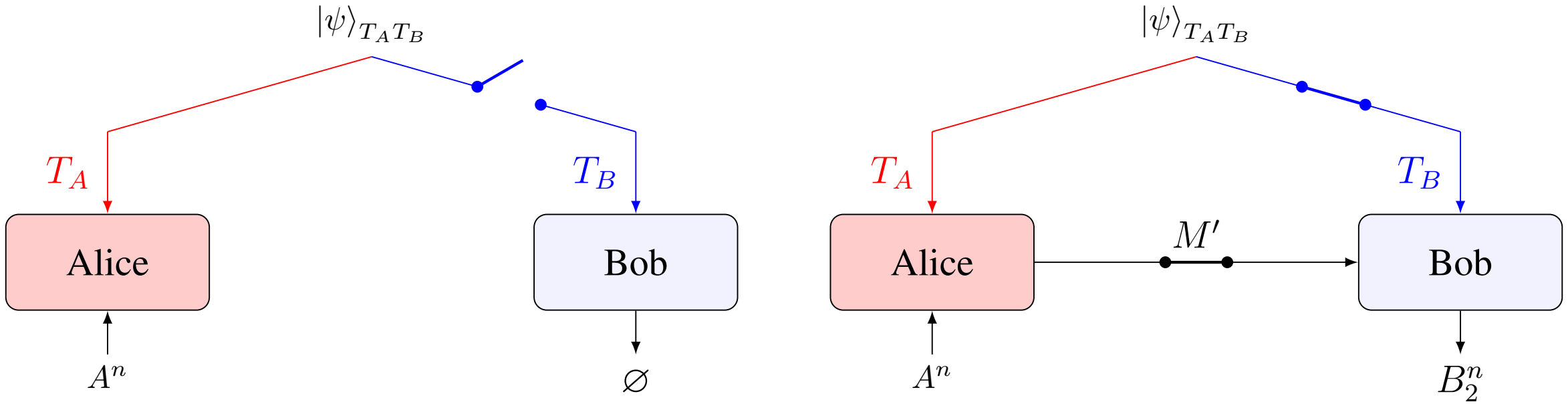

    \centering
    \limitingcasepanel{2}{0}% 
    \hspace{0.05\linewidth}% 
    \limitingcasepanel{2}{1}

    \caption{% 
    Limiting case $Q=0$: Alice transmits only the
    unreliable quantum message $M^\prime$.
    (a) In the pessimistic scenario, neither $M^\prime$
    nor $T_B$ is available, and Bob has an empty
    output system.
    (b) In the optimistic scenario, Bob uses
    $M^\prime$ and $T_B$ to reconstruct $B_2^n$.
    Alice employs the same encoder in both scenarios.}
    \label{Figure: Simulation limiting cases - only Q'}
\end{figure}

\endgroup

\begin{remark}[Unreliable Entanglement Assistance]
 Consider the special case where quantum communication is reliable, but entanglement assistance remains unreliable. This setting is particularly natural, as the availability of entanglement may vary independently of the communication link. It is captured by our model by setting $Q'=0$, so that Alice transmits only the reliable quantum message $M$, as illustrated in Figure~\ref{Figure: Simulation limiting cases - only Q}. Choosing $G_2$ to be trivial, the achievable rate conditions reduce to
\begin{align}
Q\geq
\max_{\rho_A}H(B_1G_1)_{\omega^\rho} 
 \,,\quad
  Q'=0
\,.
\end{align}
 Alice encodes the systems $B_1G_1$ into a quantum message $M$, which Bob receives in both scenarios. When entanglement assistance is unavailable, Bob reconstructs $B_1G_1$ and discards $G_1$, leaving the guaranteed output $B_1$. When entanglement assistance is available, Bob additionally uses $T_B$ to reconstruct the extended output 
$B_1B_2$. Thus, the simulation guarantees a partial output regardless of entanglement availability, while exploiting the correlation resource to recover the complete output when possible.

\end{remark}

\begin{remark}[Quantum Reverse Shannon Theorem]
Consider the special case where the guaranteed output $B_1$ is trivial. In this setting, no reconstruction is required in the pessimistic scenario, and we may set $Q=0$. The simulation problem then reduces to conventional entanglement-assisted quantum channel simulation in the optimistic scenario, as illustrated in Figure~\ref{Figure: Simulation limiting cases - only Q'}. By the quantum reverse Shannon theorem of Bennett et al.~\cite{bennett2014quantum}, the minimum unreliable quantum communication rate is
\begin{align}
    Q_{\text{EA}}(\mathcal{E})=\frac12\max_{\rho_A}
I(R;B_2)_{\omega^\rho}
\,,
\end{align}
where $\omega^\rho_{RB_2}=(\mathrm{id}_R\otimes\mathcal E)(\phi^\rho_{RA})$. This can be % 
recovered from our rate region by choosing $G_1$ and $T_B$ to be trivial and $G_2=B_2$, with the recovery map given by the identity. Thus, the conventional quantum reverse Shannon theorem is recovered as a special case of our unreliable-resource formulation.

\end{remark}

\begin{remark}[Unassisted Channel Simulation]
    If $B_2$ is trivial, unreliable resources are unnecessary. 
    The setting essentially reduces to unassisted channel simulation.
    For a fixed input state, 
    we obtain
    \begin{align}
        Q\geq \min_{\mathcal V} H(B_1 G_1)_{\omega^\rho}
    \end{align}
    by taking  $G_2$, $T_A$, and $T_B$ to be trivial and optimizing over the  Stinespring environment. The expression on the right-hand side is known as the 
    \emph{entanglement of purification}.
\end{remark}

\begin{remark}[Relation to Previous Work] For tensor-power sources, the optimal rates of quantum state redistribution were established in \cite{devetak2008exact,Yard_Devetak_2009}. Channel simulation with quantum side information at the receiver was studied in \cite{luo2009channel} for classical channels and in \cite{wilde2013quantum}  for quantum channels. For a fixed layered extension and a tensor-power input, the decoding operation involves state redistribution, and its rate is that of the feedback simulation in \cite[Th. 13]{wilde2013quantum}. The optimization over layered extensions is analogous to the splitting of the environment in the non-feedback simulation of \cite[Th. 14]{wilde2013quantum}, although a layered extension must in addition reproduce the guaranteed output. As observed in \cite[Th. 15]{wilde2013quantum}, if the maximization is taken over unrestricted joint states of the input and the side information, then the worst-case rate coincides with that of the conventional quantum reverse Shannon theorem, so that side information offers no advantage in that formulation. In our setting, in contrast, the side information $B_1 G_1 T_B$ is generated from the input by a prescribed isometry, and the maximum in \eqref{Equation: Rate region} is over the input state alone. The rate can therefore benefit from the correlations between the input and the side information.
A related strategy was recently developed in \cite{desruisseaux2026asymptotic} for channel simulation with classical inputs and classical side information at the receiver, where the parties estimate the joint type and then apply state redistribution to a type-constrained de~Finetti state. The extension to quantum inputs was left open there. 
Here, we address quantum inputs and quantum side information. The task differs from state redistribution in the sense of \cite{devetak2008exact,Yard_Devetak_2009} in one respect. The correlations of the reconstructed systems $B_1 G_1 T_B G_2$ with an arbitrary reference are preserved, but the system $E$ of the sender need not be preserved, since the simulation discards it. We therefore speak of a transfer of $G_2$, as discussed in the next section. 
\end{remark}

\subsection{A Universal Transfer Theorem}\label{sec:transfer}
As a consequence of our analysis, we obtain a characterization of universal state transfer with quantum side information. This problem is of independent interest in quantum Shannon theory and quantum information complexity. Bennett et al.~\cite[Sec. V]{bennett2014quantum} identified channel simulation with side information as a direction for future research. Independently, Touchette \cite{Touchette2014Quantum} [Sec.~8, p. 33] highlighted the relevance of universal channel simulation with receiver side information to the study of worst-case amortized quantum communication complexity. Theorem~\ref{thm:transfer} below addresses this problem in the setting where the receiver’s side information is generated from the input by a prescribed isometry and entanglement assistance is unrestricted.

The model is described below.
Let $\mathsf W_{A\to G_2SE}$ be a given isometry, for some system $S$. Denote the corresponding map by 
${\mathcal{W}}(\rho):=\mathsf W\rho\,\mathsf W^{\dagger}$. Given an input $\rho_A$ with purification $\phi^\rho_{RA}$, let
\begin{align}
    \ket{\omega^\rho}_{RG_2 SE}:= (\identity_R\otimes \mathsf W)\ket{\phi^\rho}_{RA} \,.
\end{align}
Now, suppose that $\mathsf W^{\otimes n}$ is applied to an input on $A^n$, then Alice receives $G_2^n E^n$ and  Bob receives $S^n$ as side information.

A universal transfer code of blocklength $n$ consists of a bipartite pure state $\chi_{T_AT_B}$, an encoding channel $\mathcal P_{G_2^n E^nT_A\to M}$ and a decoding channel $\mathcal D_{M' S^nT_B\to  G_2^n S^n}$. It induces the channel $\mathcal{F}(\rho):=(\mathcal D\circ\mathcal P)\big(\mathcal{W}^{\otimes n}(\rho)\otimes\chi\big)$ from $A^n$ to $G_2^n S^n$,
with error 
$d_e(n)=\frac{1}{2}\norm{ \mathcal F-\trace_{E^n}\circ \mathcal W^{\otimes n} }_\diamond$.
 A rate $Q'$ is achievable if there is a sequence of transfer codes with
\begin{align}
\limsup_{n\to\infty}\frac1n\log|M'|\leq Q'
\,,\quad\text{and}\quad
\lim_{n\to\infty} d_e(n)=0% 
\,.
\end{align}
The entanglement is unrestricted, the communication is one-way, and the sender's system $E^n$  need not be preserved.

\begin{theorem}[Universal Transfer With Quantum % 
Side Information]\label{thm:transfer}
The infimum of the achievable rates is
\begin{align}\label{eq:transfer}
Q^\star(\mathsf W)=\frac12\max_{\rho_A}I\!\left(G_2;R\,\middle|\,S\right)_{\omega^\rho} 
\,.
\end{align}
\end{theorem}
The proof is given in Section~\ref{Section: State transfer analysis}.
The formula \eqref{eq:transfer} is single-letter, although the rate region of the simulation problem is only bounded by regularized expressions. For trivial $S$, it reduces to the rate of the quantum reverse Shannon theorem \cite{bennett2014quantum} for the channel $\trace_E\circ \mathsf W(\cdot)\mathsf W^\dagger$.
Essentially, our simulation scheme with unreliable resources applies this primitive to the isometry
$\mathsf W= \mathsf V(\cdot \otimes \ket\psi)$ with $S= B_1G_1T_B$.

\section{Examples}
\label{Section: Examples}
We now illustrate the achievable rate region for two fundamental quantum channels, the depolarizing channel and the erasure channel. Beyond providing explicit rate pairs, these examples demonstrate how the choice of layered extension can substantially affect the communication requirements.

For each channel, we compare three qualitatively different constructions.
The first construction is trivial, where Alice sends her qubit to Bob, and he applies the channel.  
The second keeps the reliable auxiliary register $G_1$ in a fixed pure state, so that the additional information required in the optimistic scenario is carried by the unreliable layer $G_2$, together with the unreliable correlation resource $T_B$. The last construction introduces nontrivial quantum correlations between $G_1$ and $G_2$. % 
The examples therefore reveal a distinctly quantum feature of layered channel simulation. Information need not be assigned separately to the reliable and unreliable layers. Instead, it can be encoded coherently into quantum correlations across the two layers. 
\subsection{Depolarizing Channel}
\label{Example: Depolarizing channel}

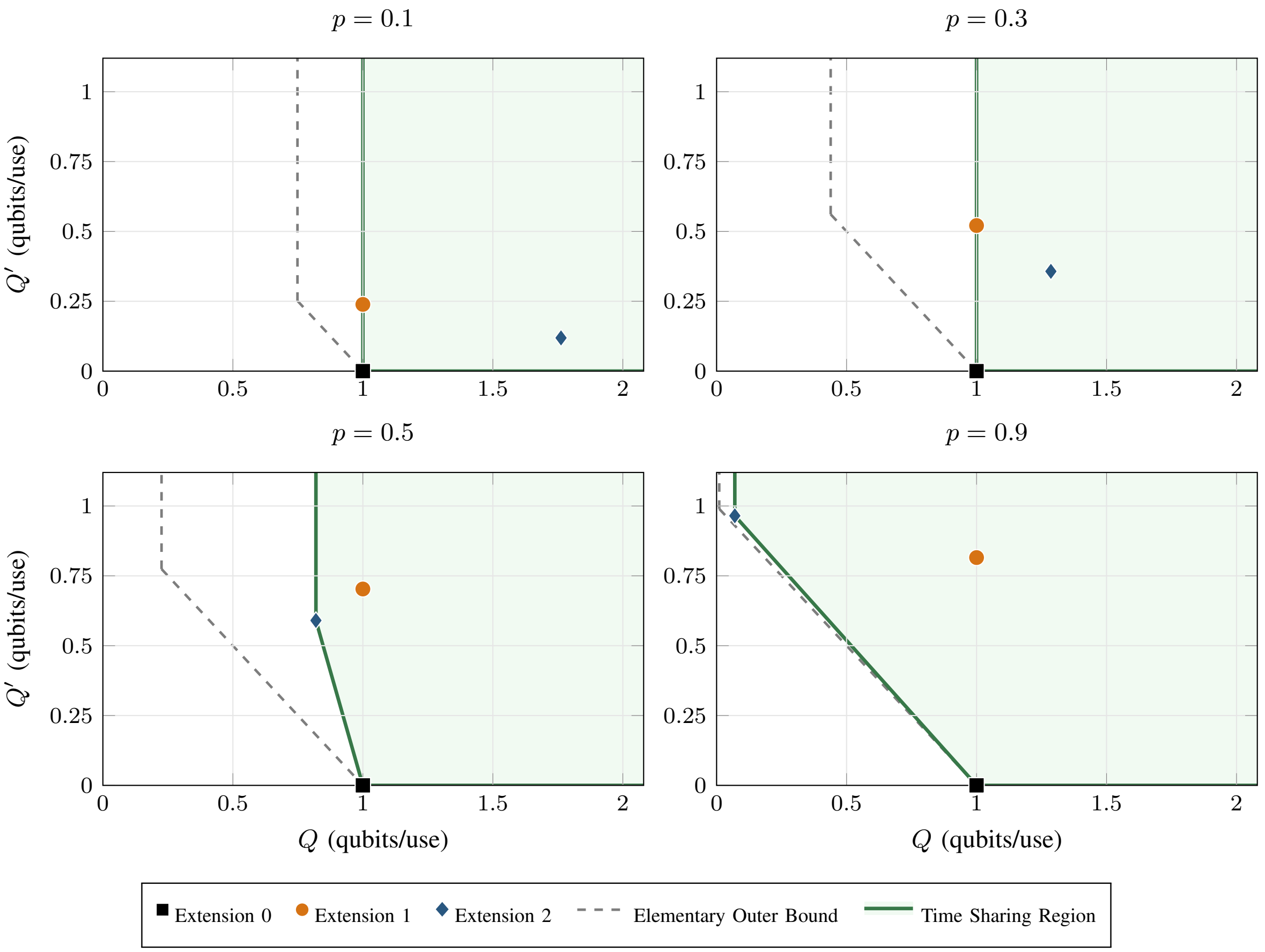
\begin{figure}[t]
\centering
\begingroup

\definecolor{boundarygreen}{RGB}{55,120,72}
\definecolor{regiongreen}{RGB}{235,248,237}
\definecolor{extensionone}{RGB}{214,115,20}
\definecolor{extensiontwo}{RGB}{41,87,128}
\definecolor{outergray}{RGB}{125,125,125}

\pgfmathdeclarefunction{xlogtwo}{1}{% 
    \pgfmathparse{#1 > 0 ? #1*ln(#1)/ln(2) : 0}% 
}

\newcommand{\DepolarizingPanel}[1]{% 
    \nextgroupplot[title={$p=#1$}]
    \pgfmathsetmacro{\pp}{#1}% 

    \pgfmathsetmacro{\HPzero}{-(% 
        xlogtwo(1-\pp/2)
        +2*xlogtwo(\pp/4))}% 
    \pgfmathsetmacro{\HPone}{-(% 
        xlogtwo(1-\pp)
        +xlogtwo(\pp/2)
        +2*xlogtwo(\pp/4))}% 
    \pgfmathsetmacro{\Qoneprime}{% 
        0.25*(\HPzero+\HPone)}% 

    \pgfmathsetmacro{\aa}{sqrt(1-3*\pp/4)}% 
    \pgfmathsetmacro{\bb}{sqrt(\pp/4)}% 
    \pgfmathsetmacro{\lambdaZero}{% 
        0.25*(\aa+3*\bb)^2}% 
    \pgfmathsetmacro{\lambdaOne}{% 
        0.25*(\aa-\bb)^2}% 
    \pgfmathsetmacro{\Qtwo}{-(% 
        xlogtwo(\lambdaZero)
        +3*xlogtwo(\lambdaOne))}% 
    \pgfmathsetmacro{\Qtwoprime}{1-0.5*\Qtwo}% 

    \pgfmathsetmacro{\Hpauli}{-(% 
        xlogtwo(1-3*\pp/4)
        +3*xlogtwo(\pp/4))}% 
    \pgfmathsetmacro{\Qouter}{1-0.5*\Hpauli}% 
    \pgfmathsetmacro{\Qouterprime}{1-\Qouter}% 

    \ifdim\Qtwo pt<1pt
        \addplot[
            draw=none,
            fill=regiongreen,
            fill opacity=0.70,
            forget plot
        ] coordinates {
            (\Qtwo,\Qtwoprime)
            (1,0)
            (2.08,0)
            (2.08,1.12)
            (\Qtwo,1.12)
        } \closedcycle;
    \else
        \addplot[
            draw=none,
            fill=regiongreen,
            fill opacity=0.70,
            forget plot
        ] coordinates {
            (1,0)
            (2.08,0)
            (2.08,1.12)
            (1,1.12)
        } \closedcycle;
    \fi

    \addplot[
        outergray,
        dashed,
        line width=0.9pt,
        forget plot
    ] coordinates {
        (\Qouter,\Qouterprime)
        (1,0)
    };

    \addplot[
        outergray,
        dashed,
        line width=0.9pt,
        forget plot
    ] coordinates {
        (\Qouter,\Qouterprime)
        (\Qouter,1.12)
    };

    \ifdim\Qtwo pt<1pt
        \addplot[
            boundarygreen,
            line width=1.25pt,
            forget plot
        ] coordinates {
            (\Qtwo,1.12)
            (\Qtwo,\Qtwoprime)
        };

        \addplot[
            boundarygreen,
            line width=1.25pt,
            forget plot
        ] coordinates {
            (\Qtwo,\Qtwoprime)
            (1,0)
        };
    \else
        \addplot[
            boundarygreen,
            line width=1.25pt,
            forget plot
        ] coordinates {
            (1,1.12)
            (1,0)
        };
    \fi

    \addplot[
        boundarygreen,
        line width=1.25pt,
        forget plot
    ] coordinates {
        (1,0)
        (2.08,0)
    };

    \addplot[
        only marks,
        mark=square*,
        mark size=2.7pt,
        mark options={fill=black,draw=white},
        forget plot
    ] coordinates {
        (1,0)
    };

    \addplot[
        only marks,
        mark=*,
        mark size=2.8pt,
        mark options={fill=extensionone,draw=white},
        forget plot
    ] coordinates {
        (1,\Qoneprime)
    };

    \addplot[
        only marks,
        mark=diamond*,
        mark size=3.0pt,
        mark options={fill=extensiontwo,draw=white},
        forget plot
    ] coordinates {
        (\Qtwo,\Qtwoprime)
    };
}

\begin{tikzpicture}
\begin{groupplot}[
    group style={
        group size=2 by 2,
        horizontal sep=0.9cm,
        vertical sep=1.25cm,
        xlabels at=edge bottom,
        ylabels at=edge left
    },
    width=0.455\textwidth,
    height=0.30\textwidth,
    xmin=0,
    xmax=2.08,
    ymin=0,
    ymax=1.12,
    xtick={0,0.5,1,1.5,2},
    ytick={0,0.25,0.5,0.75,1},
    xlabel={$Q$ (qubits/use)},
    ylabel={$Q^{\prime}$ (qubits/use)},
    grid=major,
    grid style={gray!20},
    axis on top,
    clip marker paths=false,
    tick label style={font=\footnotesize},
    label style={font=\small},
    title style={font=\small}
]
\DepolarizingPanel{0.1}
\DepolarizingPanel{0.3}
\DepolarizingPanel{0.5}
\DepolarizingPanel{0.9}
\end{groupplot}
\end{tikzpicture}

\par\vspace{0.25cm}
\setlength{\fboxsep}{5pt}
\setlength{\fboxrule}{0.45pt}

\makebox[\linewidth][c]{% 
\fbox{% 
\begin{tabular}{
    @{}c@{\hspace{0.08cm}}l
    @{\hspace{0.30cm}}
    c@{\hspace{0.08cm}}l
    @{\hspace{0.30cm}}
    c@{\hspace{0.08cm}}l
    @{\hspace{0.30cm}}
    c@{\hspace{0.08cm}}l
    @{\hspace{0.30cm}}
    c@{\hspace{0.08cm}}l@{}
}
\begin{tikzpicture}[baseline=-0.55ex]
    \filldraw[fill=black,draw=black]
        (0,0) rectangle (0.13,0.13);
\end{tikzpicture}
& {\scriptsize Extension~0}
&
\begin{tikzpicture}[baseline=-0.55ex]
    \filldraw[fill=extensionone,draw=extensionone]
        (0.065,0.065) circle[radius=0.070];
\end{tikzpicture}
& {\scriptsize Extension~1}
&
\begin{tikzpicture}[baseline=-0.55ex]
    \filldraw[fill=extensiontwo,draw=extensiontwo]
        (0.07,0.15) -- (0.14,0.07)
        -- (0.07,-0.01) -- (0,0.07) -- cycle;
\end{tikzpicture}
& {\scriptsize Extension~2}
&
\begin{tikzpicture}[baseline=-0.55ex]
    \draw[outergray,dashed,line width=0.9pt]
        (0,0.065) -- (0.6,0.065);
\end{tikzpicture}
& {\scriptsize Elementary Outer Bound}
&
\begin{tikzpicture}[baseline=-0.55ex]
    \fill[fill=regiongreen,fill opacity=0.70]
        (0,0) rectangle (0.6,0.16);
    \draw[boundarygreen,line width=1.25pt]
        (0,0.08) -- (0.6,0.08);
\end{tikzpicture}
& {\scriptsize Time Sharing Region}
\end{tabular}% 
}% 
}

\endgroup

\caption{% 
Achievable rate pairs for the depolarizing channel with a coherent
error-label output. The black squares represent Extension~0 at
$(1,0)$, the orange circles represent Extension~1, and the blue
diamonds represent Extension~2. The light-green region is obtained
through time sharing between the displayed constructions and
upward closure, with its boundary shown in solid green.
The gray dashed segments show only the effective boundary of the
elementary outer bound. The plots show inner bounds and do not
characterize the true rate-region boundary.
}
\label{Figure: Depolarizing channel rate region}
\end{figure}

Consider the qubit depolarizing channel. % 
An isometric realization of the extended channel is
\begin{align}
    \mathsf E_{A\to B_1 B_2}=\sqrt{1-\frac{3p}{4}} \identity_{A\to B_1} \otimes \ket{0}_{B_2} +\sqrt{\frac{p}{4}} \mathsf{X} \otimes \ket{1}_{B_2} 
 +\sqrt{\frac{p}{4}} \mathsf{Y} \otimes \ket{2}_{B_2} 
    +\sqrt{\frac{p}{4}} \mathsf{Z} \otimes \ket{3}_{B_2}\,.
\end{align}
Tracing out $B_2$ yields the guaranteed channel, namely the usual qubit depolarizing channel,
$\mathcal{E}^{(1)}_{A\to B_1}(\rho)=\left({1-\frac{3p}{4}}\right)\rho  +{\frac{p}{4}}\left( \mathsf{X} \rho \mathsf{X}
+\mathsf{Y} \rho \mathsf{Y}
+\mathsf{Z} \rho \mathsf{Z}
\right)
$. 
In the optimistic scenario, the extended output additionally provides coherent information about the Pauli error.

\setcounter{subsubsection}{-1}

\subsubsection[Layered Extension~0 (Full Auxiliary)]{Layered Extension~0 ($G_1=B_2$)}
We begin with a trivial scheme, in which Alice sends the input qubit $A$ directly through the reliable link. Bob applies the isometry of the target channel locally and obtains $B_1 B_2$. In the pessimistic scenario, he discards $B_2$. This scheme corresponds to a layered extension in which $\mathsf V$ is the Stinespring isometry of the target channel, $G_1$ is identified with $B_2$, and the systems $G_2$, $T_A$, $T_B$, and $E$ are trivial. The recovery map relabels $G_1$ as $B_2$. 
This yields the rate pair
\begin{align}
  (Q,Q')=% 
    (\max% 
    H(A)_\rho,0)=(1,0) \,,
\end{align}
shown as the black square in Figure~\ref{Figure: Depolarizing channel rate region}. Although simple, this point is useful: time sharing between the trivial scheme and the layered extensions below yields a larger achievable region.

\subsubsection[Layered Extension~1 (Trivial auxiliary)]{Layered Extension~1 (Trivial $G_1$)}
We first consider a layered extension in which the reliable auxiliary register $G_1$ carries no information. Let the unreliable correlation resource be the maximally entangled state
$% 
    \ket{\psi}_{T_AT_B}
    =
    \frac{1}{\sqrt{2}}
    (\ket{00}+\ket{11})
    $. % 
Consider the isometry
    \begin{align}
    &
    \mathsf V_{AT_A\to B_1G_2 % 
    E}
    =
    \nonumber\\
    &
    \left(
        \sqrt{1-\frac{p}{2}}\identity_{A\to B_1}
       \otimes\ket{1}_{G_2}
        +
        \sqrt{\frac{p}{4}}\mathsf{Y}_{A\to B_1}
        \otimes\ket{2}_{G_2}
        \right.
+
     \left.   \sqrt{\frac{p}{4}}\mathsf{Z}_{A\to B_1}
        \otimes\ket{3}_{G_2}
    \right) % 
    \otimes\ket{0}_E\bra{0}_{T_A}
    \nonumber\\
    &+
    \left(
        \sqrt{1-p}\identity_{A\to B_1}
        \otimes\ket{0}_{G_2}
        +
        \sqrt{\frac{p}{2}}\mathsf{X}_{A\to B_1}
        \otimes\ket{1}_{G_2}
    +
        \sqrt{\frac{p}{4}}\mathsf{Y}_{A\to B_1}
        \otimes\ket{2}_{G_2}
        +
        \sqrt{\frac{p}{4}}\mathsf{Z}_{A\to B_1}
        \otimes\ket{3}_{G_2}
    \right) % 
    \otimes\ket{1}_E\bra{1}_{T_A}\,.
\end{align}
Here, $G_2$ and $T_B$ together identify which reversible Pauli distortion was applied to the input before it was placed in $B_1$.
Indeed, conditioned on the value of $T_B$, the nonzero branches of the encoding are
\begin{align}
\begin{array}{c|c|c}
T_B & G_2 & \text{state on }B_1 \\ \hline
0 & 1 & \rho\\
0 & 2 & \mathsf{Y}\rho \mathsf{Y}\\
0 & 3 & \mathsf{Z}\rho \mathsf{Z}\\
1 & 0 & \rho\\
1 & 1 & \mathsf{X}\rho \mathsf{X}\\
1 & 2 & \mathsf{Y}\rho \mathsf{Y}\\
1 & 3 & \mathsf{Z}\rho \mathsf{Z}
\end{array}\,.
\end{align}
Thus, given $G_2T_B$, Bob knows which Pauli correction restores the original input state on $B_1$. Once this correction is made, he can locally apply the target isometry $\mathsf E_{A\to B_1 B_2}$ and generate the desired extended output $B_1B_2$.

This observation provides a direct way to construct the recovery channel:
\begin{align}
&\mathcal{K}_{B_1G_2T_B\to B_1B_2}(\theta)
= \mathcal E_{A\to B_1B_2}\circ
\nonumber\\&
\Biggl[
(\identity_{B_1\to A}\otimes\bra{1,0})\theta(\identity_{B_1\to A}\otimes\ket{1,0})% 
+(\mathsf{X}_{B_1\to A}\otimes\bra{1,1})\theta
(\mathsf{X}_{B_1\to A}\otimes \ket{1,1}% 
)
\nonumber\\
&% 
+\sum_{j\in\{0,1\}}\Bigl(
(\identity_{B_1\to A}\otimes\bra{0,j})\theta(\identity_{B_1\to A}\otimes\ket{0,j})
+(\mathsf{Y}_{B_1\to A}\otimes\bra{2,j}) \theta
(\mathsf{Y}_{B_1\to A}\otimes\ket{2,j})% 
\nonumber\\
&
+
(\mathsf{Z}_{B_1\to A}\otimes\bra{3,j}) \theta
(\mathsf{Z}_{B_1\to A}\otimes\ket{3,j})
\Bigr)\Biggr]% 
\end{align}
for $\theta\in\mathfrak{D}(\mathcal{H}_{B_1}\otimes \mathcal{H}_{G_2 T_B})$.
The recovery therefore has two conceptual steps:
$
B_1G_2T_B
\rightarrow
A
\rightarrow
B_1B_2
$.
The first step uses $G_2T_B$ as a syndrome to undo the Pauli distortion on $B_1$. The second step applies the desired extended-channel isometry.

This extension yields the achievable
rate region below, for $0\le p\le1$,
\begin{align}
\mathcal{C}_Q(\mathcal{E})
    \supseteq\mathcal{R}_Q(\mathcal{E})
    \supseteq
    \left\{
        (Q,Q') :
        \begin{array}{l}
            Q\geq 1\,,
            \\[2mm]
            Q'\geq
            \frac{5p}{8}
            -\frac{3p}{8}\log_2 p
            -\frac14\left(1-\frac p2\right)
                \log_2\left(1-\frac p2\right)
            -\frac14(1-p)\log_2(1-p)
        \end{array}
    \right\}
\end{align}
as
shown  by the orange points in Figure~\ref{Figure: Depolarizing channel rate region} for different values of $p$.

To show this, observe that for the chosen extension, applying a Pauli operator to the input induces local unitaries on $B_1$ and $G_2$ in each conditional branch. Hence, all entropy quantities entering the rate bounds are invariant under Pauli conjugation. Moreover, since $G_1$ is pure and $T_B$ identifies two equally weighted conditional branches, $I(G_2;R|B_1 G_1 T_B)_{\omega}= \frac12 
\sum_{j\in\{0,1\}}[H(G_2)_{\omega^{\rho,j}}+H(G_2|B_1)_{\omega^{\rho,j}}]$.
The relevant entropy and conditional-entropy functions are concave in $\rho_A$.
Based on the twirl identity $% 
    \frac14\left(
        \rho_A
        +\mathsf{X}\rho_A\mathsf{X}
        +\mathsf{Y}\rho_A\mathsf{Y}
        +\mathsf{Z}\rho_A\mathsf{Z}
    \right)
    =\frac{\identity_A}{2}
$, % 
and since the four Pauli-conjugated input states yield the same values of the rate functions, both maxima in \eqref{Equation: Rate region} are attained at the maximally mixed input,
$\rho_A=\identity_A/2$.

\subsubsection{Layered Extension~2 (Bell-State Encoding Across the Layers)}
\label{Subsubsection: Depolarizing channel - Layered extension with G_1 correlation}
We now allow the reliable and unreliable auxiliary registers to share entanglement. As before, let $T_AT_B$ be maximally entangled. Define
\begin{align}
     \mathsf V_{AT_A\to B_1G_1G_2E}
    &=
    \sum_{j\in\{0,1\}}
    \left(
        \identity_{B_1G_1}
        \otimes\mathsf Z_{G_2}^{\,j}
    \right)\cdot
    \nonumber\\
    &\phantom{=}
    \Biggl[
        \sqrt{1-\frac{3p}{4}}\identity_{A\to B_1}
        \otimes
        \ket{\Phi^+}_{G_1G_2}
    +
        \sqrt{\frac p4}\mathsf X_{A\to B_1}
        \otimes
        \ket{\Psi^+}_{G_1G_2}
    \nonumber\\
    &\qquad+
        i\sqrt{\frac p4}\mathsf Y_{A\to B_1}
        \otimes
        \ket{\Psi^-}_{G_1 G_2}% 
    +
        \sqrt{\frac p4}\mathsf Z_{A\to B_1}
        \otimes
        \ket{\Phi^-}_{G_1 G_2} % 
    \Biggr]
    \otimes\ket{j}_E\bra{j}_{T_A}\,,
\end{align}
where $\ket{\Phi^\pm}_{G_1 G_2}$ and $\ket{\Psi^\pm}_{G_1 G_2}$ are the four Bell states. % 
Thus, the Pauli-error information is no longer stored in a single unreliable register. Instead, it is encoded coherently into entanglement between $G_1$ and $G_2$.

For a purified input $\ket{\phi^\rho}_{RA}$,
the induced state is
\begin{align}
    \ket{\omega^\rho}_{RB_1G_1G_2ET_B}
    =
    \left(
        \identity_R\otimes \mathsf V_{AT_A\to B_1G_1G_2E}
        \otimes\identity_{T_B}
    \right)
    \left(
        \ket{\phi^\rho}_{RA}
        \otimes\ket{\psi}_{T_AT_B}
    \right)\,.
\end{align}
The recovery follows directly from the Bell-state structure. First, $T_B$ identifies the phase flip $\mathsf Z^j$ applied to $G_2$, which Bob can undo. Once this correction is made, the register $G_1G_2$ is exactly one of four orthogonal Bell states identifying the Pauli-error label. Define
\begin{align}
    \mathsf W_{G_1G_2\to B_2}
    &=
        \ketbra{0}{\Phi^+}% 
    +
        \ketbra{1}{\Psi^+}% 
    -
        i% 
        \ketbra{2}{\Psi^-}% 
    +
        \ketbra{3}{\Phi^-}% 
    \,.
\end{align}
Let $\mathcal W_{G_1G_2\to B_2}(\rho)
:=\mathsf W_{G_1G_2\to B_2}\rho\,
\mathsf W_{G_1G_2\to B_2}^{\dagger}$.
The corresponding recovery channel is
\begin{align}
    \mathcal{K}_{B_1G_1G_2T_B\to B_1B_2}(\mathsf{S})
    &=
    \left(\mathrm{id}_{B_1}\otimes\mathcal W_{G_1 G_2\to B_2}\right)\circ
    \left[
        \sum_{j\in \{0,1\}}
        \left(
            \identity_{B_1G_1}\otimes\mathsf Z_{G_2}^{\,j}
        \otimes
        \bra{j}_{T_B}\right)\mathsf{S}
        \left(
            \identity_{B_1G_1}\otimes\mathsf Z_{G_2}^{\,j}\otimes \ket{j}_{T_B}
        \right)
    \right]
\end{align}
for $\mathsf{S}\in\mathfrak{D}(\mathcal{H}_{B_1}\otimes \mathcal{H}_{G_1 G_2}\otimes \mathcal{H}_{ T_B})$.
Thus, the recovery does \emph{not} reconstruct the input and then apply $\mathsf E_{A\to B_1 B_2}$, as in Layered Extension 1. Instead, it directly uses the entangled Bell-state encoding in $G_1G_2$ to produce the supplementary Pauli-error output $B_2$, while leaving $B_1$ untouched.
This provides a qualitatively different quantum realization of the layered simulation.

Similar to Layered Extension~1, % 
Pauli covariance and concavity imply that the  maxima are attained at the maximally mixed input. 
The resulting achievable rate region is
\begin{align}
    \mathcal{C}_Q(\mathcal{E})
    &\supseteq\mathcal{R}_Q(\mathcal{E})\supseteq\left\{
        (Q,Q') :
        \begin{array}{l}
            Q\geq
            -a_0(p)\log_2 a_0(p)
            -3 a_1(p)\log_2 a_1(p),
            \\[2mm]
            Q'\geq
            1+\frac12 a_0(p)\log_2 a_0(p)
            +\frac32 a_1(p)\log_2 a_1(p)
        \end{array}
    \right\}\,,
    \end{align}
    where
    \begin{align}
    a_0(p)
    &=
    \frac14\left(
        \sqrt{1-\frac{3p}{4}}
        +3\sqrt{\frac p4}
    \right)^2,
    \\
    a_1(p)
    &=
    \frac14\left(
        \sqrt{1-\frac{3p}{4}}
        -\sqrt{\frac p4}
    \right)^2
    \,.
\end{align}
The pair is shown for different values of $p$ with a blue diamond in Figure~\ref{Figure: Depolarizing channel rate region}. 
 The elementary outer bound from Remark~\ref{Remark: Elementary outer bound} is indicated by a dashed grey line. The green region is the achievable region that is obtained through time sharing between the three extensions (see Remark~\ref{Remark:TimeSharing}). 
 The comparison with Layered Extension 1 demonstrates that the Bell-state construction can improve both rates simultaneously. For example, at $p=\frac 12$,
 the corner point is $
(Q,Q')\simeq(1,0.703)
$
for Layered Extension 1, whereas Layered Extension 2 gives
$
(Q,Q')\simeq(0.820,0.590).
$
Thus, at this parameter value, introducing entanglement between $G_1$ and $G_2$ decreases both the reliable and unreliable communication requirements.

\subsection{Erasure Channel}
\label{Example: Erasure channel}

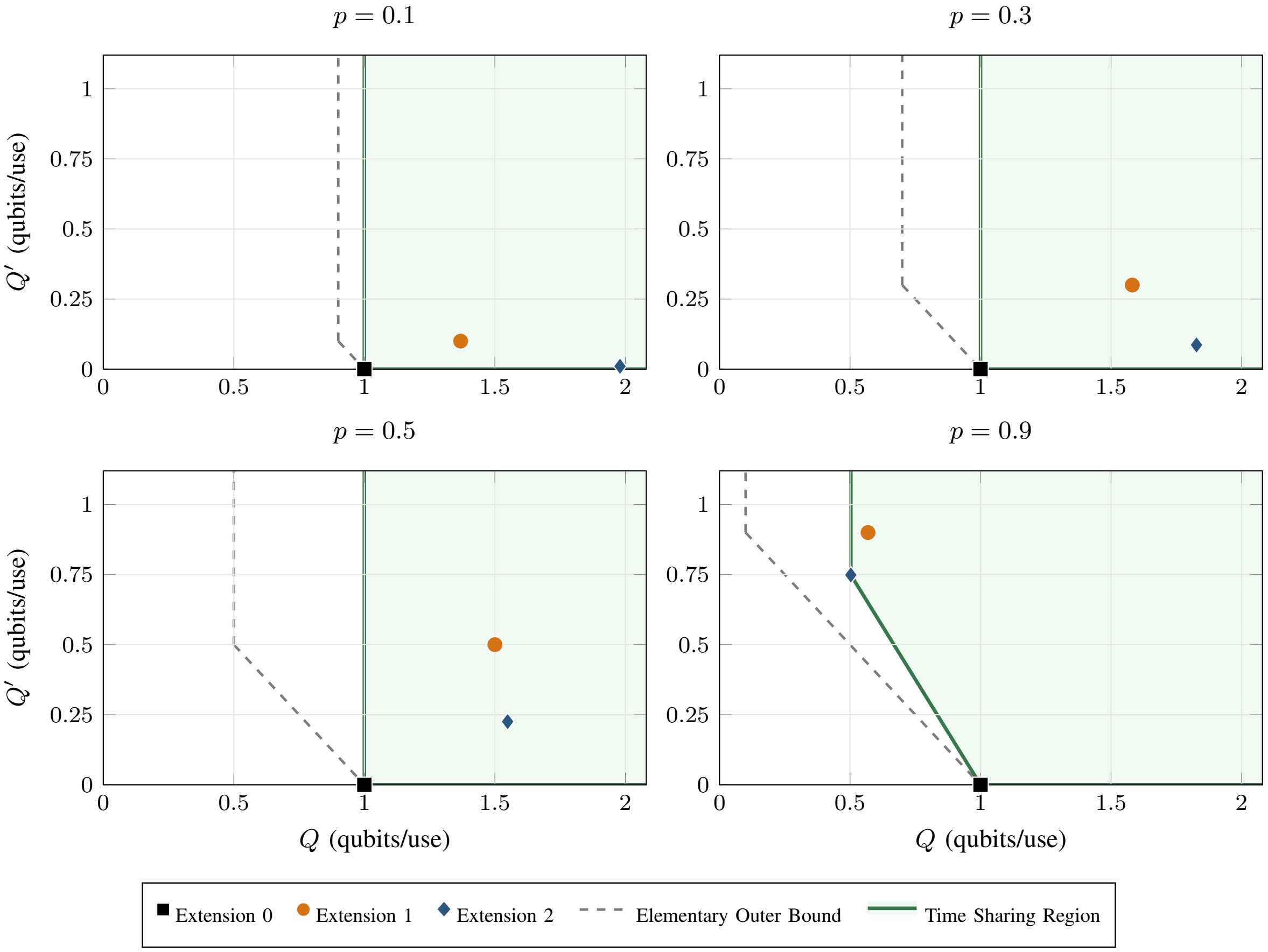
\begin{figure}[t]
\centering
\begingroup

\definecolor{boundarygreen}{RGB}{55,120,72}
\definecolor{regiongreen}{RGB}{235,248,237}
\definecolor{extensionone}{RGB}{214,115,20}
\definecolor{extensiontwo}{RGB}{41,87,128}
\definecolor{outergray}{RGB}{125,125,125}

\pgfmathdeclarefunction{xlogtwo}{1}{% 
    \pgfmathparse{#1 > 0 ? #1*ln(#1)/ln(2) : 0}% 
}

\newcommand{\ErasurePanel}[1]{% 
    \nextgroupplot[title={$p=#1$}]
    \pgfmathsetmacro{\pp}{#1}% 

    \pgfmathsetmacro{\binaryEntropy}{-(% 
        xlogtwo(\pp)
        +xlogtwo(1-\pp))}% 
    \pgfmathsetmacro{\Qone}{\binaryEntropy+1-\pp}% 
    \pgfmathsetmacro{\Qoneprime}{\pp}% 

    \pgfmathsetmacro{\eZero}{(1+3*\pp)/4}% 
    \pgfmathsetmacro{\eOne}{(1-\pp)/4}% 
    \pgfmathsetmacro{\Qtwo}{-(% 
        xlogtwo(\eZero)
        +3*xlogtwo(\eOne))}% 
    \pgfmathsetmacro{\Qtwoprime}{1-0.5*\Qtwo}% 

    \pgfmathsetmacro{\Qouter}{1-\pp}% 
    \pgfmathsetmacro{\Qouterprime}{\pp}% 

    \ifdim\Qtwo pt<1pt
        \addplot[
            draw=none,
            fill=regiongreen,
            fill opacity=0.70,
            forget plot
        ] coordinates {
            (\Qtwo,\Qtwoprime)
            (1,0)
            (2.08,0)
            (2.08,1.12)
            (\Qtwo,1.12)
        } \closedcycle;
    \else
        \addplot[
            draw=none,
            fill=regiongreen,
            fill opacity=0.70,
            forget plot
        ] coordinates {
            (1,0)
            (2.08,0)
            (2.08,1.12)
            (1,1.12)
        } \closedcycle;
    \fi

    \addplot[
        outergray,
        dashed,
        line width=0.9pt,
        forget plot
    ] coordinates {
        (\Qouter,\Qouterprime)
        (1,0)
    };

    \addplot[
        outergray,
        dashed,
        line width=0.9pt,
        forget plot
    ] coordinates {
        (\Qouter,\Qouterprime)
        (\Qouter,1.12)
    };

    \ifdim\Qtwo pt<1pt
        \addplot[
            boundarygreen,
            line width=1.25pt,
            forget plot
        ] coordinates {
            (\Qtwo,1.12)
            (\Qtwo,\Qtwoprime)
        };

        \addplot[
            boundarygreen,
            line width=1.25pt,
            forget plot
        ] coordinates {
            (\Qtwo,\Qtwoprime)
            (1,0)
        };
    \else
        \addplot[
            boundarygreen,
            line width=1.25pt,
            forget plot
        ] coordinates {
            (1,1.12)
            (1,0)
        };
    \fi

    \addplot[
        boundarygreen,
        line width=1.25pt,
        forget plot
    ] coordinates {
        (1,0)
        (2.08,0)
    };

    \addplot[
        only marks,
        mark=square*,
        mark size=2.7pt,
        mark options={fill=black,draw=white},
        forget plot
    ] coordinates {
        (1,0)
    };

    \addplot[
        only marks,
        mark=*,
        mark size=2.8pt,
        mark options={fill=extensionone,draw=white},
        forget plot
    ] coordinates {
        (\Qone,\Qoneprime)
    };

    \addplot[
        only marks,
        mark=diamond*,
        mark size=3.0pt,
        mark options={fill=extensiontwo,draw=white},
        forget plot
    ] coordinates {
        (\Qtwo,\Qtwoprime)
    };
}

\begin{tikzpicture}
\begin{groupplot}[
    group style={
        group size=2 by 2,
        horizontal sep=0.9cm,
        vertical sep=1.25cm,
        xlabels at=edge bottom,
        ylabels at=edge left
    },
    width=0.455\textwidth,
    height=0.30\textwidth,
    xmin=0,
    xmax=2.08,
    ymin=0,
    ymax=1.12,
    xtick={0,0.5,1,1.5,2},
    ytick={0,0.25,0.5,0.75,1},
    xlabel={$Q$ (qubits/use)},
    ylabel={$Q^{\prime}$ (qubits/use)},
    grid=major,
    grid style={gray!20},
    axis on top,
    clip marker paths=false,
    tick label style={font=\footnotesize},
    label style={font=\small},
    title style={font=\small}
]
\ErasurePanel{0.1}
\ErasurePanel{0.3}
\ErasurePanel{0.5}
\ErasurePanel{0.9}
\end{groupplot}
\end{tikzpicture}

\par\vspace{0.25cm}
\setlength{\fboxsep}{5pt}
\setlength{\fboxrule}{0.45pt}

\makebox[\linewidth][c]{% 
\fbox{% 
\begin{tabular}{
    @{}c@{\hspace{0.08cm}}l
    @{\hspace{0.30cm}}
    c@{\hspace{0.08cm}}l
    @{\hspace{0.30cm}}
    c@{\hspace{0.08cm}}l
    @{\hspace{0.30cm}}
    c@{\hspace{0.08cm}}l
    @{\hspace{0.30cm}}
    c@{\hspace{0.08cm}}l@{}
}
\begin{tikzpicture}[baseline=-0.55ex]
    \filldraw[fill=black,draw=black]
        (0,0) rectangle (0.13,0.13);
\end{tikzpicture}
& {\scriptsize Extension~0}
&
\begin{tikzpicture}[baseline=-0.55ex]
    \filldraw[fill=extensionone,draw=extensionone]
        (0.065,0.065) circle[radius=0.070];
\end{tikzpicture}
& {\scriptsize Extension~1}
&
\begin{tikzpicture}[baseline=-0.55ex]
    \filldraw[fill=extensiontwo,draw=extensiontwo]
        (0.07,0.15) -- (0.14,0.07)
        -- (0.07,-0.01) -- (0,0.07) -- cycle;
\end{tikzpicture}
& {\scriptsize Extension~2}
&
\begin{tikzpicture}[baseline=-0.55ex]
    \draw[outergray,dashed,line width=0.9pt]
        (0,0.065) -- (0.6,0.065);
\end{tikzpicture}
& {\scriptsize Elementary Outer Bound}
&
\begin{tikzpicture}[baseline=-0.55ex]
    \fill[fill=regiongreen,fill opacity=0.70]
        (0,0) rectangle (0.6,0.16);
    \draw[boundarygreen,line width=1.25pt]
        (0,0.08) -- (0.6,0.08);
\end{tikzpicture}
& {\scriptsize Time Sharing Region}
\end{tabular}% 
}% 
}

\endgroup

\caption{% 
Achievable rate pairs for the erasure channel with its coherent
complementary output. The black squares represent Extension~0
at $(1,0)$, the orange circles represent Extension~1, and the
blue diamonds represent Extension~2. The light-green region is
obtained through time sharing between the displayed constructions
and upward closure, with its boundary shown in solid green.
The gray dashed segments show the elementary outer bound.
}
\label{Figure: Erasure channel rate region}
\end{figure}

    We next consider the qubit erasure channel. Let
    \begin{align}
        \mathsf E_{A\to B_1 B_2}=\sqrt{1-p} \identity_{A\to B_1} \otimes \ket{\perp}_{B_2} +\sqrt{p} \ket{\perp}_{B_1} \otimes \identity_{A\to B_2}
        \label{Equation:Erasure Isometry}
    \end{align}
    for $0\leq p\leq 1$.
Tracing out $B_2$ yields the usual qubit erasure channel,
$\mathcal{E}^{(1)}_{A\to B_1}(\rho)=
(1-p)\rho
+
p\ketbra\perp
$.
The physical meaning of the extended channel is especially transparent. When the guaranteed output $B_1$ is not erased, the input appears in $B_1$, while $B_2$ contains an erasure symbol. When $B_1$ is erased, the quantum input instead appears in $B_2$.

\setcounter{subsubsection}{-1}

\subsubsection[Layered Extension~0 (Full Auxiliary)]{Layered Extension~0 ($G_1=B_2$)}
As for the depolarizing channel, the trivial scheme applies with $\mathsf V$ the isometry in \eqref{Equation:Erasure Isometry}, $G_1 = B_2$, and $G_2$ trivial. It achieves $(Q, Q') = (1, 0)$, shown as the black square in 
Figure~\ref{Figure: Erasure channel rate region}.

\subsubsection[Layered Extension~1 (Trivial auxiliary)]{Layered Extension~1 (Trivial $G_1$)}
\label{Subsubsection: Erasure channel - Layered extension without G_1 correlation}
    Suppose that $G_1$, $E$, $T_A$, $T_B$ are trivial and define % 
\begin{align}
     \mathsf V_{A\to B_1G_2 }
    &=
        \sqrt{1-p}\,
        \identity_{A\to B_1}\otimes \ket{\perp}_{G_2}
        +
        \sqrt p\,
        \ket{\perp}_{B_1}\otimes \identity_{A\to G_2}
\,.
\end{align}
The recovery is $\mathrm{id}_{G_2\to B_2}$. 
For any input state, 
$H(B_1)_{\omega^\rho}=h_2(p)+(1-p)H(A)_\rho$,
$H(G_2)_{\omega^\rho}=h_2(p)+pH(A)_\rho$, and
$H(G_2|B_1)_{\omega^\rho}=pH(A)_\rho-h_2(p)$.
The resulting achievable region is
\begin{align}
    \left\{
        (Q,Q') :
        \begin{array}{l}
            Q\geq h_2(p)+1-p,
            \\[1mm]
            Q'\geq p
        \end{array}
    \right\}
    \,,
\end{align}
where the maximum is evaluated on the maximally mixed input state following the same argument as for the depolarizing channel. The rate pairs for different values of $p$ are presented with an orange point in Figure~\ref{Figure: Erasure channel rate region}.

\subsubsection{Layered Extension~2 (Coherent Redistribution Between the Layers)}
\label{Subsubsection: Erasure channel - Layered extension with G_1 correlation}

We next introduce a layered extension in which $G_1$ and $G_2$ are entangled.
Let $G_1$ have basis
$\{\ket0,\ket1,\ket\perp\}$, let $G_2$ be a qubit, and set $E,T_A,T_B$ to be trivial.
Define the isometry
\begin{align}
     \mathsf V_{A\to B_1G_1G_2}
    &=
    \sum_{x\in\{0,1\}}
    \Biggl[
        \sqrt{{1-p}} \ket{x}_{B_1} \ket{\Psi^-}_{G_1 G_2}+
       \sqrt p\,
        \ket{\perp}_{B_1}\ket{\perp}_{G_1}\ket{x}_{G_2}
    \Biggr]\bra{x}_{A}\,.
\end{align}
This construction has a direct quantum interpretation. In the non-erased branch, $B_1$ contains the input qubit, while $G_1G_2$ share a singlet. In the erased branch, $B_1$ and $G_1$ both carry the erasure flag, while $G_2$ contains the input state. Thus, the encoding coherently redistributes quantum information and entanglement between the reliable and unreliable auxiliary layers.
The orthogonality of the supports on $G_1$ ensures that tracing out the auxiliary systems gives the desired erasure channel on $B_1$.

The recovery channel is
\begin{align}
    \mathcal{K}_{B_1G_1G_2\to B_1B_2}(\theta)
    =
    \mathrm{id}_{B_1}\otimes 
    \left[\mathsf K_{0}
    \theta
    \mathsf K_{0}^\dagger+\mathsf K_{1}
    \theta
    \mathsf K_{1}^\dagger \right] \,
\end{align}
where
\begin{align}
   \mathsf K_{0}
    &=
    \ketbra{\perp}{\Psi^-}+\ketbra{0}{\perp,0} +\ketbra{1}{\perp,1} \,,
    \\
    K_{1}
    &=
    \ketbra{\perp}{\Psi^+}+\ketbra{0}{0,0}+\ketbra{1}{1,1} 
    \,.
\end{align}
The achievable region is
\begin{align}
    \left\{
        (Q,Q'):
        \begin{array}{l}
            \displaystyle
            Q\geq
            -e_0(p)\log_2 e_0(p)
            -3 e_1(p)\log_2 e_1(p),
            \\[2mm]
            \displaystyle
            Q'\geq
            1+\frac12 e_0(p)\log_2 e_0(p)
            +\frac32 e_1(p)\log_2 e_1(p)
        \end{array}
    \right\}\,,
\end{align}
where
\begin{align}
    e_0(p)&=\frac{1+3p}{4} \,,\;
    e_1(p)=\frac{1-p}{4} \,.
\end{align}
Different rate pairs for different values of $p$ are shown in Figure~\ref{Figure: Erasure channel rate region}.
Layered Extension~2 is indicated by a blue diamond. The figure further includes the time-sharing rate region of the three extensions and the elementary outer bound from Remark~\ref{Remark: Elementary outer bound}.
At $p=0$,
we may achieve
$
(Q,Q') =(2, 0)
$.
Whereas at $p=1$,
we achieve 
$
(Q,Q')=
(0,1)
$.
Thus, as the erasure probability increases, the construction continuously shifts the communication burden from the reliable layer to the unreliable layer.

\begin{figure}[t]
\centering
\resizebox{\linewidth}{!}{% 
\begin{tikzpicture}[
    font=\large,
    line/.style={draw,-{Latex[length=2.2mm]},line width=0.7pt},
    operation/.style={rectangle,draw,minimum width=1.50cm,
        minimum height=1.45cm,text centered},
    isometry/.style={rectangle,draw,minimum width=2.50cm,
        minimum height=4.80cm,text centered},
    decoder/.style={rectangle,draw,minimum width=2.00cm,
        minimum height=4.80cm,text centered}
]

\node[anchor=east,inner sep=0pt] (PhiRho) at (0.20,3.00)
    {$\ket{\phi^{\rho}}_{RA}$};

\coordinate (InputSplit) at (1.00,3.00);
\coordinate (RBranch) at (1.70,4.40);
\coordinate (ABranch) at (1.70,1.60);

\draw (PhiRho.east) -- (InputSplit);
\draw[line] (InputSplit) -- (RBranch) -- (22.15,4.40);
\node[above] at (2.10,4.40) {$R$};

\node[isometry] (V) at (4.20,0.80) {$\mathcal{V}$};
\node at (4.20,3.48) {Enc. Isometry};

\draw[line] (InputSplit) -- (ABranch) -- (V.west |- ABranch);
\node[above] at (2.10,1.60) {$A$};

\node[operation] (Cstar) at (8.20,1.80) {$\Gamma^{*}$};
\node[operation] (C) at (8.20,-0.20) {$\Gamma$};

\coordinate (VoutBOne) at ([yshift=1.40cm]V.east);
\coordinate (VoutGOne) at ([yshift=0.60cm]V.east);
\coordinate (VoutGTwo) at ([yshift=-0.60cm]V.east);
\coordinate (VoutE) at ([yshift=-1.40cm]V.east);

\coordinate (CinBOne) at ([yshift=0.40cm]Cstar.west);
\coordinate (CinGOne) at ([yshift=-0.40cm]Cstar.west);
\coordinate (CinGTwo) at ([yshift=0.40cm]C.west);
\coordinate (CinE) at ([yshift=-0.40cm]C.west);

\draw[line] (VoutBOne) -- (CinBOne)
    node[midway,above] {$\bar B_1$};
\draw[line] (VoutGOne) -- (CinGOne)
    node[midway,above] {$\bar G_1$};
\draw[line] (VoutGTwo) -- (CinGTwo)
    node[midway,above] {$\bar G_2$};
\draw[line] (VoutE) -- (CinE)
    node[midway,above] {$E$};

\node[anchor=east,inner sep=0pt] (EntState) at (0.20,-2.50)
    {$\ket{\psi}_{T_AT_B}\otimes\Phi^{(d_{\mathrm{in}})}_{T_A'T_B'}$};

\coordinate (EntSplit) at (1.00,-2.50);
\coordinate (TABranch) at (1.70,-0.80);
\coordinate (TAPrimeBranch) at (1.70,-2.50);
\coordinate (TBBranch) at (1.70,-4.20);

\draw (EntState.east) -- (EntSplit);

\draw[line] (EntSplit) -- (TABranch) -- (V.west |- TABranch);
\node[above] at (2.20,-0.80) {$T_A$};

\coordinate (GammaInTA) at ([xshift=-0.60cm]C.south);
\coordinate (GammaOutE) at (C.south);
\coordinate (GammaOutTA) at ([xshift=0.60cm]C.south);

\draw[line]
    (EntSplit) -- (TAPrimeBranch)
    -- (GammaInTA |- TAPrimeBranch) -- (GammaInTA);
\node[above] at (2.20,-2.50) {$T_A'$};

\draw[line] (GammaOutE) -- ++(0,-0.85) node[below] {$E$};
\draw[line] (GammaOutTA) -- ++(0,-0.85) node[below] {$T_A''$};

\node[operation] (Rstar) at (11.50,1.80) {$\Lambda^{*}$};
\draw[line] (Cstar.east) -- (Rstar.west);
\node[above] at (9.75,1.80) {$M$};

\node[decoder] (Lambda) at (15.80,0.60) {$\Lambda$};
\node[decoder] (Delta) at (19.50,0.60) {$\mathcal{K}$};

\coordinate (RstarBOne) at ([yshift=0.40cm]Rstar.east);
\coordinate (RstarGOne) at ([yshift=-0.40cm]Rstar.east);

\draw[line] (RstarBOne) -- (Lambda.west |- RstarBOne)
    node[midway,above] {$B_1$};
\draw[line] (RstarGOne) -- (Lambda.west |- RstarGOne)
    node[midway,above] {$G_1$};

\coordinate (MPrimeSwitchLeft) at (12.95,-0.20);
\coordinate (MPrimeSwitchRight) at (13.85,-0.20);

\draw (C.east) -- (MPrimeSwitchLeft);
\node[above] at (9.75,-0.20) {$M'$};
\filldraw (MPrimeSwitchLeft) circle[radius=0.065cm];
\filldraw (MPrimeSwitchRight) circle[radius=0.065cm];
\draw[line width=0.8pt] (MPrimeSwitchLeft) -- ++(0.68,0.42);
\draw[line] (MPrimeSwitchRight)
    -- (Lambda.west |- MPrimeSwitchRight);

\coordinate (TBSwitchLeft) at (12.95,-4.20);
\coordinate (TBSwitchRight) at (13.85,-4.20);

\draw (EntSplit) -- (TBBranch) -- (TBSwitchLeft);
\node[above] at (2.20,-4.20) {$T_B,T_B'$};
\filldraw (TBSwitchLeft) circle[radius=0.065cm];
\filldraw (TBSwitchRight) circle[radius=0.065cm];
\draw[line width=0.8pt] (TBSwitchLeft) -- ++(0.68,0.42);

\draw[line] (TBSwitchRight)
    -- (Lambda.south |- TBSwitchRight) -- (Lambda.south);

\draw[line] ([xshift=0.55cm]Lambda.south)
    -- ++(0,-0.85) node[below] {$T_B''$};

\coordinate (LambdaBOne) at ([yshift=1.60cm]Lambda.east);
\coordinate (LambdaGOne) at ([yshift=0.60cm]Lambda.east);
\coordinate (LambdaGTwo) at ([yshift=-0.40cm]Lambda.east);
\coordinate (LambdaTB) at ([yshift=-1.40cm]Lambda.east);

\draw[line] (LambdaBOne) -- (Delta.west |- LambdaBOne)
    node[midway,above] {$B_1$};
\draw[line] (LambdaGOne) -- (Delta.west |- LambdaGOne)
    node[midway,above] {$G_1$};
\draw[line] (LambdaGTwo) -- (Delta.west |- LambdaGTwo)
    node[midway,above] {$G_2$};
\draw[line] (LambdaTB) -- (Delta.west |- LambdaTB)
    node[midway,above] {$T_B$};

\draw[line] (Delta.east) -- ++(1.65,0) node[right] {$B_1B_2$};

\draw[red,dashed,line width=1.0pt]
    (2.55,-3.15) rectangle (9.35,3.85);
\node[red] at (5.95,4.08) {Encoder $\mathcal{P}$};

\draw[blue,dashed,line width=1.0pt]
    (10.15,-4.85) rectangle (21.10,3.85);
\node[blue] at (15.625,4.08) {Decoder $\mathcal{D}$};

\end{tikzpicture}% 
}

\caption{% 
An illustrative scheme of the encoding and decoding performed in
the channel-simulation protocol with unreliable quantum
communication and entanglement assistance. Alice and Bob share
the correlation state $\ket{\psi}_{T_AT_B}$ and the maximally
entangled input resource
$\Phi^{(d_{\mathrm{in}})}_{T_A'T_B'}$, with Bob's shares available
only in the optimistic scenario. Alice applies the layered
isometry
$\mathcal{V}_{AT_A\to\bar B_1\bar G_1\bar G_2E}$.
She then applies the compression encoder
$\Gamma^*_{\bar B_1\bar G_1\to M}$ and the state-redistribution
encoder
$\Gamma_{\bar G_2ET_A'\to EM'T_A''}$.
The redistribution encoder produces the unreliable message $M'$
and Alice's output entanglement share $T_A''$.
Bob first applies
$\Lambda^*_{M\to B_1G_1}$ to reconstruct $B_1G_1$.
In the optimistic scenario, both switches are closed and Bob
applies the redistribution decoder
$\Lambda_{M'B_1G_1T_BT_B'\to B_1G_1G_2T_BT_B''}$.
The systems $T_A''T_B''$ form the output maximally entangled state
$\Phi^{(d_{\mathrm{out}})}_{T_A''T_B''}$.
Bob then applies
$\mathcal{K}_{B_1G_1G_2T_B\to B_1B_2}$ to obtain the extended
output $B_1B_2$. In the pessimistic scenario, the switches are
open, Bob stops after $\Lambda^*$, discards $G_1$, and retains the
guaranteed output $B_1$. The red and blue dashed rectangles denote
the encoder $\mathcal{P}$ and decoder $\mathcal{D}$, respectively.
}
\label{fig:channel-simulation-scheme}
\end{figure}
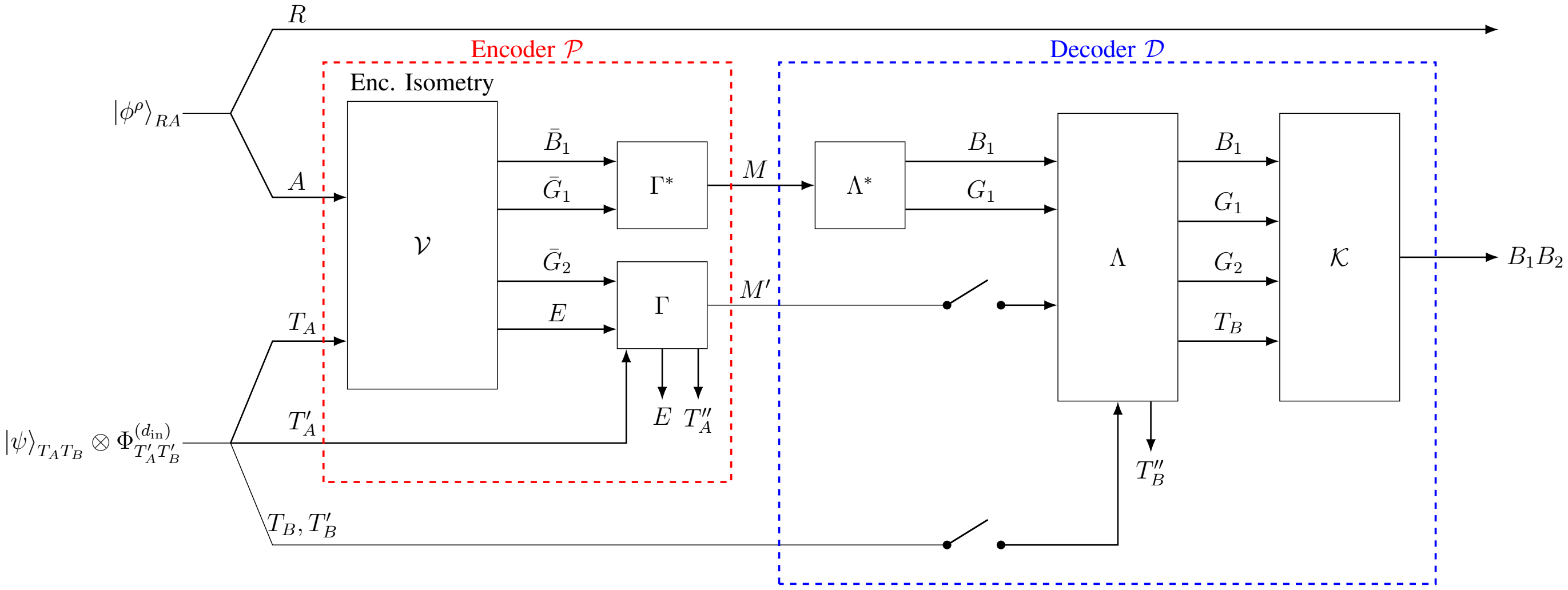

\section{One-Shot Analysis}
\label{Section: One-Shot Analysis}
In this section, we prove Theorem~\ref{Theorem: One-shot fixed-source achievability result}. 
Recall that the simulation errors are measured in the normalized trace distance.
Nonetheless, it suffices to bound the purified distance since 
$\frac12 \norm{\rho-\sigma}_1\leq P(\rho,\sigma)$ by the Fuchs--van de Graaf inequalities. 
Second, for unit vectors $\ket{\psi_1}$ and $\ket{\psi_2}$,
\begin{align}\label{eq:vec}
\frac12 \norm{\psi_1-\psi_2}_1=\sqrt{1-\abs{\braket{\psi_1}{\psi_2}}^2}\leq\norm{\ket{\psi_1}-\ket{\psi_2}} 
\,.
\end{align}

Fix $\rho_A$ and $(\psi,\mathcal V,\mathcal{K})$.
Let $\phi^\rho$ be a purification, and denote   the corresponding output by $\omega^\rho=
\mathcal{V}(\phi^\rho\otimes \psi)$  (see \eqref{Equation: Layered extension state}).

\subsection{Elementary Tools}
We provide two elementary tools, blind source compression and state redistribution.

\subsubsection{Source Compression}

The first decoding stage is based on the following lemma. It shows that a projector
of large weight preserves the correlations with every purifying system, and that the
resulting map can be implemented by compression and decompression.

\begin{lemma}[Compression with a reference {\cite{DattaLeditzky2015}}]\label{lem:compress}
Let $\varepsilon\in[0,1)$, let $\sigma_A$ be a state with purification $\ket{\sigma}_{AR}$, and let $\Pi$ be a projector on $\mathcal{H}_A$ such that $\trace[\Pi\sigma_A]\geq1-\varepsilon$. Let $\tau$ be a state supported on $\Pi$ and define the channel
\begin{align}\label{eq:cmap}
\mathcal{N}(\mathsf X):=\Pi \mathsf X\Pi+\trace\left[(\identity-\Pi)\mathsf X\right]\tau 
\,.
\end{align}
Then,
\begin{align}\label{eq:clem}
\frac{1}{2}\norm{(\mathcal{N}\otimes\mathrm{id}_R)(\sigma_{AR})-\sigma_{AR}}_1
\leq\sqrt{2\varepsilon}
\,.
\end{align}
Moreover, there exist channels $\Gamma^*_{A\to M}$ and $\Lambda^*_{M\to A}$ such that  $\mathcal{N}=\Lambda^*\circ\Gamma^*$, for  $|M|=\rank\Pi$.
\end{lemma}
The lemma follows from the results of Datta and Leditzky \cite{DattaLeditzky2015}.
For completeness, we provide the proof below.
\begin{proof}
We have $\trace[(\Pi\otimes\identity_R)\sigma_{AR}]=\trace[\Pi\sigma_A]\geq1-\varepsilon$. The gentle operator lemma thus bounds the trace norm of $\sigma_{AR}-(\Pi\otimes\identity_R)\sigma_{AR}(\Pi\otimes\identity_R)$ by $2\sqrt{\varepsilon}$, and the remaining term of $(\mathcal{N}\otimes\mathrm{id}_R)(\sigma_{AR})$ has trace at most $\varepsilon$. This gives $\frac{1}{2}\norm{\cdot}_1\leq\sqrt{\varepsilon}+\varepsilon/2$. % 
Since the 
second term in \eqref{eq:cmap} is completely positive,
\begin{align}
\bra{\sigma}(\mathcal{N}\otimes\mathrm{id}_R)(\ketbra{\sigma})\ket{\sigma}
\geq \left|\bra{\sigma}(\Pi\otimes\identity_R)\ket{\sigma}
\right|^2
=\big(\tr[\Pi\sigma_A]\big)^2
\geq (1-\varepsilon)^2\geq1-2\varepsilon 
\,.
\end{align}
For a pure state $\ketbra{\sigma}$ and an arbitrary state $\rho$ we have $\frac{1}{2}\norm{\rho-\ketbra{\sigma}}_1\leq\sqrt{1-\bra{\sigma}\rho\ket{\sigma}}$, which gives the desired bound. For the last claim, let $\mathsf W:\mathcal{H}_A\to\mathcal{H}_M$ be a partial isometry with $\mathsf W^\dagger \mathsf W=\Pi$ and $\mathsf W \mathsf W^\dagger=\identity_M$, and set
\begin{align}\label{eq:gamma-star}
\Gamma^*(\mathsf X):=\mathsf W\mathsf X \mathsf W^\dagger+\trace\left[(\identity-\Pi)\mathsf X\right]\,\mathsf W\tau \mathsf W^\dagger
\,,\quad
\Lambda^*(\mathsf Y):=\mathsf W^\dagger \mathsf Y \mathsf W 
\,.
\end{align}
Both maps are completely positive and trace preserving, and $\Lambda^*\circ\Gamma^*=\mathcal{N}$ since $\tau$ is supported on $\Pi$.
\end{proof}

\subsubsection{State Redistribution}

The second decoding stage uses one-shot quantum state redistribution. We denote by $\Phi^{(d)}$ a maximally entangled state of Schmidt rank $d$.

\begin{proposition}[One-shot state redistribution {\cite[Th. 3]{berta2016smooth}}]\label{prop:bct}
Let $\rho_{ABCR}$ be a pure state, and let 
$\varepsilon_1,\ldots,\varepsilon_4\in(0,1)$
satisfy \eqref{eq:erd}. There exist integers $d_{\mathrm{in}},d_{\mathrm{out}}\geq1$, a message system $M'$ with
\begin{align}
\log|M'|\leq\frac12 H_{\max}^{\varepsilon_1}(C|B)_\rho
-
\frac12 H_{\min}^{\varepsilon_2}(C|BR)_\rho+\log\frac1{\varepsilon_3}+\log\frac1{\varepsilon_4}+2\,,\label{eq:bctq}
\end{align}
and channels
$\Gamma_{ACT_A'\to AM'T_A''}$
and
$\Lambda_{BM'T_B'\to BCT_B''}$
such that
\begin{align}\label{eq:bct}
P\Big((\Lambda\circ\Gamma)\big(\rho_{ABCR}\otimes\Phi^{(d_{\mathrm{in}})}_{T_A'T_B'}\big),\;\rho_{ABCR}\otimes\Phi^{(d_{\mathrm{out}})}_{T_A''T_B''}\Big)\leq\varepsilon_{\mathrm{rd}}
\,,
\end{align}
for
$\varepsilon_{\mathrm{rd}}$ as in \eqref{eq:erd},
where on the right-hand side the system $C$ is held by Bob. The protocol is one-way: Alice applies $\Gamma$, sends $M'$, and Bob applies $\Lambda$.
\end{proposition}

\subsection{Auxiliary Codes}
The construction combines two quantum information-processing primitives: blind quantum source compression and quantum
state redistribution. The former enables the reconstruction of $B_1 G_1$ without assistance, while the latter enables the reconstruction
of $G_2$, using the systems recovered in the first decoding stage and Bob's share of the correlation resource as side information.

\subsubsection{Compression Maps}
By definition, $h^*:=\overline{H}_s^{\,\varepsilon_0/2}(B_1G_1)_{\omega^\rho}$
is the smallest number $h$
for which $\trace(\omega_{B_1G_1}-2^{-h}\identity)_+\geq 1-\varepsilon_0/2$.
Let $\Pi^*$ be the spectral projector of $\omega_{B_1G_1}$ onto the eigenvalues larger than $2^{-h^{*}}$. Then,
\begin{align}\label{eq:pi-os}
\trace\left[\Pi^*\,\omega^\rho_{B_1G_1}\right]\geq
1-\frac{\varepsilon_0}{2}
\,,\quad\text{and}\quad
\rank\Pi^*\leq2^{h^*} \,.
\end{align}
Let $\Gamma^*_{\bar B_1\bar G_1\to M}$ and $\Lambda^*_{M\to B_1G_1}$ be the maps in \eqref{eq:gamma-star} for this projector, with $|M|=\rank\Pi^*$.
Hence, $q=\log|M|\leq h^*$, which is \eqref{eq:t2q}.

\subsubsection{Redistribution Maps} Apply Proposition~\ref{prop:bct} to the pure state $\omega_{RB_1G_1G_2ET_B}$ with
\begin{align}
A\leftarrow E,\qquad C\leftarrow G_2,\qquad B\leftarrow B_1G_1T_B\,,
\end{align}
and reference $R$. This yields maps 
$\Gamma_{\bar EG_2T_A'\to EM'T_A''}$ and $\Lambda_{B_1G_1M'T_BT_B'\to B_1G_1G_2T_BT_B''}$, with a message $M'$ that satisfies \eqref{eq:t2qp} and with a maximally entangled resource $\Phi^{(d_{\mathrm{in}})}_{T_A'T_B'}$.

\subsection{The Full Protocol}
We are now ready to describe the full encoding and decoding procedure. The two decoding stages are coupled through the
systems $B_1G_1$, which are reconstructed in the first stage and subsequently serve as side information in the second stage.

The correlation resource is $\psi_{T_AT_B}\otimes\Phi^{(d_{\mathrm{in}})}_{T_A'T_B'}$. Alice always holds $T_AT_A'$, and Bob holds $T_BT_B'$ only in the optimistic scenario. 

\paragraph*{Encoder}
Alice first applies the isometric map $\mathcal{V}_{AT_A\to\bar B_1\bar G_1\bar G_2E}$ to the channel input $A$ and her share $T_A$ of the correlation state. 
She then applies
the compression encoder
$\Gamma^*_{\bar B_1\bar G_1\to M}$ to $\bar B_1 \bar G_1$
and the
redistribution encoder $\Gamma_{\bar G_2ET_A'\to EM'T_A''}$  to
$\bar G_2 E T_A'$.
The overall encoding channel is therefore
\begin{align}
 \mathcal{P}=(\Gamma^*\otimes\Gamma)\circ \mathcal{V}\,.   
\end{align}

Since the two auxiliary encoding channels act on disjoint
systems, neither operation requires feedback from Bob.
Alice transmits $M$ and $M'$ through the reliable and unreliable quantum links, respectively, independently of resource availability. 

\paragraph*{Decoder}
Bob employs a sequential decoding procedure, as described below.

\subsubsection{First Decoding Stage}
Bob applies the compression decoder $\Lambda^*_{M\to B_1G_1}$ to the reliable quantum message $M$, reconstructing $B_1 G_1$.
In the pessimistic scenario, Bob discards $G_1$, leaving the guaranteed output $B_1$, and the protocol concludes. 
The pessimistic decoding channel is thus 
\begin{align}
  \mathcal{D}^*&:=\trace_{G_1}\circ\Lambda^* \,.  
\end{align}
In the optimistic scenario, Bob retains $B_1 G_1$ and proceeds to the second decoding stage. 

\subsubsection{Second Decoding Stage}
In the optimistic scenario, Bob has access to the unreliable quantum message $M'$ and the correlation systems $T_B T_B'$. He applies the redistribution decoder 
$\Lambda_{M'B_1G_1T_BT_B'\to B_1G_1G_2T_BT_B''
}$, 
using $B_1 G_1 T_B$ as side information to reconstruct $G_2$. 
Finally, he applies the recovery channel 
$\mathcal{K}_{B_1 G_1 G_2 T_B\to B_1 B_2}$ to generate the extended output $B_1 B_2$.
The optimistic decoding channel 
\begin{align}
    \mathcal{D} &:=\mathcal{K}\circ\trace_{T_B''}\circ\Lambda\circ\Lambda^* \,.
\end{align}

\subsection{Error Analysis}

Let $\widetilde\omega^\rho :=(\Lambda^*\circ \Gamma^*\otimes\mathrm{id}_{RG_2ET_B})(\omega^\rho)$. By Lemma~\ref{lem:compress} with $A\leftarrow B_1G_1$, $R\leftarrow RG_2ET_B$ and $\varepsilon=\varepsilon_0/2$,
\begin{align}\label{eq:os-comp}
\frac{1}{2} \norm{\widetilde\omega^\rho-\omega^\rho}_1\leq\sqrt{\varepsilon_0}
\,.
\end{align}
By \eqref{eq:pi-os}, $q=\log|M|\leq h^*=\overline{H}_s^{\,\varepsilon_0/2}(B_1G_1)_{\omega^\rho}$.

\paragraph*{Pessimistic Scenario} Bob holds only $M$. The redistribution encoder acts on systems whose outputs do not reach Bob, and it is trace preserving. The state of $RB_1$ after decoding is therefore $\widetilde\omega_{RB_1}$. By the guaranteed-output consistency \eqref{Equation:Unavailable-condition}, $\omega_{RB_1}=(\mathrm{id}_R\otimes\mathcal{E}^{(1)})(\phi^\rho_{RA})$. By \eqref{eq:os-comp} and monotonicity of the trace distance,
\begin{align}
\delta_e^*(\rho_A)=\frac{1}{2}\norm{\widetilde\omega_{RB_1}^\rho-\omega_{RB_1}^\rho }_1 
\leq\sqrt{\varepsilon_0}
\,.
\end{align}

\paragraph*{Optimistic Scenario} 
Define the redistribution channel, with its resource included, by
\begin{align}
\mathcal{N}(\theta):=(\Lambda\circ\Gamma)\big(\theta\otimes\Phi^{(d_{\mathrm{in}})}_{T_A'T_B'}\big)\,.
\end{align}
The compression maps and the redistribution encoder act on different systems and hence commute. The state before the recovery channel is thus $\mathcal{N}(\widetilde\omega^\rho)$. By monotonicity and \eqref{eq:os-comp},
\begin{align}
\frac{1}{2}\norm{\mathcal{N}(\widetilde\omega^\rho)
-
\mathcal{N}(\omega^\rho)}_1
\leq 
\frac{1}{2}
\norm{\widetilde\omega^\rho-\omega^\rho}_1
\leq\sqrt{\varepsilon_0}
\,.
\end{align}
By \eqref{eq:bct} and the Fuchs-van de Graaf inequality,
\begin{align}
\frac{1}{2}\norm{\mathcal{N}(\omega^\rho)
-
\omega^\rho\otimes\Phi^{(d_{\mathrm{out}})}_{T_A''T_B''}}_1
\leq\varepsilon_{\mathrm{rd}}\,.
\end{align}
The triangle inequality gives $\frac{1}{2}\norm{\mathcal{N}(\widetilde\omega^\rho)
-
\omega^\rho\otimes\Phi^{(d_{\mathrm{out}})}}_1
\leq
\sqrt{\varepsilon_0}+\varepsilon_{\mathrm{rd}}$. 

Finally, apply $\mathcal{K}\circ\trace_{ET_A''T_B''}$ to both states. By the extended-output recovery \eqref{Equation:Available-condition}, the second state is mapped to $(\mathrm{id}_R\otimes\mathcal{E})(\phi^\rho_{RA})$. Monotonicity yields
\begin{align}
\delta_e(\rho_A)\leq\sqrt{\varepsilon_0}+\varepsilon_{\mathrm{rd}}\,.
\end{align}
This completes the proof of Theorem~\ref{Theorem: One-shot fixed-source achievability result}. \qed

\section{Asymptotic Analysis: Achievability Proof
}
\label{Section: Asymptotic Analysis}

In this section, we prove the inner bounds in Theorem~\ref{Theorem: Asymptotic channel simulation}. 
We begin with achievability of the single-letter region,
\begin{align}
\label{eq:RQ}
\mathcal{R}_Q(\mathcal{E}^{(1)},\mathcal{E})
:=
\bigcup_{(\psi,V,\mathcal{K})\in\mathscr{L}(\mathcal{E}^{(1)},\mathcal{E})}
\left\{
(Q,Q'):
\begin{array}{l}
Q\geq\displaystyle\max_{\rho}H(B_1G_1)_{\omega^\rho}
\\[3pt]
Q'\geq\displaystyle\frac{1}{2}\max_{\rho}
I\!\left(G_2;R\,\middle|\,B_1G_1T_B\right)_{\omega^\rho}
\end{array}
\right\}\,.
\end{align}
where the maxima are over all input states and $\omega^\rho$ is the state defined in \eqref{Equation: Layered extension state}.

Throughout this section, 
we fix a layered extension $(\psi,\mathcal V,\mathcal{K})\in\mathscr{L}(\mathcal{E}^{(1)},\mathcal{E})$, with $\mathcal{V}_{AT_A\to B_1 G_1G_2 E}(\theta)=\mathsf V\theta \mathsf V^{\dagger}$. % 
We note that since $\omega^\rho$ is pure on $G_2,RB_1 G_1 T_B,E$, we have $H(G_2|RB_1 G_1 T_B)_{\omega^\rho}=-H(G_2|E)_{\omega^\rho}$  by entropy duality~\cite[Sec.~5.3]{Tomamichel2016},
and therefore
\begin{align}\label{eq:Jcmi}
H(G_2|B_1 G_1 T_B)_{\omega^\rho}+H(G_2|E)_{\omega^\rho}=
I({G_2};{R}|{B_1G_1T_B})_{\omega^\rho}
 \,.
\end{align}

\subsection{Elementary Tools}% 
\label{sec:tools}

\subsubsection{The de Finetti Input} Let $\zeta^{(n)}_{R^nA^n}$ be the de~Finetti state of Definition~\ref{Definition: de Finetti State}, with purification $\ket{\zeta^{(n)}}_{R'R^nA^n}$, and let $g_n:=(n+1)^{|A|^2-1}$. 
The state $\zeta^{(n)}_{R^nA^n}$ lies in the convex hull of the tensor-power states on the symmetric subspace of $(\mathcal{H}_R\otimes\mathcal{H}_A)^{\otimes n}$, whose dimension is at most $(n+1)^{|A|^2-1}$. By Carath\'eodory's theorem, as in \cite{berta2011quantum},
\begin{align}\label{eq:cara}
\zeta^{(n)}_{R^nA^n}=\sum_{j=1}^{k(n)}p_J(j)\phi_j^{\otimes n}
\,,\quad 
k(n)\leq (n+1)^{2(|A|^2-1)},
\end{align}
for pure states $\phi_j$ on $RA$ and a probability vector $p_J(\cdot)$. Let $\rho_j:=\tr_R\phi_j$ and 
\begin{align}
    \ket{\omega_j}_{RB_1 G_1 G_2 E T_B}:=(\identity\otimes  \mathsf V\otimes\identity)(\ket{\phi_j}_{RA}\otimes\ket{\psi}_{T_A T_B})
    \,.
\end{align}
 The entropies $H(G_2|B_1 G_1 T_B)_{\omega_j}$ and $H(G_2|E)_{\omega_j}$ % 
depend on $\phi_j$ only through $\rho_j$. 

The state $\zeta^{(n)}_{R^nA^n}$ is supported on the symmetric subspace of $(\mathcal{H}_R\otimes\mathcal{H}_A)^{\otimes n}$, on which $\mathsf U_\pi\otimes \mathsf U_\pi$ acts as the identity. Every purification therefore satisfies 
$(\identity\otimes \mathsf U_\pi
\otimes \mathsf U_\pi)\ket{\zeta^{(n)}}_{R' R^n A^n}
=
\ket{\zeta^{(n)}}_{R' R^n A^n}$, 
that is,
\begin{align}\label{eq:zeta-perm}
(\identity\otimes \identity\otimes \mathsf U_\pi)\ket{\zeta^{(n)}}_{R' R^n A^n}=(\identity\otimes \mathsf U_{\pi^{-1}}\otimes\identity)\ket{\zeta^{(n)}}_{R' R^n A^n} 
\,.
\end{align}

\subsubsection{Smooth Max-Entropy} We use the duality $H_{\max}^\varepsilon(A|B)_\sigma=-H_{\min}^\varepsilon(A|C)_\sigma$ for pure $\ket{\sigma}_{ABC}$  and the following two lemmas.

\begin{lemma}[Asymptotic equipartition property {\cite[Th. 9]{TomamichelColbeckRenner:09p}}]\label{lem:aep}
Let $\sigma_{AB}$ be a state, $\varepsilon\in(0,1)$, and 
 $n\geq\frac85\log(2/\varepsilon^2)$. Then
\begin{align}
H_{\max}^\varepsilon(A^n|B^n)_{\sigma^{\otimes n}}&\leq n H(A|B)_\sigma+\sqrt{n}\,\Delta(\varepsilon,|A|)
\,,
\end{align}
where $\Delta(\varepsilon,d):=4\log\left(2\sqrt d+1\right)\sqrt{\log(2/\varepsilon^2)}$.
\end{lemma}

Lemma~\ref{lem:aep} follows from the min-entropy bound of \cite[Th. 9]{TomamichelColbeckRenner:09p}, applied to $A$ given a purifying system $C$ of $\sigma_{AB}$, together with the duality property \cite[Lemm. 6.4]{Tomamichel2016}. 
The convergence parameter there is
$
\eta=2^{-\frac12 H_{\min}(A|C)_\sigma}+2^{\frac12H_{\max}(A|C)_\sigma}+1 
$. % 
Since the min/max entropies are bounded between 
$\pm \log|A|$,
we have $\eta\leq2\sqrt{|A|}+1$. The correction term thus depends on $\sigma$ only through $|A|$, and the bound is uniform over all states. % 
This uniformity is essential below, since the decomposition \eqref{eq:cara} depends on $n$.

\begin{lemma}[Smooth max-entropy of a mixture, cf. {\cite[Lemm.~11]{MorganWinter:14p}}]\label{lem:mix}
Let $\sigma_1,\dots,\sigma_n$ be normalized states on $AB$, let $q_1,\dots,q_n\geq0$ with $0<\sum_j q_j\leq1$, and let $\varepsilon\in[0,1)$. Then,
\begin{align}
H_{\max}^\varepsilon(A|B)_{\sum_jq_j\sigma_j}
\leq
\max_{1\leq j\leq n}H_{\max}^\varepsilon(A|B)_{\sigma_j}+\log n 
\,.
\end{align}
\end{lemma}
For normalized mixtures, the claim follows from {\cite[Lemm.~11]{MorganWinter:14p}. The extension to subnormalized mixtures follows by setting $t=\sum_jq_j$ and observing that $H_{\max}^{\varepsilon}(A|B)_{t\sigma}\leq H_{\max}^{\varepsilon}(A|B)_\sigma+\log t$ for $0<t\leq1$, by contractivity of the purified distance under trace-nonincreasing completely positive maps and the scaling property of the max-entropy.

\subsubsection{Embezzlement} Different branches of our protocol consume and produce different amounts of entanglement. As in \cite{bennett2014quantum} and \cite{berta2011quantum}, this is handled by embezzling states.

\begin{proposition}[Universal embezzlement {\cite{van2003universal}}]\label{prop:emb}
For every integer $d\geq1$ and every $\beta>0$ there exist an integer $b$ and a bipartite pure state $\ket{\mu_b}\in\mathbb{C}^b\otimes\mathbb{C}^b$ with the following property. For every $d'\leq d$ and every unit vector $\ket{\psi}\in\mathbb{C}^{d'}\otimes\mathbb{C}^{d'}$ there are unitaries $\mathsf U_A^\psi$ and $\mathsf U_B^\psi$ on $\mathbb{C}^b\otimes\mathbb{C}^{d'}$, acting on Alice's and on Bob's systems respectively, such that
\begin{align}
\norm{(\mathsf U_A^\psi\otimes \mathsf U_B^\psi)\big(\ket{\mu_b}\otimes\ket{0}\ket{0}\big)-\ket{\mu_b}\otimes\ket{\psi}}\leq\beta 
\,.
\end{align}
\end{proposition}

\subsubsection{Universal Source Compression}\label{sec:ucomp}
The reliable layer uses a projector that works for all tensor-power sources of bounded entropy and commutes with permutations. 
 The construction goes back to \cite{jozsa1998universal}. 
For completeness, we include a short proof in Appendix~\ref{app:ucomp}, following the arguments in
\cite{jozsa1998universal,Hayashi2002,7476883}.

\begin{lemma}[Universal compression]\label{lem:ucomp}
Let $d\geq1$, $r>0$ and $n\geq1$. There is a projector $\Pi_n\equiv\Pi_n(r)$ on $(\mathbb{C}^d)^{\otimes n}$ such that
\begin{enumerate}[(i)]
\item $\mathsf U_\pi\Pi_n=\Pi_n\mathsf U_\pi$ for all $\pi\in S_n$,
\item $\log\rank\Pi_n\leq nr+(d^2+d)\log(n+1)$,
\item for every $\delta>0$ there is a constant $c=c(\delta,d)>0$ such that, for every state $\sigma$ on $\mathbb{C}^d$ with $H(\sigma)\leq r-\delta$,
\begin{align}
\trace\left[(\identity-\Pi_n)\sigma^{\otimes n}\right]\leq(n+1)^d 2^{-nc}
\,.
\end{align}
\end{enumerate}
\end{lemma}

\subsection{Universal State Transfer}% 
\label{sec:ured}

In this section, we focus on the unreliable communication link.
The one-shot bound \eqref{eq:t2qp} is a sum of two smooth max-entropies after duality. On the de~Finetti input, each term is governed by its own worst input state, which in general costs more than $\max I(G_2;R|B_1 G_1 T_B)$. We avoid this loss by estimating $H(G_2|E)$ coherently on a small sample. On a slice where $H(G_2|E)\approx z$, we have $H(G_2|B_1 G_1 T_B)\leq \max I(G_2;R|B_1 G_1 T_B)-z$ up to the slice width, so the two worst cases add up to $\max I(G_2;R|B_1 G_1 T_B)$. Both systems $G_2$ and $E$ are held by Alice, hence the estimation is local and does not depend on the resource status.
The coherent execution of branch-dependent redistribution protocols, with embezzling states that supply and absorb the entanglement and with the measurement outcome sent along so that the preprocessing can be undone, follows the approach sketched in \cite{berta2016smooth} in the discussion that precedes their Eq.~(4.57). There, the branches arise from flattening the spectrum of the system to be transferred. Here, they arise from an estimate of a conditional entropy on a sublinear sample of a de~Finetti source.

\begin{lemma}[Entropy estimation]\label{lem:est}
Let $\delta>0$. There exist a finite set  $\mathcal{Z}\subset\mathbb{R}$ and constants $c_\delta>0$ and 
$a_0\geq1$, depending only on $\delta$, $|G_2|$ and $|E|$, and for every $m\geq1$ a POVM $\{\mathsf F_z\}_{z\in\mathcal{Z}}$ on $(\mathcal{H}_{G_2}\otimes\mathcal{H}_E)^{\otimes m}$, such that for every state $\sigma_{G_2E}$,
\begin{align}\label{eq:est}
\sum_{z\in\mathcal{Z}:\ |z-H(G_2|E)_\sigma|>\delta}\operatorname{Tr}\left[
\mathsf F_z\,\sigma^{\otimes m}\right]\leq a_0\,e^{-c_\delta m}
\,.
\end{align}
\end{lemma}
The  lemma above can be obtained from \cite[Sec. IV-C1]{bennett2014quantum} by estimating the joint and marginal entropies separately (see also \cite[Prop. 2.1]{faist2021thermodynamic}). For completeness, we provide a direct proof in Appendix~\ref{app:est}.
We refer to $z\in\mathcal{Z}$ as \emph{branches}. 
The next lemma combines branch protocols coherently. 

\begin{lemma}[Coherent combination]\label{lem:cc}
Let $Z\sim p_Z$ be a discrete random variable on a finite set $\mathcal{Z}$, and let $\mathcal{Z}_0\subseteq\mathcal{Z}$. 
Consider two sets of unit vectors
$\Big\{\left|\theta{(z)}\right\rangle_{ABR}\Big\}_{z\in\mathcal Z}$
and
$\Big\{\left|\widehat\theta{(z)}\right\rangle_{A'B'R}\Big\}_{z\in\mathcal Z}$.
Let $\varepsilon\in[0,1)$, and suppose that for every $z\in\mathcal{Z}_0$ there are a bipartite pure state $\left|\chi{(z)}\right\rangle_{T_A' T_B'}$  and channels $\Gamma{(z)}_{AT'_A\to A'M'_1(z)}$ and $\Lambda{(z)}_{M'_1(z)BT'_B\to B'}$ such that
\begin{align}\label{eq:cc-hyp}
F\left(\widehat\theta{(z)}\,,\;(\Lambda{(z)}\circ\Gamma{(z)}) ({\theta{(z)}}\otimes\chi{(z)} )\right)\geq1-\varepsilon^2 \,.
\end{align}
Then, for every $\beta>0$, there exist an embezzling state $\left|\mu_b\right\rangle_{S_A S_B}$, junk systems $C_A,C_B$, an isometry $\mathsf G_{M'_0 A S_A\to M'_0 A'M'_1 S_AC_A}$ on Alice's side, and an isometry $\mathsf L_{M'_0 M'_1 BS_B\to M'_0 B'S_BC_B}$ on Bob's side such that the vectors
\begin{align}
\left|\theta\right\rangle:=\sum_{z\in\mathcal{Z}}\sqrt{p_Z(z)}\,\left|z\right\rangle_{M'_0}\otimes \left|\theta{(z)}\right\rangle_{ABR}
\,,\quad
\left|\widehat\theta\right\rangle:=\sum_{z\in\mathcal{Z}}\sqrt{p_Z(z)}\,\left|z\right\rangle_{M_0'}\otimes \left|\widehat\theta{(z)}\right\rangle_{A'B'R}
\end{align}
satisfy
\begin{align}
\label{eq:cc}
\norm{\mathsf L \mathsf G \left(
\ket{\theta}_{M_0' ABR} \otimes \ket{\mu_b}
\right)
-
\ket{\widehat\theta}_{M_0' A' B' R }\otimes
\ket{\mu_b}\otimes \ket{0}_{C_A} \ket{0}_{C_B}
}^2
\leq
\sqrt2 \varepsilon + 2\beta + 2\sqrt{\Pr(Z\notin\mathcal{Z}_0)}  \,.
\end{align}
Alice sends $M'_0$ and $M'_1$ to Bob. If
$\mathcal Z_0\neq\varnothing$, the common message can be
chosen so that
\begin{align}
\log|M'_0M'_1|
\leq \log|\mathcal Z|
+\max_{z\in\mathcal Z_0}\log|M'_1(z)|.
\end{align}
\end{lemma}
The proof of Lemma~\ref{lem:cc} is given in Appendix~\ref{app:cc}.
We refer to $M_0'$ and $M_1'$ as the branch label and the branch message, respectively. 

Next, we consider state transfer for the de Finetti state.
Define the pure state
\begin{align}\label{eq:Omega}
\ket{\Omega^{(n)}}_{R'R^nB_1^n G_1^n G_2^n E^n T_B^n}:=(\identity_{R'R^n}\otimes \mathsf V^{\otimes n}\otimes \identity_{T_B^n})\left(\ket{\zeta^{(n)}}_{R'R^n A^n} \otimes \ket{\psi}_{T_A T_B}^{\otimes n}\right)
\,.
\end{align}
By \eqref{eq:cara}, its reduced state is a mixture of tensor-power states,
\begin{align}\label{eq:Ommix}
\Omega^{(n)}_{R^nB_1^n G_1^n G_2^n E^n T_B^n}=
\sum_{j=1}^{k(n)} p_J(j) \omega_j^{\otimes n}
\,.
\end{align}

\begin{proposition}[State transfer for the purified de~Finetti input]\label{prop:ured}
Let $\delta>0$. For all sufficiently large $n$, there exist an embezzling state $\ket{\mu_b}$, a message system $M'$ with
\begin{align}\label{eq:ured-rate}
\log|M'|\leq n\left(\frac12 \max_{\rho_A} I({G_2};{R}|{B_1G_1T_B})_{\omega^\rho}+\delta\right),
\end{align}
and channels $\Gamma^{(n)}_{ G_2^n E^n S_A\to M'}$ and $\Lambda^{(n)}_{ M' B_1^n G_1^n T_B^n S_B\to G_2^n B_1^n G_1^n T_B^n}$ such that 
\begin{align}\label{eq:ured-err}
\frac12 \norm{\left(\operatorname{id}_{R'R^n}\otimes\mathcal N^{(n)}\right)\left(\ketbra{\Omega^{(n)}}_{R'R^nB_1^n G_1^n G_2^n E^n T_B^n}\right)
-
\Omega^{(n)}_{R'R^n G_2^n B_1^n G_1^n T_B^n}}_1
\leq
2^{-n^{1/4}} 
\,,
\end{align}
where $\Omega^{(n)}_{R'R^n G_2^n B_1^n G_1^n T_B^n}$ is the reduced state of $\ket{\Omega^{(n)}}_{R'R^nB_1^n G_1^n G_2^n E^n T_B^n}$,  having traced out $E^n$,
and
the map $\mathcal{N}^{(n)} $ on $G_2^n E^n B_1^n G_1^n T_B^n$ is defined by 
\begin{align}
\mathcal{N}^{(n)}(\theta):=\Lambda^{(n)}\circ \Gamma^{(n)}(\theta\otimes\mu_b)
\,.
\end{align}
\end{proposition}

\begin{proof}
Let 
\begin{align}
m:=\lceil n^{2/3}\rceil \,,\quad \ell:=n-m \,.
\end{align}
We call the first $m$ copies the sample. 
The first step in the proof is entropy estimation.
\paragraph{Coherent Estimation}
Let $\mathcal{Z}$, $\{\mathsf F_z\}$, $c_{\delta/2}$, $a_0$ be as in Lemma~\ref{lem:est} with accuracy $\delta/2$ and sample size $m$. % 
Define the isometry $\mathsf F_{G_2^mE^m\to G_2^mE^mM'_0}$ by
\begin{align}
&\mathsf F:=\sum_{z\in\mathcal{Z}}\sqrt{\mathsf F_z}\otimes\ket {z}_{M_0'}
\,.
\intertext{Then,}
\label{eq:Theta}
&\mathsf F\ket{\Omega^{(n)}}
=
\sum_{z\in\mathcal{Z}}\sqrt{p_Z(z)}
\ket {z}_{M_0'}
\otimes 
\ket{\theta{(z)}}
\,,
\intertext{for} 
&p_Z(z):=\trace\left[ \mathsf F_z \Omega^{(n)}_{G_2^m E^m} \right] 
\,,
\intertext{and} 
&\ket{\theta{(z)}}
:=\frac{(\sqrt{\mathsf F_z} \otimes\identity) \ket{\Omega^{(n)}}% 
}{\sqrt{p_Z(z)}} 
\,,
\end{align}
if $p_Z(z)>0$, and arbitrary $\ket{\theta{(z)}}$ otherwise.

\paragraph{Branch Concentration}
Next, we show that the branch states are concentrated on one slice $\mathcal{Z}_0$, for which 
$H(G_2|E)_{\omega_j} % 
\approx z$.
Let $z\in\mathcal{Z}$ with $p_Z(z)>0$. By \eqref{eq:Ommix}, the reduced state of $\theta{(z)}$ on the remaining $\ell=n-m$ copies of $G_2E B_1 G_1 T_B$ is
\begin{align}\label{eq:cond}
&(\theta{(z)})_{ G_2^\ell E^\ell B_1^\ell G_1^\ell T_B^\ell} 
=
\sum_{j=1}^{k(n)}p_{J|Z}(j|z)\cdot (\omega_j)_{G_2E B_1 G_1 T_B}^{\otimes \ell}
\intertext{where}
&p_{J|Z}(j|z):= \frac{p_J(j) \trace[\mathsf F_z(\omega_j)_{G_2E}^{\otimes m}]}{p_Z(z)}\,.
\end{align}
Let 
\begin{align}
&\mathcal I(z):= \left\{j:|H(G_2|E)_{\omega_j} % 
-z|
\leq
\frac{\delta}2 \right\}
\,, % 
\label{Equation:Iz definition}
\intertext{and} 
& f(z):=\Pr(J\notin\mathcal I(z)|Z=z)
\,.
\end{align}
By \eqref{eq:est} applied to each $\sigma=(\omega_j)_{G_2E}$,
\begin{align}
\mathbb{E} f(Z)% 
&=
\sum_j p_J(j) \sum_{z:\,j\notin \mathcal I(z)} \trace[\mathsf F_z\cdot (\omega_j)_{G_2E}^{\otimes m}]
\nonumber\\
&\leq
\eta_\delta(n):=a_0e^{-c_{\delta/2}m}
\,.
\end{align}

Let 
\begin{align}
\mathcal{Z}_0:=\left\{
z\in\mathcal{Z} \,:\:
p_Z(z)>0 \,,\quad 
f(z)
\leq\sqrt{\eta_\delta(n)}
\right\}
\,.
\label{Equation:Z0 def}
\end{align}
By Markov's inequality,
\begin{align}\label{eq:bad}
\Pr(Z\notin \mathcal{Z}_0)
&= \Pr(f(Z)>\sqrt{\eta_\delta(n)})
\nonumber\\
&\leq \frac{\mathbb{E} f(Z)}{\sqrt{\eta_\delta(n)}}
\nonumber\\
&\leq\sqrt{\eta_\delta(n)}\,.
\end{align}

\paragraph{Individual Branch Rate}
We now analyze the cost of one branch through the one-shot redistribution theorem.
Fix $z\in\mathcal{Z}_0$. The state $\theta{(z)}$ is pure on $G_2^\ell E^\ell  B_1^\ell G_1^\ell T_B^\ell\widetilde R$, where $\widetilde R:=R'R^n G_2^m E^m B_1^m G_1^m T_B^m $ contains the reference and the sample. Apply Proposition~\ref{prop:bct} (see \cite[Th. 3]{berta2016smooth}) to $\theta{(z)}$, with $A\leftarrow E^\ell$, $C\leftarrow G_2^\ell$, $B\leftarrow  B_1^\ell G_1^\ell T_B^\ell$ and reference $\widetilde R$, with $\varepsilon_3=\varepsilon_4=\beta(n):=
2^{-n^{1/3}} % 
$ and
$% 
\varepsilon_1=\varepsilon_2=\varepsilon(n) :=\big(2\sqrt{\eta_\delta(n)}\big)^{1/2}+\beta(n) 
$ % 
(for large $n$, these parameters satisfy \eqref{eq:erd}).
By duality, $-H_{\min}^{\varepsilon(n)}(G_2^\ell| B_1^\ell G_1^\ell T_B^\ell R)_{\theta{(z)}}=H_{\max}^{\varepsilon(n)}(G_2^\ell|E^\ell)_{\theta{(z)}}$. The message $M'_1(z)$ of this branch thus satisfies
\begin{align}\label{eq:branch1}
\log|M'_1(z)|\leq\frac12H_{\max}^{\varepsilon(n)}(G_2^\ell| B_1^\ell G_1^\ell T_B^\ell)_{\theta{(z)}} + \frac12H_{\max}^{\varepsilon(n)}(G_2^\ell|E^\ell)_{\theta{(z)}}+2n^{1/3}+2 
\,.
\end{align}

 We now bound the first term. 
Split the mixture \eqref{eq:cond} as
\begin{align}
&(\theta{(z)})_{ G_2^\ell  B_1^\ell G_1^\ell T_B^\ell}=
\tau+\tau^{\mathrm{bad}}
\intertext{with} 
\tau:&=\sum_{j\in \mathcal I(z)} p_{J|Z}{(j|z)}\cdot (\omega_j)^{\otimes \ell}_{G_2 B_1 G_1 T_B}
\intertext{and} 
\trace\tau^{\mathrm{bad}}&=f(z)=\Pr(J\notin\mathcal I(z)|Z=z)
\,.
\end{align}
Since $\tau\leq\tau+\tau^{\mathrm{bad}}$ and the square root is operator monotone, 
$\norm{\sqrt{\tau+\tau^{\mathrm{bad}}}\sqrt\tau}_1\geq \trace\tau=1-f(z)$. Hence, 
the purified distance between 
 $(\tau+\tau^{\mathrm{bad}})$ and $\tau$ 
 satisfies
\begin{align}
P(\tau+\tau^{\mathrm{bad}},\tau)
&=\sqrt{1-\norm{\sqrt{\tau+\tau^{\mathrm{bad}}}\sqrt\tau}_1^2}
\nonumber\\
&\leq
\sqrt{1-(1-f(z))^2}
\nonumber\\
&\leq
\sqrt{2f(z)}
\nonumber\\
&\leq (2\sqrt{\eta_\delta(n)})^{1/2}
\,,
\end{align}
as $z\in\mathcal{Z}_0$ (see \eqref{Equation:Z0 def}).
Therefore, $\mathfrak{B}^{\beta(n)}(\tau)\subseteq\mathfrak{B}^{\varepsilon(n)}(\tau+\tau^{\mathrm{bad}})$, and % 
\begin{align}\label{eq:branch2}
H_{\max}^{\varepsilon(n)}(G_2^\ell| B_1^\ell G_1^\ell T_B^\ell)_{\theta{(z)}}
\leq
H_{\max}^{\beta(n)}(G_2^\ell| B_1^\ell G_1^\ell T_B^\ell)_\tau
\end{align}

By Lemma~\ref{lem:mix},
\begin{align}\label{eq:branch2a}
H_{\max}^{\beta(n)}(G_2^\ell| B_1^\ell G_1^\ell T_B^\ell)_\tau
\leq
\max_{j\in \mathcal I(z)} 
H_{\max}^{\beta(n)}(G_2^\ell| B_1^\ell G_1^\ell T_B^\ell)_{(\omega_j)^{\otimes \ell}}
+
\log k(n) 
\,,
\end{align}
and by the asymptotic equipartition property in Lemma~\ref{lem:aep} (see \cite[Th. 9]{TomamichelColbeckRenner:09p}),
\begin{align}\label{eq:branch2b}
H_{\max}^{\beta(n)}(G_2^\ell| B_1^\ell G_1^\ell T_B^\ell)_{(\omega_j)^{\otimes \ell}}
\leq
 \ell H(G_2|B_1 G_1 T_B)_{\omega_j}+\sqrt \ell\,\Delta(\beta(n),|G_2|)
 \,.
\end{align}
Together, \eqref{eq:branch2}-\eqref{eq:branch2b} imply
\begin{align}\label{eq:branch2c}
H_{\max}^{\varepsilon(n)}(G_2^\ell| B_1^\ell G_1^\ell T_B^\ell)_{\theta{(z)}}
\leq
\ell \max_{j\in \mathcal I(z)}  H(G_2|B_1 G_1 T_B)_{\omega_j}+\sqrt \ell\,\Delta(\beta(n),|G_2|)+\log k(n) 
\,.
\end{align}

The same argument as in \eqref{eq:branch2}-\eqref{eq:branch2c}, with $E$ in place of $ B_1 G_1 T_B$, gives
\begin{align}\label{eq:branch3}
H_{\max}^{\varepsilon(n)}(G_2^\ell|E^\ell)_{\theta{(z)}}
\leq
\ell \max_{j\in \mathcal I(z)}
H(G_2|E)_{\omega_j}
+
\sqrt \ell\,\Delta(\beta(n),|G_2|)+\log k(n) 
\,.
\end{align}
Thus, by \eqref{eq:branch1} and \eqref{eq:branch2c}-\eqref{eq:branch3}, 
\begin{align}\label{eq:branch1a}
    \log|M'_1(z)|&\leq
    \frac12\ell \left( \max_{j\in \mathcal I(z)}  H(G_2|B_1 G_1 T_B)_{\omega_j} + \max_{j\in \mathcal I(z)}  H(G_2|E)_{\omega_j}
    \right)
    \nonumber\\ &\phantom{\leq}
    +2n^{1/3}+2 +\sqrt \ell\,\Delta(\beta(n),|G_2|)+\log k(n)\,.
\end{align}

For $j\in \mathcal  I(z)$, we have 
\begin{align}
    H(G_2|E)_{\omega_j}\geq z-\frac{\delta}{2}
\end{align}
(see \eqref{Equation:Iz definition}).
Hence,
\begin{align}
    H(G_2|B_1 G_1 T_B)_{\omega_j}
    &=
    I({G_2};{R}|{B_1G_1T_B})_{\omega_j}-H(G_2|E)_{\omega_j}
    \nonumber\\
    &\leq
    I({G_2};{R}|{B_1G_1T_B})_{\omega_j}-z+\frac{\delta}{2}
    \nonumber\\
    &\leq
    \max_{\rho_A} I({G_2};{R}|{B_1G_1T_B})_{\omega^\rho}-z+\frac{\delta}{2}
    \,.
\end{align}
Then,
\eqref{eq:branch1a} becomes
\begin{align}
    \log|M'_1(z)|&\leq
    \frac12\ell \left( \max_{\rho_A} I({G_2};{R}|{B_1G_1T_B})_{\omega^\rho} + \max_{j\in \mathcal I(z)} \left[ H(G_2|E)_{\omega_j}-z \right]+\frac{\delta}{2}
    \right)
    \nonumber\\ &\phantom{\leq}
    +2n^{1/3}+2 +2\sqrt \ell\,\Delta(\beta(n),|G_2|)+2\log k(n)
    \nonumber\\
    &\leq
    \frac12\ell \left( \max_{\rho_A} I({G_2};{R}|{B_1G_1T_B})_{\omega^\rho} + \delta
    \right)
    \nonumber\\ &\phantom{\leq}
    +2n^{1/3}+2 +2\sqrt \ell\,\Delta(\beta(n),|G_2|)+2\log k(n) 
    \nonumber\\
    &:= q_1'(n)
    \label{eq:branch1b}
\end{align}
where the last inequality holds since 
 $H(G_2|E)_{\omega_j}-z\leq \frac{\delta}{2}
$ for $j\in\mathcal I(z)$
(see \eqref{Equation:Iz definition}).

Moreover, by the one-shot state redistribution result in  \eqref{eq:bct}, and monotonicity under the partial trace over the output entanglement, the channels $\Gamma_{G_2^\ell E^\ell T'_A\to E^\ell M'_1(z)} {(z)}$ and $\Lambda_{M'_1(z) B_1^\ell G_1^\ell T_B^\ell T'_B\to G_2^\ell B_1^\ell G_1^\ell T_B^\ell} {(z)}$ of this branch satisfy \eqref{eq:cc-hyp}, with $\chi{(z)}=\Phi^{(d_{\mathrm{in}})}$, where we identify the target $\ket{\widehat\theta{(z)}}$ as equal to $\left|\theta{(z)}\right\rangle$ when $G_2^\ell$ is held by Bob, and with % 
\begin{align}
\varepsilon_{\mathrm{rd}}(n):=16\varepsilon(n)+5\sqrt{3\beta(n)} 
\label{Equation:erd combination}
\end{align}
as the fidelity parameter in \eqref{eq:cc-hyp}
(a purified distance of at most 
$\varepsilon$ means a fidelity of at least $1-\varepsilon^2$). 

\paragraph{The Protocol}
It remains to combine the branches into a single coherent protocol.
To this end, apply Lemma~\ref{lem:cc} with $ A\leftarrow G_2^\ell E^\ell$, $ B\leftarrow B_1^\ell G_1^\ell T_B^\ell$, $ A'\leftarrow E^\ell$, $ B'\leftarrow G_2^\ell B_1^\ell G_1^\ell T_B^\ell$, $\widetilde R$ as chosen above, i.e., $\widetilde R\leftarrow R'R^n G_2^m E^m B_1^m G_1^m T_B^m $, % 
and
the set $\mathcal{Z}_0$ in \eqref{Equation:Z0 def}, and $\beta\leftarrow\beta(n)$. % 
This gives isometries $\mathsf G$ and $\mathsf L$ and a common message system $M_1'$ with $\log|M_1'|\leq    q_1'(n)$. The channels of the proposition are as follows.
\begin{itemize}
\item $\Gamma^{(n)}$: Alice applies $\mathsf F$ to the sample and then $\mathsf G$ to $M_0' G_2^\ell E^\ell S_A$. She sends $M':=(M_0' M_1' G_2^m E^m)$, that is, the label, the branch message, and the whole sample. Her remaining systems are discarded only after $\mathsf G$, which contains her part of the inverse embezzling transformation.
\item $\Lambda^{(n)}$: Bob applies $\mathsf L$ to $M_0' M_1' B_1^\ell G_1^\ell T_B^\ell S_B$. 
He then applies the channel 
$\mathcal{F}_{\text{inv}}(\mathsf X)=\mathsf F^\dagger \mathsf X \mathsf F+\trace[(\identity-\mathsf F\mathsf F^\dagger)\mathsf X]\ketbra {0}_{G_2^m E^m} % 
$ to the sample $G_2^m E^m$
and $M_0'$, which inverts $\mathsf F$ on its range. He outputs $G_2^n B_1^n G_1^n T_B^n$ and discards $E^m$ and all remaining systems.
\end{itemize}

\paragraph{Error Analysis}
We compare the output of the protocol with the ideal output $\Omega_{R'R^n G_2^n B_1^n G_1^n T_B^n }$. 
The channel $\Gamma^{(n)}$ ends with the partial trace over the residual systems $E^\ell$, $S_A$, and $C_A$ of Alice. We observe that Bob's operations do not act on these systems, hence this partial trace commutes with $\Lambda^{(n)}$. 
The output state on $R'R^n G_2^n B_1^n G_1^n T_B^n$ is therefore the same if Alice keeps her residual systems and they are traced out at the very end. We adopt this convention for the analysis. Since $\mathsf F$, $\mathsf G$ and $\mathsf L$ are isometries, the state after $\mathsf L$ is then the unit vector
\begin{align}
\ket{\Psi^{(n)}}:=\mathsf L \mathsf G \mathsf F\big(\ket{\Omega^{(n)}}\otimes\ket{\mu_b}\big)\,.
\end{align}
By \eqref{eq:Theta}, the vector after $\mathsf F$ is 
\begin{align}
\mathsf F\ket{\Omega^{(n)}}=\sum_{z\in\mathcal{Z}}\sqrt{p_Z(z)}\ket{z}_{M_0'}\otimes \ket{\theta(z)}
\,. 
\end{align}
Note that this is the vector $\ket{\theta}$ of Lemma~\ref{lem:cc}.

Let $\ket{\widehat \Omega^{(n)}}$ denote the vector $\ket{\Omega^{(n)}}$ with $G_2^\ell$ regarded as a system of Bob. The operators $\sqrt{\mathsf F_z}$ act on the sample and not on $G_2^\ell$. Hence, \eqref{eq:Theta} also holds with hats, and the target vector of Lemma~\ref{lem:cc} is
\begin{align}
\ket{\widehat\theta} =\sum_{z\in\mathcal{Z}}\sqrt{p_Z(z)}\,\ket{z}_{M_0'}\otimes \ket{\widehat\theta(z)}=\mathsf F\ket{\widehat \Omega^{(n)}} \,.
\end{align}
In words, the target is the ideal state after the transfer of $G_2^\ell$, with the estimation isometry still applied to the sample.

We now apply Lemma~\ref{lem:cc}.
The hypothesis \eqref{eq:cc-hyp} holds for all 
$z\in\mathcal{Z}_0$. % 
We have % 
$\Pr(Z\notin\mathcal{Z}_0)\leq\sqrt{\eta_\delta(n)}$ by \eqref{eq:bad}. Hence, \eqref{eq:cc} reads
\begin{align}\label{eq:alpha2 n}
\Big\|\ket{\Psi^{(n)}}-\mathsf{F}\ket{\widehat \Omega^{(n)}}\otimes\ket{\mu_b}\otimes\ket{0}_{C_A} \ket{0}_{C_B}\Big\|\leq\sqrt2\,\varepsilon_{\mathrm{rd} }(n) +2\beta(n)+2\eta_\delta(n)^{1/4}=:\alpha(n) \, .
\end{align}
The three terms have the following origin:
$\sqrt 2\,\varepsilon_{\mathrm{rd}}(n)$ is the error of the redistribution protocol of a good branch, expressed as a distance of vectors, % 
$2\beta(n)$ is the error of the two embezzling transformations, one creates the input entanglement and one absorbs the output entanglement, % 
$2\eta_\delta(n)^{1/4}$ accounts for the labels outside $\mathcal{Z}_0$. 

 Bob's remaining operations are exact on the target. Let $\mathcal{T}$ denote the channel that consists of $\mathcal{F}_{\text{inv}}$, followed by the partial trace over $E^n$, $S_A S_B$ and $C_AC_B$. The output of the protocol is $\mathcal{T}(\ketbra{\Psi^{(n)}})$. 
 The state $\mathsf F \widehat\Omega^{(n)} \mathsf 
 F^\dagger$ is supported on the range of $\mathsf F$. The second term of $\mathcal{F}_{\text{inv}}$ therefore vanishes, and the first term gives $\mathsf F^\dagger\mathsf F\widehat\Omega^{(n)} \mathsf F^\dagger\mathsf F=\widehat\Omega^{(n)}$. % 
 The partial trace then removes $E^n$, the embezzling state and the junk systems. Hence,
\begin{align}
\mathcal{T}\Big(\mathsf F\widehat\Omega^{(n)} \mathsf F^\dagger\otimes\mu_b\otimes\ketbra{0}_{C_A}\otimes\ketbra{0}_{C_B}\Big)=\Omega^{(n)}_{R'R^n G_2^n B_1^n G_1^n T_B^n} \,,
\end{align}
which is the ideal output. % 

To conclude, the two states in \eqref{eq:ured-err} are the images under $\mathcal T$ of two pure states, and by \eqref{eq:alpha2 n} the corresponding vectors are within $\alpha(n)$ of each other.
The trace distance does not increase under $\mathcal T$, and by \eqref{eq:vec} the trace distance of two pure states is at most the distance of their vectors. Hence,
\begin{align}
\frac12 \norm{(\mathrm{id}_{R'R^n}\otimes\mathcal{N}^{(n)})\big(\Omega^{(n)}\big)
-
\Omega^{(n)}_{R'R^n G_2^n B_1^n G_1^n T_B^n}}_1 \leq\alpha(n) 
\,.
\end{align}
It remains to bound $\alpha(n)$. Since $m\geq n^{2/3}$, the quantity $\eta_\delta(n)^{1/4}=a_0^{1/4}e^{-c_{\delta/2}m/4}$ decays faster than $\beta(n)=2^{-n^{1/3}}$. For large $n$, we thus have $\varepsilon(n) =\sqrt2 \eta_\delta(n)^{1/4}+\beta(n) \leq 2\beta(n)$ and $\varepsilon_{\mathrm{rd}}(n) \leq 32\beta(n) + 5\sqrt3\cdot2^{-n^{1/3}/2}$. The dominant term of $\alpha(n)$ is $5\sqrt6\cdot2^{-n^{1/3}/2}$, and $\alpha(n)\leq13\cdot2^{-n^{1/3}/2}$ for large $n$. Since $(\frac12n^{1/3}-n^{1/4})\to\infty$, this is at most $2^{-n^{1/4}}$ for large $n$, which proves \eqref{eq:ured-err}.

\paragraph{Rate Analysis}
The message consists of the label, the branch message, and the sample. Hence,
\begin{align}
\log|M'|&=\log|\mathcal{Z}|+\log|M_1'|+m\log(|G_2||E|)
\nonumber\\
&\leq\log|\mathcal{Z}|+ q_1'(n)+m\log(|G_2||E|) .
\end{align}
We note $m\log(|G_2||E|)=O(n^{2/3})$ because $m=\lceil n^{2/3}\rceil$, while $\log|\mathcal{Z}|=O(1)$ because the grid of Lemma~\ref{lem:est} does not depend on $n$.

We now bound the terms of $ q_1'(n)$ in \eqref{eq:branch1b}.
First, notice that $\ell\leq n$ and
$\sqrt \ell \Delta(\beta(n),|G_2|)=O(n^{2/3})$, since $\Delta(\beta(n),|G_2|)$ is proportional to $\sqrt{\log(2/\beta(n)^2)}=O(n^{1/6})$.
Whereas, $\log k(n)\leq 2(|A|^2-1)\log(n+1)=O(\log n)$ by \eqref{eq:cara}.

Altogether, 
\begin{align}
    \log|M'|&\leq\frac n2\left(\max_{\rho_A} I(G_2;R|B_1 G_1 T_B)_{\omega^\rho}+\delta\right)+O(n^{2/3})
\nonumber\\ &\leq
     n\left(\frac12\max_{\rho_A} I(G_2;R|B_1 G_1 T_B)_{\omega^\rho}+\delta\right)
\end{align}
 for large $n$, which is \eqref{eq:ured-rate}. The sample is sent uncompressed. This costs only $O(n^{2/3})$ qubits. % 
\end{proof}

\subsection{Simulation Protocol With Unreliable Resources}\label{sec:inner}
We  show that $\mathsf{C}_Q(\mathcal{E})\supseteq\mathcal{R}_Q(\mathcal{E}^{(1)},\mathcal{E})$. Fix a layered extension $(\psi,\mathcal{V},\mathcal{K})\in\mathscr{L}(\mathcal{E}^{(1)},\mathcal{E})$ and $\delta>0$, and let
\begin{align}
r:=\max_{\rho_A}H(B_1G_1)_{\omega^\rho}+\delta \,.
\label{Equation: Q min}
\end{align}
We now describe the code construction.
Let $\Pi_n\equiv\Pi_n(r)$ be the projector of Lemma~\ref{lem:ucomp} on $(\mathcal{H}_{B_1}\otimes\mathcal{H}_{G_1})^{\otimes n}$, and let $\Gamma_{\bar B_1^n \bar G_1^n\to M}^*$ and $\Lambda_{M\to B_1^n G_1^n}^*$ be the unassisted maps in Lemma~\ref{lem:compress} for the projector $\Pi_n$ and the state $\tau=\Pi_n/\operatorname{rank}\Pi_n$. 

Let $\Gamma_{ G_2^n E^n S_A\to M'}$, $\Lambda_{ M' B_1^n G_1^n T_B^n S_B\to G_2^n B_1^n G_1^n T_B^n}$, $\mathcal{N}$ and $\mu_b$ be as in Proposition~\ref{prop:ured}, where we omit the superscript $(n)$ in order to simplify the notation. The correlation resource is
\begin{align}
\psi_{T_AT_B}^{\otimes n}\otimes(\mu_b)_{S_AS_B}\otimes\Phi_{P_A P_B}^{(n!)}\,,
\end{align}
and Bob's share $T_B S_B P_B$ is available only in the optimistic scenario. 
The embezzling state $\mu_b$ supports the state-transfer
protocol of Proposition~\ref{prop:ured}. The separate
maximally entangled state $\Phi^{(n!)}$ supplies a shared
uniformly distributed permutation: Alice and Bob measure
their shares in the Schmidt basis to obtain the same
$\pi\in S_n$. Bob has access to this permutation only in
the optimistic scenario. This construction uses
$\log_2(n!)=\Theta(n\log n)$ ebits for symmetrization;
we make no claim that this cost is necessary.

We now describe the protocol.

 \paragraph*{Encoder} Alice first applies the isometric map $\mathcal V_{AT_A\to \bar B_1 \bar G_1 \bar G_2 E}^{\otimes n}$ to the channel input $A^n$ and her share $T_A^n$ of the correlation state, and obtains $\bar B_1^n\bar G_1^n\bar G_2^nE^n$. She applies $\Gamma^*$ to $\bar B_1^n\bar G_1^n$, which gives $M$. She applies $\mathsf U_\pi$ to $\bar G_2^nE^n$, and then $\Gamma$, which gives $M'$.
The overall encoding channel is therefore
\begin{align}
    \mathcal{P}=[\Gamma^*\otimes (\Gamma\circ \mathcal U_\pi)]\circ\mathcal{V}^{\otimes n} \,.
\end{align}
 Since the two auxiliary encoding channels act on disjoint
systems, neither operation requires feedback from Bob.
Alice transmits $M$ and $M'$ through the reliable and unreliable quantum links, respectively, independently of resource availability. 

\paragraph*{Decoder}
Bob employs a sequential decoding procedure, as described below.
 
\subsubsection{First Decoding Stage} 
Bob applies the compression decoder $\Lambda^*$ to the reliable quantum message $M$, reconstructing 
$B_1^n G_1^n$. In the pessimistic scenario,
he discards $G_1^n$, leaving the guaranteed output $B_1^n$, and the protocol concludes. 
The decoding channel for the pessimistic scenario is thus
\begin{align}
    \mathcal D^*=\trace_{G_1^n}\circ\Lambda^* \,.
\end{align}
In the optimistic scenario, Bob keeps $B_1^n G_1^n$ and proceeds to the second stage.

 \subsubsection{Second Decoding Stage} 
 In the optimistic scenario, Bob has access to the unreliable message $M'$ and the correlation systems 
 $T_B$, $ S_B$, and $P_B$. He measures $P_B$ in order to recover the permutation $\pi$, and
 applies $\mathcal U_\pi$ to $B_1^nG_1^nT_B^n$. Next,  Bob applies the state-transfer decoder $\Lambda$ to $M' B_1^n G_1^n T_B^n S_B$, then $\mathcal U_{\pi^{-1}}$ to $G_2^nB_1^nG_1^nT_B^n$, and finally $\mathcal{K}_{B_1G_1G_2T_B\to B_1B_2}^{\otimes n}$.
The decoding channel in the optimistic scenario is thus
\begin{align}
    \mathcal{D}= \mathcal{K}^{\otimes n} \circ\mathcal U_{\pi^{-1}}\circ\Lambda\circ\mathcal U_\pi\circ \Lambda^*\,.
\end{align}

Alice's operations do not depend on the resource status. Her permutation acts on $\bar G_2^nE^n$ only, and these systems reach Bob through $M'$ alone.

\subsection{Error Analysis}
First, we show that  the induced channels satisfy the conditions of the post-selection result in Proposition~\ref{Proposition:Post_Selection}. 
Let $\mathcal{F}^*$ and $\mathcal{F}$ be the channels induced by this code, as defined in Subsection~\ref{Subsection: One-shot simulation}. Define the symmetrized transfer map
\begin{align}\label{eq:sym}
\mathcal{N}_{\mathrm{sym}}:=\frac1{n!}\sum_{\pi\in S_n}\mathcal{U}_{\pi^{-1}}\circ\mathcal{N}\circ\mathcal{U}_\pi\,,
\end{align}
where $\mathcal{N}$ is as in Proposition~\ref{prop:ured}, the map
$\mathcal{U}_\pi$ permutes the $n$ copies of $G_2EB_1G_1T_B$, and the map $\mathcal{U}_{\pi^{-1}}$ permutes the $n$ copies of $G_2B_1G_1T_B$. The compression $\Lambda^*\circ\Gamma^*$ acts on $B_1^nG_1^n$, whereas Alice's operations for the unreliable link act on $G_2^nE^n$. Hence,
\begin{align}
\mathcal{F}^*(\mathsf X)&=\mathrm{Tr}_{G_1^n}\circ\left(\Lambda^*\circ\Gamma^*\right)\circ\mathrm{Tr}_{G_2^nE^nT_B^n}\circ\mathcal{V}^{\otimes n}\left(\mathsf X\otimes\psi^{\otimes n}\right)
\,,
\label{eq:Fs}
\\
\mathcal{F}(\mathsf X)&=\mathcal{K}^{\otimes n}\circ\mathcal{N}_{\mathrm{sym}}\circ\left(\Lambda^*\circ\Gamma^*\right)\circ\mathcal{V}^{\otimes n}\left(\mathsf X\otimes\psi^{\otimes n}\right)
\,.
\label{eq:F}
\end{align}
By \eqref{Equation:Unavailable-condition} and \eqref{Equation:Available-condition}, the target channels are $\mathcal{E}^{(1)\otimes n}(\mathsf X)=\trace_{G_1^nG_2^nE^nT_B^n}\circ\mathcal{V}^{\otimes n}(\mathsf X\otimes\psi^{\otimes n})$ and $\mathcal{E}^{\otimes n}(\mathsf X)=\mathcal{K}^{\otimes n}\circ\mathrm{Tr}_{E^n}\circ\mathcal{V}^{\otimes n}(\mathsf X\otimes\psi^{\otimes n})$.

We now exploit the covariance of our coding scheme.
The state $\psi^{\otimes n}$ is invariant under permutations of the $n$ copies of $T_AT_B$. Hence, $\mathcal{V}^{\otimes n}\big(\mathcal{U}^A_\pi(\mathsf{X})\otimes\psi^{\otimes n}\big)=\mathcal{U}_\pi\circ\mathcal{V}^{\otimes n}(\mathsf X\otimes\psi^{\otimes n})$, where $\mathcal{U}_\pi$ on the right permutes the $n$ copies of $B_1G_1G_2ET_B$.
By part (i) of the universal compression lemma, Lemma~\ref{lem:ucomp},
$\Pi_n$ and $\tau$ commute with all permutations.
Thus, the compression map $\Lambda^*\circ\Gamma^*$ % 
commutes with $\mathcal{U}_\pi$, by \eqref{eq:cmap}. The symmetrized map $\mathcal{N}_{\mathrm{sym}}$ is permutation covariant by reindexing the sum in \eqref{eq:sym}, and so are $\mathcal{K}^{\otimes n}$ and the partial traces. Therefore,
\begin{align}
\mathcal{F}^*\circ\mathcal{U}^{A}_\pi=\mathcal{U}^{B_1}_\pi\circ\mathcal{F}^*,\qquad\mathcal{F}\circ\mathcal{U}^{A}_\pi=\mathcal{U}^{B_1B_2}_\pi\circ\mathcal{F}\,,
\end{align}
and the same holds for the target channels. The differences $\mathcal{F}^*-\mathcal{E}^{(1)\otimes n}$ and $\mathcal{F}-\mathcal{E}^{\otimes n}$ thus satisfy the hypothesis of Proposition~\ref{Proposition:Post_Selection}.

Next, we divide the error analysis to the pessimistic scenario and the optimistic scenario.
\subsubsection{Pessimistic Scenario}
We begin with the de Finetti input.
By \eqref{eq:Omega}, the reduced output state is
\begin{align}
    \Omega_{B_1^nG_1^n}&=\sum_jp_J(j)\,(\omega_j)_{B_1G_1}^{\otimes n}
    \,.
    \end{align}
    For all $j$, we have
    
    \begin{align}
    H(B_1G_1)_{\omega_j}&\leq r-\delta
\end{align}
by \eqref{Equation: Q min}.

By part (iii) of the universal compression lemma 
with $d=|B_1||G_1|$ (see Lemma~\ref{lem:ucomp}), and by linearity, 
\begin{align}
    \trace\left[(1-\Pi_n)\,\Omega_{B_1^nG_1^n}\right]\leq(n+1)^d2^{-nc}
    \,.
    \label{Equation:Inner Complementary Pi}
\end{align}
Therefore, based on the compression result in 
 Lemma~\ref{lem:compress} and \eqref{Equation:Inner Complementary Pi}, 
\begin{align}\label{eq:comp}
\frac12\norm{\left(\Lambda^*\circ\Gamma^*\otimes\mathrm{id}\right)(\Omega)-\Omega}_1\leq\sqrt{2(n+1)^d2^{-nc}} \,,
\end{align}
by taking $A\leftarrow B_1^nG_1^n$ and all other systems of $\Omega$ as the purifying system, i.e., $R\leftarrow R'R^n G_2^n E^n T_B^n $.
By the expression for the induced channel $\mathcal F^*$ in \eqref{eq:Fs}, the states $(\mathcal{F}^*\otimes\mathrm{id})(\zeta)$ and $(\mathcal{E}^{(1)\otimes n}\otimes\mathrm{id})(\zeta)$ are obtained from the two states in \eqref{eq:comp} by the partial trace over $G_1^nG_2^nE^nT_B^n$. Hence,
\begin{align}\label{eq:pess}
\frac12\norm{
\big((\mathcal{F}^*-\mathcal{E}^{(1)\otimes n})\otimes\mathrm{id}_{R^nR'}\big)
\big(\zeta^{(n)}_{A^nR^nR'}\big)
}_1\leq\sqrt{2(n+1)^d2^{-nc}}\,.
\end{align}

Based on the post-selection technique  (see Proposition~\ref{Proposition:Post_Selection}) and the covariance shown above, it follows that 
\begin{align}
\label{eq:univ}
d^*_e(n)\leq (n+1)^{|A|^2-1}\sqrt{2(n+1)^d}\cdot 2^{-nc/2}
\end{align}
which tends to zero as $n\to\infty$.

\subsubsection{Optimistic Scenario}
Once again, we begin with de Finetti input.
By  the expression for the induced channel $\mathcal F$ in \eqref{eq:F}, the state $(\mathcal{F}\otimes\mathrm{id})(\zeta)$ is obtained from 
$(\Lambda^*\circ\Gamma^*\otimes\mathrm{id})(\Omega)$ by applying $\mathcal{N}_{\mathrm{sym}}$ and then $\mathcal{K}^{\otimes n}$.
By the extended-output recovery condition \eqref{Equation:Available-condition}, the state $(\mathcal{E}^{\otimes n}\otimes\mathrm{id})(\zeta)$ is obtained from $\Omega_{R'R^nG_2^nB_1^nG_1^nT_B^n}$ by applying $\mathcal{K}^{\otimes n}$. Thus, by monotonicity under $\mathcal K^{\otimes n}$,
\begin{align}
\label{eq:opt}
\frac12\norm{
\left((\mathcal{F}-\mathcal{E}^{\otimes n})\otimes\mathrm{id}_{R^nR'}\right)\left(\zeta_{A^nR^nR'}\right)}_1
&\leq
\frac12\norm{
 \mathcal{N}_{\mathrm{sym}}\circ (\Lambda^*\circ\Gamma^*\otimes\mathrm{id})(\Omega)-\Omega_{R'R^nG_2^nB_1^nG_1^nT_B^n})}_1
\nonumber\\
&\leq \frac12\norm{
 \mathcal{N}_{\mathrm{sym}}\circ (\Lambda^*\circ\Gamma^*\otimes\mathrm{id}-\mathrm{id})(\Omega)}_1
 +
\frac12\norm{\mathcal{N}_{\mathrm{sym}}(\Omega)-\Omega_{R'R^nG_2^nB_1^nG_1^nT_B^n}}_1 
\nonumber\\
&\leq
\sqrt{2(n+1)^d2^{-nc}}
+
\frac12\norm{\mathcal{N}_{\mathrm{sym}}(\Omega)-\Omega_{R'R^nG_2^nB_1^nG_1^nT_B^n}}_1 
\,,
\end{align}
the second inequality is due to  the triangle inequality,
and the last line follows from \eqref{eq:comp} and monotonicity. 

We would like to bound the last distance. To this end,
fix $\pi$.
Based on the symmetry relation \eqref{eq:zeta-perm} of the de Finetti state, and
 the covariance of $\mathcal{V}^{\otimes n}(\cdot\otimes\psi^{\otimes n})$, 
\begin{align}
\mathsf U_\pi \ket{\Omega} = \tilde{\mathsf U}_{\pi^{-1}} \ket{\Omega} 
\,,
\end{align}
where the unitary $\tilde{\mathsf U}_{\pi^{-1}} $ acts on $R^n$ only, on which $\mathcal{N}$ does not act.
In words, a permutation of the $n$ copies of $G_2EB_1G_1T_B$ acts on $|\Omega^{(n)}\rangle$ as the inverse permutation of the reference.
 The same identity holds for the reduced state on $R'R^nG_2^nB_1^nG_1^nT_B^n$, since the partial trace over $E^n$ is invariant under permutations of $E^n$. Hence, by the unitary invariance of the trace norm,
\begin{align}\label{eq:opt-permutation}
\frac12\norm{\tilde {\mathcal{U}}_{\pi^{-1}}\circ\mathcal{N}\circ\mathcal{U}_\pi(\Omega)-\Omega_{R'R^nG_2^nB_1^nG_1^nT_B^n}}_1 
&= 
\frac12\norm{\mathcal{N}(\Omega)-\Omega_{R'R^nG_2^nB_1^nG_1^nT_B^n}}_1 
\nonumber\\
&\leq 2^{-n^{1/4}}
\,,
\end{align}
where the inequality is \eqref{eq:ured-err}. By the convexity of the trace norm,
\begin{align}\label{eq:symerr}
\frac12\norm{\mathcal{N}_{\mathrm{sym}}(\Omega)-\Omega_{R'R^nG_2^nB_1^nG_1^nT_B^n}}_1\leq2^{-n^{1/4}} 
\,.
\end{align}
Thus, by \eqref{eq:opt}-\eqref{eq:symerr}, 
\begin{align}
\label{eq:opt-total}
\frac12
\norm{
\bigl[(\mathcal F-\mathcal E^{\otimes n})
\otimes\mathrm{id}_{R^nR'}\bigr]
(\zeta_{A^nR^nR'})
}_1
&\leq
\sqrt{2(n+1)^d\,2^{-nc}}
+2^{-n^{1/4}}\,.
\end{align}
Based on the post-selection technique  % 
and the covariance shown above,  
\begin{align}
d_e(n)\leq (n+1)^{|A|^2-1} \Big(\sqrt{2(n+1)^d2^{-nc}}+2^{-n^{1/4}}\Big)
\end{align}
which tends to zero as $n\to \infty$.
\subsection{Rate Analysis} 
\label{Subsection: Rate Achievability}
The rate of the reliable message satisfies
\begin{align}
\frac{q(n)}n&=\frac{\log\operatorname{rank}\Pi_n}n
\nonumber\\
&\leq r+\frac{1}{n} (d^2+d)\log(n+1)
\nonumber\\
&= \max_{\rho_A}H(B_1G_1)_{\omega^\rho}+\delta
+\frac{1}{n} (d^2+d)\log(n+1)
\,,
\end{align}
where the  inequality holds by part (ii) of 
Lemma~\ref{lem:ucomp}, and the last line is due to the definition of $r$ in \eqref{Equation: Q min}.

Furthermore, according to Proposition~\ref{prop:ured}, the rate of the unreliable message satisfies
\begin{align}
\frac{q'(n)}n&=\frac{\log|M'|}n\leq\frac12\max_{\rho_A}I(G_2;R|B_1G_1T_B)_{\omega^\rho}+\delta 
\,.
\end{align}
Since $\delta>0$ is arbitrary and $\mathsf{C}_Q(\mathcal{E})$ is closed, every rate pair with $Q\geq\max_{\rho_A}H(B_1G_1)_{\omega^\rho}$ and $Q'\geq\frac12\max_{\rho_A}I(G_2;R|B_1G_1T_B)_{\omega^\rho}$ belongs to $\mathsf{C}_Q(\mathcal{E})$. Taking the union over layered extensions gives $\mathcal{R}_Q(\mathcal{E}^{(1)},\mathcal{E})\subseteq\mathsf{C}_Q(\mathcal{E})$.

For any positive integer $\ell$, consider the product channel $\mathcal E^{\otimes\ell}$ as a single channel with input $A^\ell$ and output $B_1^\ell B_2^\ell$. Applying the preceding achievability argument to $k$ uses of this channel yields a simulation code for $n=k\ell$ uses of the original channel.
For an arbitrary blocklength $n=k\ell+s$, with $0\leq s<\ell$,
Alice sends the remaining $s$ inputs through the reliable link,
at an additional cost of at most $s\log|A|$ qubits. Bob applies
$\mathcal E^{(1)}$ or $\mathcal E$ to those inputs according to the
resource scenario. This simulates the remaining uses exactly, and
the additional rate vanishes as $n\to\infty$.
Normalizing the communication costs by the total number of channel uses shows achievability of
$
\frac1\ell
\mathcal R_Q(\mathcal E^{(1) \otimes\ell}, \mathcal E^{\otimes\ell})
$.
 Taking the union over $\ell$ and using the closure of the capacity region yields
the regularized region in \eqref{Equation: Regularized region}.
\qed

\begin{remark}[i.i.d. sources]
If the input is known to be $\rho_A^{\otimes n}$, neither entropy estimation nor embezzlement is needed. Let $\delta>0$. Consider the coding scheme of Section~\ref{Section: One-Shot Analysis} for the layered extension $(\psi^{\otimes n},\mathcal{V}^{\otimes n},\mathcal{K}^{\otimes n})$ and the input $\rho_A^{\otimes n}$, 
with $\varepsilon_1=\dots=\varepsilon_4=2^{-n^{1/3}}$.
Replace the spectral projector $\Pi^*$
by the projector $\Pi_n(r)$ of the universal compression lemma,  Lemma~\ref{lem:ucomp}, for $r=H(B_1G_1)_{\omega^\rho}+\delta$. 
By Lemma~\ref{lem:ucomp}, by duality, and by the asymptotic equipartition property in Lemma~\ref{lem:aep}, the resulting codes satisfy
\begin{align}
\limsup_{n\to\infty}\frac{q(n)}n\leq H(B_1G_1)_{\omega^\rho}+\delta,\qquad\limsup_{n\to\infty}\frac{q'(n)}n\leq\frac12I(G_2;R|B_1G_1T_B)_{\omega^\rho},
\end{align}
with vanishing errors $\delta^*_e(\rho_A^{\otimes n})$ and $\delta_e(\rho_A^{\otimes n})$. Apart from $\psi^{\otimes n}$, the only correlation resource needed is a maximally entangled state. For such sources and a fixed layered extension, the rate of the second stage is the redistribution rate of \cite{devetak2008exact, Yard_Devetak_2009}, see also \cite[Th.~13]{wilde2013quantum}.
\end{remark}

\begin{remark}[Shared randomness]
The permutation is the only place where the code uses shared randomness, and it is drawn from unreliable entanglement. This is possible because the reliable layer is permutation covariant by construction, so that only the unreliable layer needs to be symmetrized.
\end{remark}

\section{Asymptotic Analysis: Converse Proof}
\label{Section: Converse proof}
We prove the outer bound in Theorem~\ref{Theorem: Asymptotic channel simulation}. 
Consider a sequence of simulation codes for $\mathcal E^{\otimes n}$ with unreliable resources, with reliable and unreliable quantum communication costs $q(n)$ and $q'(n)$, respectively, and simulation errors $d_e^*(n)$ and $d_e(n)$ tending to zero. Each code induces an exact layered extension of its own
pessimistic and optimistic channels. These induced channels
approximate the target channels in diamond norm, as quantified
below. The approximation enters the outer bound when we
compare the induced channels with the targets.
Let $\mathcal F^*_{A^n\to B_1^n}$ and $\mathcal F_{A^n\to B_1^nB_2^n}$ denote the channels induced by the simulation code in the pessimistic and optimistic scenarios, respectively.

Let
$ % 
    \mathsf P_{A^nT_A\to MM^\prime E}
$ % 
and
$% 
    \mathsf D^*_{M\to  B_1^n\bar G_1}
$
be Stinespring isometries of the encoding map
$\mathcal{P}_{A^nT_A\to MM^\prime}$ and the pessimistic decoding map
$\mathcal{D}^*_{M\to B_1^n}$, respectively.
Furthermore, identify
\begin{align}
     G_2
    &:=
    M^\prime
    \,.
\end{align}

For an arbitrary input state $\rho_{A^n}$, with purification $\phi^\rho_{RA^n}$, define the pure state
\begin{align}
    \ket{\tau^\rho}_{RMM^\prime ET_B}
    &:=
    \left(
        \identity_R
        \otimes
        \mathsf P_{A^nT_A\to MM^\prime E}
        \otimes
        \identity_{T_B}
    \right)
    \left(
        \ket{\phi^\rho}_{RA^n}
        \otimes
        \ket{\psi}_{T_AT_B}
    \right) \,,
    \label{Equation:Converse-tau}
\end{align}
Applying the Stinespring isometry of the pessimistic decoder yields
\begin{align}
    \ket{\omega^\rho}_{R B_1^n  G_1 G_2ET_B}
    &:=
    \left(
        \identity_R
        \otimes
        \mathsf D^*_{M\to  B_1^n  G_1}
        \otimes
        \identity_{M^\prime ET_B}
    \right)
    \ket{\tau^\rho}_{RMM^\prime ET_B} \,.
    \label{Equation:Converse-omega}
\end{align}
Define the isometry
\begin{align}
    \mathsf V_{A^nT_A\to  B_1^n  G_1  G_2E}
    &:=
    \left(
     \mathsf   D^*_{M\to  B_1^n  G_1}
        \otimes
        \identity_{M^\prime E}
    \right)
    \circ
    \mathsf P_{A^nT_A\to MM^\prime E} \,.
    \label{Equation:Converse-layered-isometry}
\end{align}

Since $\mathsf D^*$ is an isometry, we may define a CPTP map % 
that reverses its action on its image:
\begin{align}
\mathcal D^*_{\text{inv}}(\mathsf X)=
\mathsf D^{*\dagger}\mathsf{X}
\mathsf D^*+
\trace[(\identity-\mathsf D^*\mathsf D^{*\dagger})\mathsf{X} ]\tau_0
\end{align}
for some fixed state $\tau_0$.
Define the recovery channel
\begin{align}
\mathcal{K}_{B_1^nG_1G_2T_B\to B_1^nB_2^n}
:=
\mathcal D_{MM'T_B\to B_1^nB_2^n}
\circ
(\mathcal D^*_{\text{inv}}\otimes\operatorname{id}_{G_2T_B})\,.
\end{align}
By construction, the marginal state  $RB_1^n$ is
\begin{align}
\omega_{RB_1^n}^\rho=(\mathrm{id}_R\otimes\mathcal F^*)
(\phi^\rho_{RA^n}) \,,
\end{align}
while the recovery channel satisfies
\begin{align}
(\mathrm{id}_R\otimes \mathcal{K})(\omega_{RB_1^n G_1 G_2 T_B}^\rho)=
(\operatorname{id}_R\otimes\mathcal F)
(\phi^\rho_{RA^n})\,.
\end{align}
Since these identities hold for every input state $\rho_{A^n}$, it follows that
$
(\psi,\mathcal V,\mathcal{K})
\in\mathscr L(\mathcal F^*,\mathcal F)$.

We now bound the information measures associated with this layered extension. Since $\mathsf D^*$ is an isometry,
\begin{align}
q(n)
=\log|M| &\geq H(M)_{\tau^\rho} \nonumber\\
&=H(B_1^nG_1)_{\omega^\rho}\,.
\end{align}
Similarly,
\begin{align}
2q'(n)
=2\log|M'|% 
&\geq I(M';R|MT_B)_{\tau^\rho} \nonumber\\
&=I(G_2;R|B_1^nG_1T_B)_{\omega^\rho}\,,
\end{align}
where the inequality follows from the dimension bound on conditional mutual information, and the last equality follows from invariance under local isometries and the identification $G_2\cong M'$.

Since the layered extension is determined by the simulation code and is independent of the input state, maximizing over $\rho_{A^n}$ yields
\begin{align}
q(n)&\geq
\max_{\rho_{A^n}}
H(B_1^nG_1)_{\omega^\rho}
\,,\quad
q'(n)\geq
\frac12\max_{\rho_{A^n}}
I(G_2;R|B_1^nG_1T_B)_{\omega^\rho}
\,.
\end{align}
Hence,
$% 
\left(
{q(n)},{q'(n)}
\right)
\in
\mathcal R_Q(\mathcal F^*,\mathcal F)
$. % 
By the definition of the simulation errors,
\begin{align}
\norm{
\mathcal F^*-(\mathcal E^{(1)})^{\otimes n}
}_\diamond
=2d_e^*(n) \,,\;
\norm{
\mathcal F-\mathcal E^{\otimes n}
}_\diamond
=2d_e(n) \,.
\end{align}
Since both simulation errors vanish asymptotically, for every $\varepsilon>0$ and sufficiently large $n$, we have
\begin{align}
&({q(n)},{q'(n)})
\in
\bigcup_{\substack{
(\mathcal F^*,\mathcal F) \,:\;\norm{\mathcal F^*-(\mathcal E^{(1)})^{\otimes n}}_\diamond\leq\varepsilon\,,\;\\
\norm{\mathcal F-\mathcal E^{\otimes n}}_\diamond\leq\varepsilon
}}
\mathcal R_Q(\mathcal F^*,\mathcal F)\,.
\end{align}
Fix an achievable rate pair $(Q,Q')$ and $\varepsilon,\delta>0$.
For all sufficiently large $n$, the communication costs are at
most $n(Q+\delta)$ and $n(Q'+\delta)$, and the two diamond distances
are at most $\varepsilon$, since they equal $2d_e^*(n)$ and
$2d_e(n)$. The region $\mathcal R_Q(\mathcal F^*,\mathcal F)$ is
upward closed. Thus, $(Q+\delta,Q'+\delta)$ belongs to the
$n$th scaled region in the outer bound of
Theorem~\ref{Theorem: Asymptotic channel simulation}.
Letting $\delta\downarrow0$, intersecting over $\varepsilon>0$,
and taking the closure proves the outer bound.
\qed

\section{Proof of Theorem~\ref{thm:transfer} (Universal Transfer With Quantum Side Information)}
\label{Section: State transfer analysis}
\subsection{Achievability Proof} Proposition~\ref{prop:ured} and its proof use the layered extension only through the isometric map $\mathcal V(\cdot\otimes \psi)$ from $A$ to $G_2E$ and 
$B_1 G_1 T_B$. They therefore hold for $\mathcal W$ in place of $\mathcal V(\cdot\otimes \psi)$,
with $S$ instead of $B_1 G_1 T_B$.
Let $\delta>0$, and let the encoding map $\Gamma$, the decoding map $\Lambda$, the transfer map  $\mathcal{N}$, and the embezzling state $\mu_b$ be as in the proposition. 
The code uses the resource
$\mu_b\otimes \Phi^{(n!)}$,  from which Alice and Bob draw a uniformly distributed permutation $\pi$. Alice applies $\mathsf U_\pi$ to $G_2^n E^n$ and then $\Gamma$. Bob applies $\mathsf U_\pi$ to $S^n$, then $\Lambda$, then $\mathsf U_{\pi^{-1}}$. The induced channel is 
$
\mathcal{N}_{\mathrm{sym}}
\circ\mathcal{W}^{\otimes n}
$, 
with $\mathcal{N}_{\mathrm{sym}}$ as in \eqref{eq:sym}. It is permutation covariant, and so is the target channel $\trace_{E^n}\circ\mathcal{W}^{\otimes n}$. By the argument that leads to \eqref{eq:symerr}, the error on the purified de~Finetti input is at most $2^{-n^{1/4}}$. Proposition~\ref{Proposition:Post_Selection} then bounds the normalized diamond distance by $(n+1)^{|A|^2-1} 2^{-n^{1/4}}\to0$, and the rate is at most $\frac12\max_{\rho_A}I(G_2;R|\,S)_{\omega^\rho}+\delta$ by Proposition~\ref{prop:ured} (see \eqref{eq:ured-rate}).

\subsection{Converse Proof} 
Consider a transfer code of blocklength $n$ with error $d_e(n):=\frac12\norm{\mathcal{F}-\trace_{E^n}\circ {\mathcal{W}}^{\otimes n} }_\diamond$. Fix an input state $\rho_A$ with purification $\phi^\rho_{RA}$, where $|R|=|A|$, and apply the code to $(\phi^\rho)^{\otimes n}$. Before the decoder, Bob holds $M' S^nT_B$. The encoder acts on Alice's systems only, hence the state of $R^nS^nT_B$ is $(\omega^\rho_{RS})^{\otimes n}\otimes\chi_{T_B}$. 
By data processing under $\mathcal{D}$,
\begin{align}\label{eq:tc1 a}
I(R^n;G_2^nS^n)_{\mathcal F(\rho)} &\leq 
I(R^n;M' S^nT_B)_{\mathcal P(\rho)}
\nonumber\\
&= I(R^n; S^nT_B)_{\mathcal P(\rho)}+I(R^n;M'| S^nT_B)_{\mathcal P(\rho)}
\end{align}
The first term can be expressed as 
\begin{align}
    I(R^n; S^nT_B)_{(\omega^\rho)^{\otimes n}\otimes\chi}&=I(R^n; S^n)_{(\omega^\rho)^{\otimes n}}
    \nonumber\\
    &=n I(R; S)_{\omega^\rho}
\end{align}
while the second term is bounded by $I(R^n;M'| S^nT_B)_{\mathcal P(\rho)}\leq 2\log |M'|$. Thus,
\begin{align}\label{eq:tc1}
I(R^n;G_2^nS^n)_{\mathcal F(\rho)} &\leq 
n I(R;S)_{\omega^\rho}+2\log|M'| \,.
\end{align}

On the other hand, $\frac{1}{2}\norm{\mathcal F(\rho)-(\omega^\rho_{RG_2S})^{\otimes n}}_1\leq d_e(n)$, and the reduced state on $R^n$ is the same for both states. By the continuity of the conditional entropy \cite{AFW_Winter_2016},
\begin{align}\label{eq:tc2}
I(R^n;G_2^nS^n)_{\mathcal{F}(\rho)}\geq 
nI(R;G_2S)_{\omega^\rho}-2nd_e(n)\log|A|-2 
\,.
\end{align}
Together, \eqref{eq:tc1} and \eqref{eq:tc2} imply % 
\begin{align}
    n I(R;S)_{\omega^\rho}+2\log|M'|\geq nI(R;G_2S)_{\omega^\rho}-2nd_e(n)\log|A|-2 \,.
\end{align}
Thus,
\begin{align}
\frac1n\log|M'|&\geq\frac12 \left[
I(R;G_2S)_{\omega^\rho}-I(R;S)_{\omega^\rho}
\right]-d_e(n)\log|A|-\frac1n
\nonumber\\
&=\frac12
I(R;G_2|S)_{\omega^\rho}
-d_e(n)\log|A|-\frac1n
\,.
\end{align}
Since $d_e(n)\to0$ and $\rho_A$ is arbitrary, every achievable rate is at least the right-hand side of \eqref{eq:transfer}.
\qed

\section{Summary and Discussion}
\label{Section: Summary and Discussion}
In this paper, we have studied quantum channel simulation with unreliable resources, motivated by the difficulty of establishing and maintaining entanglement between distant parties. In particular, heralded entanglement generation allows the receiver to determine whether entanglement has been successfully established (see Figure~\ref{Figure:Swapping}). In the absence of feedback, however, the sender may remain unaware of the availability of the resource. This motivates our assumption that Bob knows whether the unreliable resources are available, whereas Alice does not. From a practical perspective, it is desirable to design protocols that remain operational regardless of resource availability, rather than suspend communication until entanglement is successfully established.

Accordingly, we consider a simulation protocol in which Alice prepares two quantum messages, $M$ and $M'$, independently of resource availability. In the pessimistic scenario, where the unreliable resources are unavailable, Bob reconstructs the guaranteed output $B_1$ using only the reliable message $M$
(see Figure~\ref{Figure: Channel simulation with unreliable resources}~(a)).
In the optimistic scenario, where the unreliable resources are available, Bob also receives the unreliable message $M'$ and has access to his share of the entanglement resource, enabling him to reconstruct the extended output $B_1B_2$ (see Figure~\ref{Figure: Channel simulation with unreliable resources}(b)). 
In both scenarios, the simulation must reproduce the correlations with reference systems induced by the target channel for arbitrary input states.

We have derived one-shot achievability bounds for a fixed input state (Theorem~\ref{Theorem: One-shot fixed-source achievability result}), as well as regularized inner and outer bounds on the asymptotic quantum communication rate region (Theorem~\ref{Theorem: Asymptotic channel simulation}).
As a consequence of our analysis, we have also established a single-letter characterization for universal  transfer with quantum side information (Theorem~\ref{thm:transfer}). 
Central to our analysis is the notion of a layered extension, which provides a mathematical representation of the two reconstruction requirements
(see Subsection~\ref{Subsection:Extension}). Our coding scheme combines blind quantum source compression and entanglement-assisted quantum state redistribution within a sequential decoding architecture. The first decoding stage guarantees the reconstruction of the prescribed output without assistance, while the second exploits the unreliable resources to extend the reconstruction. The optimization over layered extensions captures the tradeoff between the reliable and unreliable communication rates.
The unreliable-resource setting also introduces challenges in extending fixed-source simulation to universal channel simulation. In particular, % 
the application of the post-selection technique is more involved.

Our framework is relevant to the design of quantum communication networks in which entanglement generation is probabilistic and entanglement storage is subject to imperfections~\cite{wehner2018quantum}. In particular, it provides an information-theoretic basis for studying protocols that guarantee a baseline level of performance when entanglement generation fails, while exploiting successful generation to enhance their performance. Related settings arise in quantum repeater networks~\cite{sangouard2011quantum}, quantum key distribution~\cite{abruzzo2013quantum}, and distributed quantum sensing~\cite{vanmilligen2024probabilistic}.

Another natural application is lossy quantum source compression, for which channel simulation provides a useful analytical tool~\cite{datta2013quantum,wilde2013quantum}. In the unreliable-resource setting, different distortion requirements can be imposed depending on the availability of entanglement assistance. A baseline reconstruction quality must be guaranteed in the absence of assistance, while a more stringent distortion requirement must be satisfied when assistance is available. Characterizing the corresponding communication rate region is a natural extension of this work.

Several additional questions remain open. A fundamental question is whether the regularized inner and outer bounds coincide. It is also of interest to identify channel classes for which the communication rate region admits a single-letter characterization. Other directions include simulation with limited entanglement assistance, simulation over noisy communication links, and the role of additional correlation resources, such as reliable shared randomness. More broadly, the unreliable-resource paradigm motivates the study of quantum information-processing protocols that guarantee a prescribed level of performance while exploiting additional resources whenever they become available.

\section*{Acknowledgments}
  H. Natur and U. Pereg were supported by  Israel Science Foundation (ISF), 
 Grants n. 939/23 and 2691/23,
Deutsche Forschungsgemeinschaft (DFG) through the
 German-Israeli Project Cooperation (DIP) 
 n. 2032991, Ollendorff-Minerva Center of the Technion 
 n. 86160946,  Nevet Program of the 
 Helen Diller Quantum Center at the Technion 
 n. 	2033613, 
the Israel Innovation Authority (IIA) through the Post-Quantum Communications (PQC) Consortium, n. 2035868,
 and
  the Planning and Budgeting Committee of the Council for Higher Education of Israel
(VATAT) for the QERNEL Quantum  Computing Research Hub n.
2072651.
Pereg was also supported by Chaya Chair n. 8776026. 

The authors acknowledge the use of ChatGPT 5.6 (OpenAI) and Claude Fable 5.2 (Anthropic) to assist with the preparation of figures, improving the clarity of the presentation,  identification of relevant references, and discussion and refinement of mathematical arguments. The authors take full responsibility for the results and the final manuscript.

\begin{appendices}

\section{Proof of Lemma~\ref{lem:ucomp} (Universal compression)}
\label{app:ucomp}

For $x^n\in\{1,\dots,d\}^n$, let $P_{x^n}$ denote its type, and let $\mathscr{X}_n(r):=\{x^n:H(P_{x^n})\leq r\}$. Let $\Pi_n$ be the projector onto
\begin{align}
\mathscr{A}_n(r):=\mathrm{span}\left\{
\mathsf U^{\otimes n}\ket{x^n}
\,:\; 
\mathsf U\text{ unitary on }\mathbb{C}^d
\,,\;
x^n\in\mathscr{X}_n(r)\right\}
\,.
\end{align}

We now show each of the properties in the lemma:
\begin{enumerate}[(i)]
\item  
A permutation maps $\mathsf U^{\otimes n}\ket{x^n}$ to $\mathsf U^{\otimes n}\ket{\pi(x^n)}$, and $\pi(x^n)$ has the same type as $x^n$. Hence $\mathsf U_\pi\mathscr{A}_n=\mathscr{A}_n$.

\item 
The operators $\mathsf U^{\otimes n}$ lie in the symmetric subspace of $(\mathbb{C}^{d\times d})^{\otimes n}$, whose dimension is at most $K:=(n+1)^{d^2-1}$. Let $\{\mathsf L_j\}$ be a basis of this subspace. Then, 
\begin{align}
 \mathscr{A}_n\subseteq\mathrm{span}\{\mathsf L_j\ket{x^n}
\,:\; j\in\{1,\ldots,K\} \,,\; x^n\in\mathscr{X}_n(r)\} 
\,.
\end{align}
 There are at most $(n+1)^d$ types, and a type class of type $P$ has at most $2^{nH(P)}$ elements. Thus, $|\mathscr{X}_n(r)|\leq(n+1)^d2^{nr}$ and $\dim\mathscr{A}_n\leq
K\cdot (n+1)^{d}2^{nr}\leq  2^{nr+(d^2+d)\log(n+1)}$.

\item 
Write $\sigma=\sum_x Q_X(x)\,\mathsf U_\sigma\ketbra{x} \mathsf U_\sigma^\dagger$. Then, $\sigma^{\otimes n}=\sum_{x^n}Q_X^n(x^n)\,\mathsf U_\sigma^{\otimes n}\ketbra{x^n} \mathsf U_\sigma^{\otimes n\dagger}$, and the vectors with $x^n\in\mathscr{X}_n(r)$ lie in $\mathscr{A}_n$. 
By the method of types \cite{csiszar2011information},
\begin{align}
\trace\left[(\identity-\Pi_n)\sigma^{\otimes n}\right]\leq\sum_{x^n\notin\mathscr{X}_n(r)}
Q_X^n(x^n)\leq
(n+1)^d\,2^{-n\min\limits_{P\,:\; H(P)\geq r}D(P\|Q_X)} 
\,.
\end{align}
If there is no type $P$ with $H(P)\geq r$, the left-hand side vanishes. This is the case for $d=1$, where $\Pi_n=\identity$. Otherwise, consider $H(Q_X)\leq r-\delta$ and $H(P)\geq r$, and let $t:=\frac12\norm{P-Q_X}_1$. By entropy continuity, $\delta\leq|H(P)-H(Q_X)|\leq t\log d+h_2(t)$
(see \cite[Th. 11.10.1]{wilde2017quantum}). Hence, $t\geq t_\delta:=\inf\{t\in[0,1]:t\log d+h_2(t)\geq\delta\}>0$, with the convention $t_\delta:=1$ if this set is empty. Pinsker's inequality gives $D(P\|Q_X)\geq\frac{2}{\ln2}t^2\geq\frac{2}{\ln2}t_\delta^2=:c$.
\qed
\end{enumerate}

\section{Proof of Lemma~\ref{lem:est} (Entropy Estimation)}
\label{app:est}

Let $\{\mathsf Q_j\}_{j\in\mathcal{J}}$ be an informationally complete POVM on $G_2E$ and let $q( \mathsf X):=(\trace[\mathsf Q_j \mathsf X])_{j\in\mathcal{J}}$. 
The linear map $q$ is injective on Hermitian operators. Hence, there is a constant $L$ such that $\|\mathsf X\|_1\leq L\|q(\mathsf X)\|_1$ for all Hermitian $\mathsf X$. By the continuity of the conditional entropy \cite[Th. 11.10.3]{wilde2017quantum}, there is $\varepsilon>0$ such that $\frac{1}{2}\norm{\sigma-\sigma'}\leq\varepsilon$ implies $|H(G_2|E)_\sigma-H(G_2|E)_{\sigma'}|\leq\delta/2$. Let $t:=\varepsilon/L$ and let $\mathcal{Z}$ be a grid of spacing $\delta$ that covers $[-\log|G_2|,\log|G_2|]$.

Measure each of the $m$ copies with $\{\mathsf Q_j\}$ and let $\widehat p$ be the empirical distribution of the outcomes. Let $\sigma_{\min}$ be a state that minimizes $\norm{q(\sigma)-\widehat p}_1$, i.e.,
\begin{align}
    \sigma_{\min} :=
    \arg\min_{\sigma} \norm{q(\sigma)-\widehat p}_1 \,.
\end{align}
Then, output a grid point $z$ nearest to $H(G_2|E)_{\sigma_{\min}}$. This defines the POVM $\{\mathsf F_z\}$. 

If $\norm{q(\sigma)-\widehat p}_1\leq t$, then 
 $\norm{q(\sigma_{\min})-\widehat p}_1\leq t$ must also hold. 
Thus,
$
\norm{q(\sigma_{\min})-q(\sigma)}_1\leq2t$ by the triangle inequality. % 
Then,
\begin{align}
&\frac{1}{2}\norm{ \sigma_{\min}-\sigma}_1 \leq L t=\varepsilon 
\intertext{and}
&\left|H(G_2|E)_{\sigma_{\min}}-H(G_2|E)_\sigma \right|\leq \frac{\delta}{2}
\,.
\end{align}
By the grid's definition 
$\left|z-H(G_2|E)_{\sigma_{\min}} \right|\leq \delta/2$, hence
\begin{align}
\left|z-H(G_2|E)_\sigma \right|\leq\delta
\,.
\end{align}
We deduce that 
\begin{align}
    \Pr\left( \left|z-H(G_2|E)_\sigma \right|>\delta \right) \leq 
    \Pr\left( \norm{\widehat p- q(\sigma)}_1> t\right) \,.
    \label{Equation:E estimation 1}\,.
\end{align}

By the union bound,
\begin{align}
\Pr\left(\norm{\widehat p-q(\sigma)}_1>t\right)
&=
\Pr\left(\sum_{j\in \mathcal{J}}\left|\widehat p_j-q_j(\sigma)\right|>t\right)
\nonumber\\
&\leq
\Pr\left(\exists {j\in \mathcal{J}}\,:\; \left|\widehat p_j-q_j(\sigma)\right|>\frac{t}{|\mathcal J|}\right)
\nonumber\\
&\leq |\mathcal J|\cdot \max_{j\in \mathcal{J}}
\Pr\left(  \left|\widehat p_j-q_j(\sigma)\right|>\frac{t}{|\mathcal J|}\right)
\label{Equation:E estimation 2}
\end{align}
Let us denote the measurement outcome of the $k$th copy by $X_k$. Then, by Hoeffding's inequality,  
\begin{align}
\Pr\left( \left|\widehat p_j-q_j(\sigma)\right|>\frac{t}{|\mathcal J|}\right)
=
\Pr\left(  \left|\frac{1}{m}\sum_{k=1}^m 1\{X_k=j\}-q_j(\sigma)\right|>\frac{t}{|\mathcal J|}\right)
\leq 2 \exp\left(-\frac{2mt^2}{|\mathcal{J}|^2}\right)
\label{Equation:E estimation 3}
\end{align}
for $j\in\mathcal J$, 
where $1\{\cdot\}$ is the indicator function.
Then, by \eqref{Equation:E estimation 1}-\eqref{Equation:E estimation 3}, 
\begin{align}
    \Pr\left( \left|z-H(G_2|E)_\sigma \right|>\delta \right) \leq 
    2 |\mathcal{J}|\exp\left(-\frac{2mt^2}{|\mathcal{J}|^2}\right)
    \label{Equation:E estimation 4}
\end{align}
which is \eqref{eq:est} with $a_0=2|\mathcal{J}|$ and $c_\delta=2t^2/|\mathcal{J}|^2$.
\qed % 

\section{Proof of Lemma~\ref{lem:cc} (Coherent Combination)}
\label{app:cc}

First, we make all dimensions independent of the branch, $z$. Let $d_{\mathrm{in}}$ be the largest dimension of $T'_A$ and $T'_B$ over the branches $z\in\mathcal{Z}_0$. We enlarge $T'_A$ and $T'_B$ to dimension $d_{\mathrm{in}}$
and pad each branch message $M'_1(z)$ to a common system $M'_1$
of dimension
$|M'_1|=\max_{z\in\mathcal Z_0}|M'_1(z)|$.
We extend the channels $\Gamma{(z)}$ and $\Lambda{(z)}$
to the enlarged spaces.
Then, we fix Stinespring isometries $\mathsf G_{AT'_A\to A'M'_1C_A}{(z)}$ and $\mathsf L_{M'_1BT'_B\to B'C_B}{(z)}$, with environments $C_A$ and $C_B$ of a common dimension $d_{\mathrm{out}}$ that is large enough for all branches.
For $z\in\mathcal{Z}_0$, let
\begin{align}
\ket{\xi{(z)}}_{A'B'RC_AC_B}
:=\mathsf L{(z)}\circ\mathsf G{(z)}
\left(\ket{\theta{(z)}}_{ABR}\otimes
\ket{\chi{(z)}}_{T'_AT'_B}\right)
\,.
\end{align}

Fix $z\in\mathcal{Z}_0$. We now approximate $\ket{\xi{(z)}}$ by a product state. Define
\begin{align}
\ket{g{(z)}}_{C_AC_B}
:=\left(\bra{\widehat\theta{(z)}}\otimes\identity\right)
\ket{\xi{(z)}}_{A'B'RC_AC_B}
\,.
\end{align}
By \eqref{eq:cc-hyp}, $\norm{g{(z)}}^2\geq1-\varepsilon^2$.
Since $\varepsilon<1$, this vector is nonzero. Let
$\ket{\gamma{(z)}}:=\ket{g{(z)}}/\norm{g{(z)}}$,
a unit vector in $\mathcal H_{C_A}\otimes\mathcal H_{C_B}$.
Then,
\begin{align}
\braket{\widehat\theta{(z)}\otimes\gamma{(z)}}{\xi{(z)}}
=\norm{g{(z)}}
\,,
\end{align}
and
\begin{align}\label{eq:cc1}
\norm{\ket{\xi{(z)}}_{A'B'RC_AC_B}
-\ket{\widehat\theta{(z)}}_{A'B'R}
 \otimes\ket{\gamma{(z)}}_{C_AC_B}}^2
&=2-2\norm{g{(z)}}
\nonumber\\
&\leq2-2\sqrt{1-\varepsilon^2}
\nonumber\\
&\leq2\varepsilon^2
\,.
\end{align}

Next, we use embezzlement. Based on the derivation above,
$\chi{(z)}$ is a unit vector in
$\mathbb C^{d_{\mathrm{in}}}\otimes\mathbb C^{d_{\mathrm{in}}}$
and $\gamma{(z)}$ is a unit vector in
$\mathbb C^{d_{\mathrm{out}}}\otimes\mathbb C^{d_{\mathrm{out}}}$.
Let $d:=\max\{d_{\mathrm{in}},d_{\mathrm{out}}\}$ and let
$\ket{\mu_b}_{S_AS_B}$ be the state of Proposition~\ref{prop:emb}.
We apply the result for both $\chi{(z)}$ and $\gamma{(z)}$.
The proposition provides unitaries
$\mathsf U^{\chi{(z)}}=\mathsf U_1^{\chi{(z)}}\otimes \mathsf U_2^{\chi{(z)}}$
on $S_AT'_AS_BT'_B$ and
$\mathsf U^{\gamma{(z)}}=\mathsf \mathsf U_1^{\gamma{(z)}}\otimes \mathsf U_2^{\gamma{(z)}}$
on $S_AC_AS_BC_B$.

Define
\begin{align}
\bar{\mathsf G}{(z)}
&:=\big(\mathsf U_1^{\gamma{(z)}}\big)^\dagger
   \mathsf G{(z)}\mathsf U_1^{\chi{(z)}},
\\
\bar{\mathsf L}{(z)}
&:=\big(\mathsf U_2^{\gamma{(z)}}\big)^\dagger
   \mathsf L{(z)}\mathsf U_2^{\chi{(z)}}\,.
\end{align}
Here $T'_A$ and $T'_B$ are initialized in $\ket{0}$.
Operators of Alice and Bob act on different systems, except that
$\mathsf L{(z)}$ acts on the output $M'_1$ of $\mathsf G{(z)}$.
Hence,
\begin{align}
\bar{\mathsf L}{(z)}\bar{\mathsf G}{(z)}
=\big(U^{\gamma{(z)}}\big)^\dagger
 \mathsf L{(z)}\mathsf G{(z)}U^{\chi{(z)}}
\,.
\end{align}

Consider the initial state
$\ket{\theta{(z)}}\ket{\mu_b}\ket{0}_{T'_A}\ket{0}_{T'_B}$.
After $U^{\chi{(z)}}$ is applied, the state is $\beta$-close to
$\ket{\theta{(z)}}\ket{\mu_b}\ket{\chi{(z)}}_{T'_AT'_B}$.
After $\mathsf L{(z)}\mathsf G{(z)}$, the state is $\beta$-close
to $\ket{\xi{(z)}}\ket{\mu_b}$, and by \eqref{eq:cc1}, it is
$(\beta+\sqrt2\varepsilon)$-close to
$\ket{\widehat\theta{(z)}}\ket{\gamma{(z)}}\ket{\mu_b}$.
Furthermore,
\begin{align}
\norm{
\big(U^{\gamma{(z)}}\big)^\dagger
\left(\ket{\mu_b}\otimes\ket{\gamma{(z)}}_{C_AC_B}\right)
-\ket{\mu_b}\otimes\ket{0}_{C_A}\otimes\ket{0}_{C_B}
}
\leq\beta
\,.
\end{align}
Since isometries preserve distances,
\begin{align}\label{eq:cc2}
\norm{
\bar{\mathsf L}{(z)}\bar{\mathsf G}{(z)}
\left(\ket{\theta{(z)}}_{ABR}\otimes\ket{\mu_b}\right)
-\ket{\widehat\theta{(z)}}_{A'B'R}
 \otimes\ket{\mu_b}\otimes\ket{0}_{C_A}\otimes\ket{0}_{C_B}
}
\leq\sqrt2\varepsilon+2\beta
\end{align}
for $z\in\mathcal{Z}_0$. For $z\notin\mathcal{Z}_0$, the distance
between any pair of states is bounded by $2$.

We now combine the branches. Let
\begin{align}
\mathsf G
&:=\sum_{z\in\mathcal Z}
\ketbra{z}_{M'_0}\otimes\bar{\mathsf G}{(z)}
\,,
\\
\mathsf L
&:=\sum_{z\in\mathcal Z}
\ketbra{z}_{M'_0}\otimes\bar{\mathsf L}{(z)}
\,.
\end{align}
Alice applies $\mathsf G$ and sends $M'_0$ and $M'_1$; Bob then
applies $\mathsf L$. Since the vectors $\ket{z}_{M'_0}$ are
orthonormal,
\begin{align}
&\norm{
\mathsf L\mathsf G
\left(\ket{\theta}_{M'_0ABR}\otimes\ket{\mu_b}\right)
-\ket{\widehat\theta}_{M'_0A'B'R}
 \otimes\ket{\mu_b}\otimes\ket{0}_{C_A}\ket{0}_{C_B}
}^2
\nonumber\\
&=\sum_{z\in\mathcal Z}p_Z(z)
\norm{
\bar{\mathsf L}{(z)}\bar{\mathsf G}{(z)}
\left(\ket{\theta{(z)}}\ket{\mu_b}\right)
-\ket{\widehat\theta{(z)}}\ket{\mu_b}\ket{0}_{C_A}\ket{0}_{C_B}
}^2
\nonumber\\
&\leq
\sum_{z\in\mathcal Z_0}p_Z(z)
(\sqrt2\varepsilon+2\beta)^2
+\sum_{z\notin\mathcal Z_0}p_Z(z)\,2^2
\nonumber\\
&=
(\sqrt2\varepsilon+2\beta)^2\Pr(Z\in\mathcal Z_0)
+4\Pr(Z\notin\mathcal Z_0)
\nonumber\\
&\leq
\left[
\sqrt2\varepsilon+2\beta
+2\sqrt{\Pr(Z\notin\mathcal Z_0)}
\right]^2
\,.
\end{align}
\qed
\end{appendices}

\bibliography{references}
\end{document}

%% file: tikz_pack.tex
\usepackage[utf8]{inputenc}
\usepackage{mathrsfs}

\usepackage{accents}
\newlength{\dhatheight}

\usepackage{lscape}

\usepackage{tikz}
\usetikzlibrary{positioning}
\usetikzlibrary{decorations.markings}
\usetikzlibrary{arrows}
\usetikzlibrary{arrows.meta}
\usepackage[free-standing-units]{siunitx}
\usepackage[siunitx, RPvoltages]{circuitikz}

\makeatletter
\ctikzset{bipoles/my switch/height/.initial=.5}
\ctikzset{bipoles/my switch/width/.initial=.50}
\pgfcircdeclarebipole{}{}{myswitch}{%
\ctikzvalof{bipoles/my switch/height}}{\ctikzvalof{bipoles/my switch/width}}{
        \pgfsetlinewidth{\pgfkeysvalueof{/tikz/circuitikz/bipoles/thickness}\pgfstartlinewidth}
        \pgfpathmoveto{\pgfpoint{\pgf@circ@res@left}{0pt}}
        \pgfpathlineto{\pgfpoint{\pgf@circ@res@right}{.75\pgf@circ@res@up}}
        \pgfusepath{draw}
        \pgfsetlinewidth{\pgfstartlinewidth}        
        \pgftransformshift{\pgfpoint{\pgf@circ@res@left}{0pt}}
        \pgfnode{ocirc}{center}{}{}{\pgfusepath{draw}}
        \pgftransformshift{\pgfpoint{2\pgf@circ@res@right}{0pt}}
        \pgfnode{ocirc}{center}{}{}{\pgfusepath{draw}}
}
\def\pgf@circ@myswitch@path#1{\pgf@circ@bipole@path{myswitch}{#1}}
\compattikzset{my switch/.style = {\circuitikzbasekey, 
/tikz/to path=\pgf@circ@myswitch@path}}

\usepackage{xcolor}
\definecolor{mypurple}{rgb}{1,0,1}
	\definecolor{apricot}{rgb}{0.98, 0.81, 0.69}
		\definecolor{azure}{rgb}{0.0, 0.5, 1.0}
			\definecolor{darkmidnightblue}{rgb}{0.0, 0.2, 0.4}
				\definecolor{tearose}{rgb}{0.97, 0.51, 0.47}
					\definecolor{teagreen}{rgb}{0.82, 0.94, 0.75}
						\definecolor{indigo}{rgb}{0.29, 0.0, 0.51}
							\definecolor{tyrianpurple}{rgb}{0.4, 0.01, 0.24}

\tikzstyle{myedgestyle} = [-triangle 60]
\tikzstyle{block} = [draw, shape=rectangle, minimum height=3cm, minimum width=3cm, node distance=4cm, line width=0.5pt]
\tikzstyle{sum} = [draw, shape=circle, node distance=4cm, line width=0.5pt, minimum width=2.em]
\tikzstyle{mult} = [draw, shape=circle, node distance=3cm, line width=0.5pt, minimum width=2.em]
\tikzstyle{branch}=[fill,shape=circle,minimum size=4cm,inner sep=0pt]